\documentclass[11pt,reqno,letterpaper]{amsart}
\usepackage[T1]{fontenc}
\usepackage[textwidth=455pt,textheight=658pt,headheight=14pt,headsep=19pt,footskip=26pt,centering]{geometry}
\usepackage{mathtools,amssymb}
\usepackage{newtxtext,newtxmath}
\usepackage[final]{microtype}
\usepackage{booktabs,tabularx,xcolor,enumitem}
\usepackage{tikz}
\usetikzlibrary{arrows.meta,calc}
\definecolor{ink}{RGB}{25,38,51}
\definecolor{sea}{RGB}{16,77,86}
\usepackage[unicode,hidelinks,pdfdisplaydoctitle,
 pdftitle={Quasisymmetry Rigidity Theorem: From strong quasisymmetry to axisymmetry in toroidal magnetohydrostatic equilibria},pdfauthor={Li Hengyu},
 pdfsubject={Rigidity of exact strong quasisymmetry on a solid torus},
 pdfkeywords={quasisymmetry, magnetohydrostatic equilibrium, stellarators, magnetic axis}]{hyperref}
\usepackage{bookmark}
\setlist{topsep=4pt,itemsep=3pt,leftmargin=1.7em}
\allowdisplaybreaks[2]
\makeatletter
\renewcommand{\@settitle}{\begin{center}\normalfont\bfseries
  \fontsize{19}{23}\selectfont \@title\par\end{center}}
\renewcommand{\@setauthors}{\begin{center}
  \vspace{.45em}\normalfont\large\scshape\authors\par
  \normalfont\small\medskip The University of Tokyo\par
  \href{mailto:li-hengyu@g.ecc.u-tokyo.ac.jp}{\texttt{li-hengyu@g.ecc.u-tokyo.ac.jp}}\par
  \end{center}}
\renewcommand*\l@section{\@tocline{1}{0pt}{0pt}{}{\bfseries}}
\renewcommand*\l@subsection{\@tocline{2}{0pt}{1.7em}{3.4em}{}}

\renewcommand{\subsection}{\@startsection{subsection}{2}{0pt}
  {2.2ex plus .6ex minus .2ex}{.75ex plus .2ex}{\normalfont\bfseries}}
\renewcommand{\paragraph}{\@startsection{paragraph}{4}{0pt}
  {1.5ex plus .3ex minus .2ex}{-.55em}{\normalfont\itshape}}
\makeatother
\newtheorem{theorem}{Theorem}[section]
\newtheorem{proposition}[theorem]{Proposition}
\newtheorem{lemma}[theorem]{Lemma}
\newtheorem{corollary}[theorem]{Corollary}
\newtheorem{claim}[theorem]{Local input}
\theoremstyle{definition}
\newtheorem{definition}[theorem]{Definition}
\newtheorem{example}[theorem]{Example}

\newtheorem*{rigidityconj}{Conjecture A}
\numberwithin{equation}{section}
\newcommand{\R}{\mathbb R}
\newcommand{\C}{\mathbb C}
\newcommand{\Z}{\mathbb Z}
\newcommand{\om}{\overline{\Omega}}
\newcommand{\Lie}{\mathcal L}
\newcommand{\curl}{\operatorname{curl}}
\newcommand{\Div}{\operatorname{div}}

\newcommand{\Hess}{\operatorname{Hess}}
\newcommand{\trdeg}{\operatorname{trdeg}}
\newcommand{\field}{\mathcal K}
\newcommand{\val}{\mathcal O}

\newcommand{\dd}{\,\mathrm d}
\newcommand{\eps}{\varepsilon}
\newcommand{\norm}[1]{\lVert #1\rVert}
\newcommand{\pair}[2]{\langle #1,#2\rangle}
\newcommand{\lab}[1]{\label{#1}}
\newcommand{\route}[2]{\par\noindent\textsc{Step #1.}\enspace #2\par\smallskip}
\newcommand{\scope}[1]{\par\smallskip\noindent\emph{Scope.} #1\par\smallskip}
\title[Quasisymmetry Rigidity Theorem]{Quasisymmetry Rigidity Theorem\\[4pt]
  \normalfont\fontsize{14}{17}\selectfont
  From strong quasisymmetry to axisymmetry\\
  in toroidal magnetohydrostatic equilibria}
\author[Li Hengyu]{Li Hengyu}
\begin{document}
\begin{abstract}
In its geometric form, the Garren--Boozer conjecture asks whether exact quasisymmetry forces a toroidal plasma equilibrium to be axisymmetric. We prove this implication for strong quasisymmetry in smooth magnetohydrostatic equilibria on a solid torus. The field is nowhere zero and the isotropic pressure is constant on flux surfaces. The global flux function is constant on the boundary and its critical set consists of a single interior curve with definite normal Hessian. We show that the magnetic axis is a circle and that the same equilibrium admits a Euclidean rotation as a quasisymmetry generator. The rotation may replace the original generator, with every flux surface preserved by a smooth monotone relabelling. We identify the axis from the field alone and propagate rotational symmetry from a circular axis to the boundary. To exclude noncircular axes we combine periodicity with differential and algebraic constraints on transverse expansions. The proof includes formal verification in Lean. For stellarator design, the result rules out a prescribed noncircular axis in this exact class. It supplies no quantitative lower bound on a symmetry defect.
\end{abstract}
\maketitle

\section{Introduction}\lab{sec:intro}

Can a three-dimensional stellarator possess the continuous symmetry of guiding-centre motion throughout the plasma without possessing a continuous symmetry of the equilibrium itself? This is the geometric question behind the Garren--Boozer conjecture \cite{BKM,GB}. We prove that the answer is negative for a smooth isotropic equilibrium on a solid torus with exact strong quasisymmetry and a single normally nondegenerate magnetic axis. More precisely, the given field and pressure admit a rotation as a quasisymmetry generator. The rotation preserves each of the original magnetic surfaces.

In an axisymmetric device, rotational invariance gives a conserved toroidal momentum for guiding-centre motion \cite{Littlejohn}. Boozer \cite{Boozer83} showed how equilibria of different geometry can have the same drift dynamics. The computational construction of N\"uhrenberg and Zille \cite{NZ} illustrated how helical symmetry of the \emph{strength} of the field in magnetic coordinates could be sought in a toroidal stellarator. The rigidity problem asks what remains possible when one imposes the symmetry equations exactly, in a volume and in force balance.

\subsection{The Garren--Boozer problem}
In Boozer angles $(\theta,\varphi)$ on a regular flux surface, the classical single-helicity condition has the form
\begin{equation}\lab{eq:helicity}
 |B|=\mathcal B(\psi,M\theta-N\varphi),\qquad
 (M,N)\in\Z^2\setminus\{(0,0)\}.
\end{equation}
The condition constrains a scalar in coordinates adapted to the field. It does not explicitly prescribe the embedding of the surface in Euclidean space. Garren and Boozer \cite{GBA} derived constraints on field strength by expanding about a closed magnetic axis. In a companion paper \cite{GB} they stated a nonexistence result for exact quasihelical symmetry. The name \emph{Garren--Boozer conjecture} is used here in the sense of the geometric question discussed by Burby, Kallinikos and MacKay \cite[Secs.~1 and~7]{BKM}. We distinguish this question from the specific perturbative formulation in \cite{GB}.

An obstruction is already visible in the second-order system of Landreman and Sengupta \cite[arXiv version, p.~5]{LS}. Nine new functions specifying the shapes of the surfaces enter ten equations that depend on toroidal angle. Such a count cannot decide whether special choices of the axis or of the profile data make some of the equations dependent. We retain the equations as identities along the entire closed axis. In particular, coefficients obtained on one transverse section must agree with those obtained after transport around the axis. This constraint persists in the singular cases in which the usual elimination of the highest-order unknowns fails.

The formulation of Burby, Kallinikos and MacKay \cite{BKM} makes the action of a symmetry on the magnetic one-form explicit. It permits us to state a global problem without requiring an angular chart at the axis. Their metric question concerns a generator $u$ and the Euclidean metric. Our Conjecture~A concerns a fixed equilibrium and asks whether \emph{some} generator preserves that metric. This distinction determines the order of the quantifiers in Theorem~\ref{thm:QSR}.

\subsection{The equilibrium and its flux surfaces}
Let $\Omega$ be a bounded connected open subset of Euclidean three-space with smooth boundary. Its closure is diffeomorphic to a closed solid torus. Smoothness on $\om$ means smooth extension to a neighbourhood. We write $Xf=X\cdot\nabla f$ and $[X,Y]=D_XY-D_YX$. Set $\mu_0=1$, $J=\curl B$ and $S[X]_{ij}=(\partial_i X_j+\partial_j X_i)/2$. The scalar pressure $p$ is isotropic.

\begin{definition}[Equilibrium and strong pair]\lab{def:strong}
The fixed smooth fields $B,p$ satisfy
\begin{equation}\lab{eq:equilibrium}
 \Div B=0,\quad J\times B=\nabla p\quad\text{in }\Omega,\qquad
 B\cdot n=0\quad\text{on }\partial\Omega,\qquad |B|>0\quad\text{on }\om .
\end{equation}
Here $n$ denotes the outward unit normal. A flux label $\psi$ is smooth, $B\psi=0$ in $\Omega$, and $\psi$ has one value on the whole boundary. Its critical set in $\om$ is a single smoothly embedded closed curve $\Gamma\subset\Omega$. The Hessian restricted to each normal plane of $\Gamma$ is definite, with either sign allowed. We require $p=P\circ\psi$ on $\om$ for some function $P$ with no prescribed regularity.

A strong pair $(\psi,u)$ consists of such a label and a smooth field $u$ nonzero somewhere on $\om$. In $\Omega$ they satisfy
\begin{equation}\lab{eq:strong}
 \Div u=0,\qquad B\times u=\nabla\psi,\qquad
 J\times u+\nabla(B\cdot u)=0.
\end{equation}
Write $\mathcal Q(\psi,u)$ for all the conditions on the pair.
\end{definition}

We call $\Gamma$ the \emph{magnetic axis}. It is a field line of $B$. Each other nonempty level of $\psi$ is a torus, called a \emph{magnetic surface} or \emph{flux surface}. We prove these facts in Section~\ref{sec:axis}. The definite normal Hessian means that the label varies quadratically to leading order as one leaves the axis. In particular a constant label is inadmissible. We allow flat pressure profiles, closed magnetic field lines and surfaces with no dense field line. There is no analyticity assumption on the spatial data.

\subsection{The strong and weak symmetry equations}
Write $\beta=B^\flat=B\cdot dx$, the one-form that assigns the scalar $B\cdot v$ to a displacement $v$. The generator $u$ moves points along magnetic surfaces since $u\psi=0$. Taking the curl of the cross-product equation and using both divergence equations gives $[u,B]=0$. The last equation of \eqref{eq:strong} is $\Lie_u\beta=0$, by Cartan's formula. Evaluating on $B$ gives $u|B|^2=0$.

The \emph{weak} equations replace the last equation of \eqref{eq:strong} by $u|B|=0$, keeping the other two \cite[eqs.~(15a)--(15c)]{RHB}. Thus a strong pair is weak. The strong equations control the action on \emph{every} displacement through $\beta$. This invariance will force a common return time on a transverse disc. The theorem below assumes the strong equations and a single global flux label.

\paragraph{Relation to the angular formulation.}
To pass from \eqref{eq:helicity} to a smooth vector field one needs more than the expression for a scalar in a coordinate chart. For example, the sufficient criterion in \cite[Theorem~9.14]{BKM} uses magnetohydrostatic balance, pressure constant on flux surfaces and a dense set of irrational surfaces. Here \eqref{eq:strong} is imposed directly, including smooth extension of the pair to the magnetic axis and the boundary. No density hypothesis enters the theorem. We do not infer this global extension from \eqref{eq:helicity} on the regular tori.

\paragraph{Guiding-centre momentum.}
In first-order guiding-centre dynamics let $v_\parallel$ be parallel velocity, $\mu$ magnetic moment, $m$ mass and $q$ charge. With a local vector potential $\curl\mathcal A=B$, the guiding-centre Lagrangian at fixed $\mu$ is \cite{BKM,Littlejohn}
\[
 \left(q\mathcal A+mv_\parallel B/|B|\right)\cdot\dot x
       -mv_\parallel^2/2-\mu|B|.
\]
The lifted flow of $u$ keeps $v_\parallel$ fixed. It preserves $\beta/|B|$ and the energy, and $\Lie_u\mathcal A^\flat=d(\psi+\mathcal A\cdot u)$. Thus the variation is the total time derivative of $q(\psi+\mathcal A\cdot u)$. Subtracting this boundary term from the canonical momentum paired with $u$ gives the conserved quantity
\[
 \mathcal P_u=mv_\parallel B\cdot u/|B|-q\psi .
\]
The potential has cancelled, so this expression is global. This is the symmetry mechanism of Burby, Kallinikos and MacKay \cite[Secs.~4--6]{BKM}, with our convention for $B\times u$. Allowing approximate phase-space symmetries changes the determining equations \cite{BKMApprox}. Here $u$ is spatial and the conservation law refers to the displayed particle model.

\subsection{The rigidity conjecture and its resolution}\lab{sec:conjecture}
A Euclidean \emph{Killing field} $K$ has $S[K]=0$, so its flow preserves lengths and angles. On a connected domain $K(x)=b+a\times x$ for constant vectors $a,b$. A nonstationary closed orbit excludes translation and axial drift, leaving a pure rotation. We call an equilibrium \emph{axisymmetric} if some line $\ell$ has the following property. Every rotation $R$ about $\ell$ satisfies $R\Omega=\Omega$, $B(Rx)=DR\,B(x)$ and $p(Rx)=p(x)$. The straight rotation line $\ell$ and the closed field line $\Gamma$ have different roles, illustrated in Figure~\ref{fig:levels}.

For the fixed triple $(\Omega,B,p)$ define
\[
 \mathcal S=\{(\psi,u):\mathcal Q(\psi,u)\},\qquad
 \mathcal S_{\rm K}=\{(\chi,K)\in\mathcal S:S[K]|_{\om}=0\}.
\]
\begin{rigidityconj}[Equilibrium formulation of quasisymmetry rigidity]
For every $(\Omega,B,p)$ satisfying the domain and equilibrium hypotheses of Definition~\ref{def:strong},
\[
   \mathcal S\ne\varnothing\quad\Longrightarrow\quad
   \mathcal S_{\rm K}\ne\varnothing .
\]
\end{rigidityconj}

For comparison, requiring every admissible generator to be Killing would amount to $\mathcal S=\mathcal S_{\rm K}$. That assertion would imply Conjecture~A immediately. One pair of nonzero strain would refute the universal assertion. A counterexample to Conjecture~A must rule out every Killing pair on the same equilibrium. We prove Conjecture~A and identify the geometry of the output relative to any prescribed input.

\begin{theorem}[Quasisymmetry Rigidity Theorem, QSR]\lab{thm:QSR}
For each fixed $(\Omega,B,p)$ as above,
\[
  (\exists\,\psi,u\ \mathcal Q(\psi,u))
  \ \Longrightarrow\
  \exists\,\chi,K\quad \bigl(\mathcal Q(\chi,K)\ \text{and}\ S[K]|_{\om}=0\bigr).
\]
More precisely, given any input pair, its critical curve is an entire circle with centre $o$ and plane normal $a\ne0$. One can take
\begin{equation}\lab{eq:output}
 K(x)=a\times(x-o),\qquad \chi=F(\psi),\qquad
 F\in C^\infty(\R),\quad F'(t)\ne0\quad(t\in\R).
\end{equation}
The rotations generated by $K$ preserve the domain, the magnetic field and the pressure. The original and output labels have exactly the same leaves.
\end{theorem}

The angular speed can be normalized to one by multiplying the output generator and flux by the same positive constant. For a nonlinear relabelling, a correction parallel to the magnetic field may be necessary.

\paragraph{Freedom in the generator.}
For the two pairs of Theorem~\ref{thm:QSR}, the cross-product equations give
\[
 B\times\bigl(K-F'(\psi)u\bigr)=0,\qquad
 K=F'(\psi)u+gB,\qquad
 g=\frac{B\cdot(K-F'(\psi)u)}{|B|^2}.
\]
The scalar $g$ is smooth even at the axis. Taking the divergence gives $Bg=0$ since $u\psi=0$. By Cartan's formula, $\Lie_{fX}\beta=f\Lie_X\beta+\beta(X)\,df$ and $\Lie_B\beta=d(p+|B|^2)$. Applying these identities to $\Lie_K\beta=0$ gives
\begin{equation}\lab{eq:relabel}
 (B\cdot u)F''(\psi)\,d\psi+|B|^2\,dg+g\,d(p+|B|^2)=0 .
\end{equation}
In particular, setting $g=0$ requires $(B\cdot u)F''(\psi)=0$ on regular surfaces. The existence of the new pair therefore involves a compatibility condition beyond the orbit geometry of the input.

\begin{example}[An axisymmetric equilibrium]\lab{ex:control}
In cylindrical coordinates $(R,\varphi,Z)$ set $q=R^2$,
\[
 \psi=(q-1)^2/4+Z^2,\quad I=\sqrt{1-4\psi},\quad
 B=(2Z/R,I/R,1-q),\qquad p=-2\psi,\quad K=R e_\varphi .
\]
Take $\psi<1/16$ and use unit vector components. The coordinates $((q-1)/2,Z)$ identify the section with a disc away from $R=0$. The normal Hessian at its centre is $2\,\mathrm{Id}$. The field is nonzero since $I^2\ge3/4$. Direct differentiation gives $\Div B=0$, $B\times K=\nabla\psi$ and $J=2B/I+2K$. Thus $J\times B=-2\nabla\psi$ and $J\times K=-\nabla I$. This also fixes the sign of the flux in \eqref{eq:strong}.
\end{example}

\begin{figure}[htbp]
\centering
\begin{tikzpicture}[font=\small,>=Stealth,line cap=round,line join=round]
\definecolor{axisred}{RGB}{154,58,17}
\begin{scope}[scale=1.7]
 \node[font=\small\bfseries,text=ink] at (0,1.51) {Equatorial plane \(\boldsymbol{Z=0}\)};
 \fill[sea!7,even odd rule] (0,0) circle[radius=1.224745] (0,0) circle[radius=.707107];
 \foreach \r in {0.707107,1.224745} \draw[ink,thick] (0,0) circle[radius=\r];
 \foreach \r in {0.866025,1.118034} \draw[sea,semithick,dashed] (0,0) circle[radius=\r];
 \draw[axisred,very thick] (0,0) circle[radius=1];
 \draw[ink!60,densely dotted] (0,0)--(1.36,0);
 \fill[ink] (0,0) circle[radius=.036];
 \node[align=center,text=ink] at (0,-.27) {rotation line\\[-1pt]$\ell$};
 \node[axisred] (ga) at (-1.43,.55) {$\Gamma$};
 \draw[axisred] (ga.east)--(151:1);
 \fill[axisred] (1,0) circle[radius=.04];
 \draw[axisred,-{Stealth[length=2.2mm]},very thick] (1,0)--(1,.57) node[right=4pt,fill=white,inner sep=1pt] {$K$};
 \node[ink] at (1.49,0) {$R$};
\end{scope}
\draw[ink!18] (3.12,-2.18)--(3.12,2.38);
\begin{scope}[shift={(6.7cm,0)},scale=7.75]
 \node[font=\small\bfseries,text=ink] at (0,.3312) {Meridional half-plane \(\boldsymbol{\varphi=0}\)};
 \path[draw=ink,fill=sea!7,thick] plot[smooth cycle, samples=101,domain=0:360]
     ({sqrt(1+0.5*cos(\x))-1},{0.25*sin(\x)});
 \draw[sea,semithick,dashed] plot[smooth cycle, samples=101,domain=0:360]
     ({sqrt(1+0.25*cos(\x))-1},{0.125*sin(\x)});
 \draw[ink!60,densely dotted] (-.328,0)--(.278,0);
 \draw[ink!60,densely dotted] (0,-.27)--(0,.274);
 \fill[axisred] (0,0) circle[radius=.009];
 \node[text=axisred,below=1pt] at (0,0) {$\Gamma$};
 \draw[ink] ({sqrt(1+.5*cos(55))-1},{.25*sin(55)})--(.205,.255) node[right] {wall};
 \draw[sea] ({sqrt(1+.25*cos(-36))-1},{.125*sin(-36)})--(.185,-.15) node[below right=-1pt] {$\psi=\tfrac1{64}$};
 \node[ink] at (.307,0) {$R$};
 \node[ink] at (-.317,.264) {$Z$};
 \draw[ink,->] (-.317,.155)--(-.317,.23);
\end{scope}
\end{tikzpicture}
\caption{Two sections of the equilibrium in Example~\ref{ex:control}. The magnetic axis $\Gamma$ is a circle of radius one. The line $\ell$ about which it rotates meets the left plane at the centre of the hole. A single magnetic surface cuts that plane in two dashed circles and the right half-plane in one dashed oval. A change of flux label leaves these curves fixed.}
\lab{fig:levels}
\end{figure}
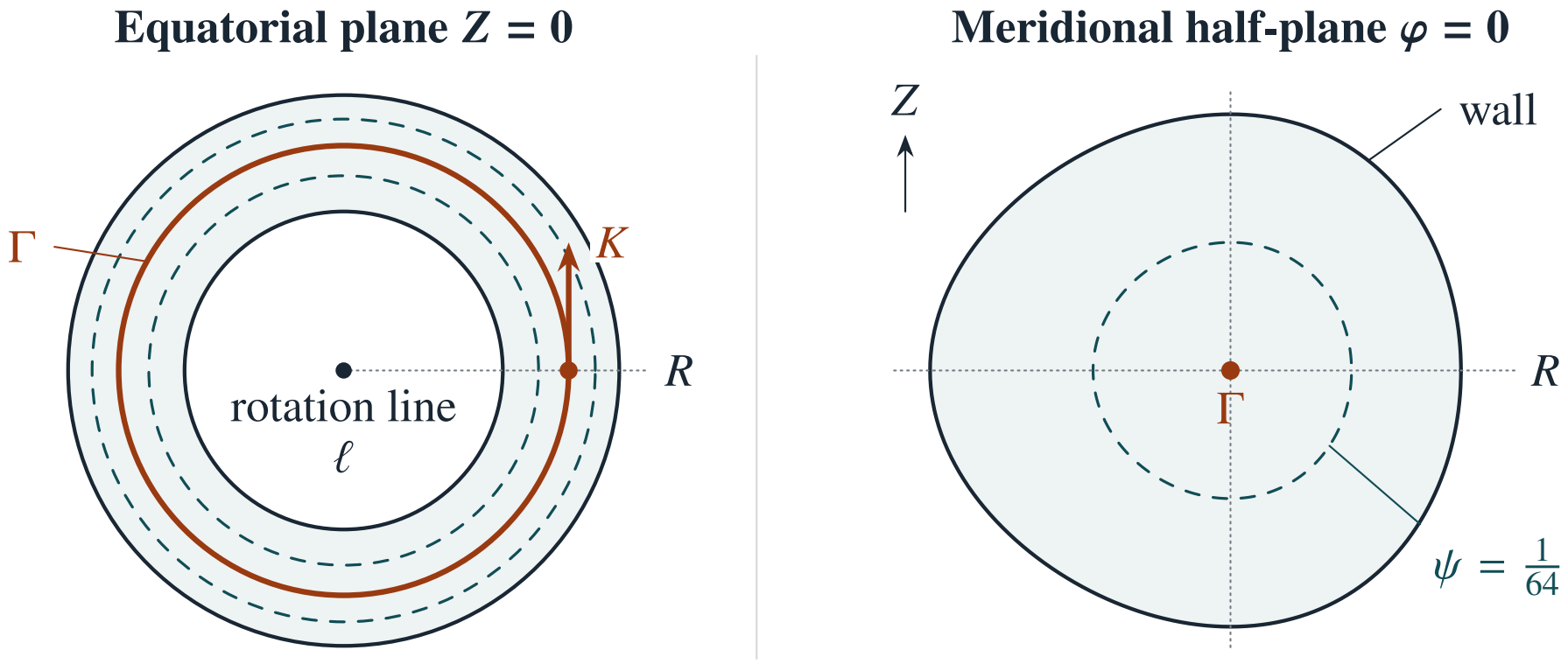

\subsection{Relation to other equilibrium and confinement questions}\lab{sec:context}

\paragraph{Comparison with Grad's conjecture.}
Grad's question \cite{Grad} concerns symmetry forced by equilibrium and the geometry of pressure surfaces. In the formulation of Constantin, Drivas and Ginsberg \cite[Conjecture~1]{CDGGrad}, one considers a non-isolated smooth unforced equilibrium on a toroidal or cylindrical domain, with field nonzero away from the axis and nested pressure levels. The proposed alternatives are plane-reflection, axial or helical symmetry. There is no quasisymmetry hypothesis. Conjecture~A requires the strong pair, allows a constant pressure profile and makes no assumption of non-isolation. Its conclusion specifies a continuous rotation and a flux label on the same equilibrium.

Analytic examples with nested tori and no axisymmetry are given by Landreman \cite{Landreman26}. Two further constructions illustrate the role of the hypotheses. In the examples of G\'omez-Serrano, Liehr and Taylor \cite{GLT}, the field vanishes on the axis. In contrast, de Lacy and Sato \cite[Theorem~1.2]{dLS} give analytic equilibria with nowhere vanishing field, a circular axis and, for positive parameter, trivial Euclidean symmetry group. The latter family illustrates a consequence of Theorem~\ref{thm:QSR}. No positive-parameter member can admit a pair as in Definition~\ref{def:strong}, since such a pair would supply a nontrivial group of rotations. Thus even an equilibrium with a circular axis and nested pressure surfaces need not be strongly quasisymmetric. The implication from circularity in Corollary~\ref{cor:iff} starts with a strong pair.

\paragraph{Force balance and spatial extent.}
Rodr\'iguez, Sengupta and Bhattacharjee \cite{RSB} obtain weakly quasisymmetric near-axis solutions to arbitrary order for suitable profile choices without imposing force balance. Rodr\'iguez and Bhattacharjee \cite{RB} investigate the extra freedom provided by anisotropic pressure. Constantin, Drivas and Ginsberg \cite{CDG} construct nearly quasisymmetric equilibria supported by a small additional force. Plunk and Helander \cite{PH} impose quasi-axisymmetry on a single surface in a vacuum expansion. Here both equilibrium and strong quasisymmetry hold throughout a solid torus.

\paragraph{Design criteria.}
Omnigenity imposes a condition on the bounce-averaged radial drift \cite{Cary,LC}. Its near-axis expansion presents a distinct compatibility problem \cite{PLH}. The present argument uses the pointwise one-form symmetry in \eqref{eq:strong}. It does not exclude nonaxisymmetric omnigenous fields. Likewise, numerical optimization can produce configurations with very small quasisymmetry errors in a volume \cite{LP}. The distinction between an exact zero and a small positive error is relevant even if the magnetic axis is prescribed.

\subsection{Structure of the proof}\lab{sec:road}
Fix a strong input pair. A useful intermediate theorem, proved in Corollary~\ref{cor:iff}, is
\[
 \boxed{\quad\text{a Killing output exists}\quad\Longleftrightarrow\quad
       \text{the input magnetic axis is a circle}.\quad}
\]
This criterion separates two problems that require quite different methods. The first is to propagate the geometry of a single field line to the entire equilibrium. The second is to show that a noncircular closed line cannot support all the local data of the equilibrium. Figure~\ref{fig:route} gives the order of the argument.

\paragraph{Status of the proof.}
The proof is computer-assisted. Sections~\ref{sec:axis}--\ref{sec:ends} develop its mathematical argument and give shorter derivations of several eliminations. In step~V we state certain local inputs explicitly and prove the consequences used in the shorter derivations. For these inputs the written argument is not self-contained. Section~\ref{sec:end} specifies the formal results used to complete the proof and distinguishes them from the alternative calculations. The formal proof of the theorem is independent of the latter calculations.

\paragraph{Intrinsic characterization of the axis.}
Changing a label might seem to change the axis. In step I, derivatives of $|B|^2$ along $B$ and a rank test identify $\Gamma$ without a label. Hence a Killing output would force the input axis to be a closed orbit of a rotation. Step II uses two of the same invariants as coordinates on a disc. Transport by $u$ returns that disc pointwise with a common period. The profiles in these coordinates are shared by every transverse section.

\paragraph{Propagation of the rotation.}
In step III a circle specifies a candidate rotation. The transverse equations force agreement with its action to every order on the axis. Smooth functions can vanish to every order on a curve without vanishing nearby. Two continuation arguments are therefore needed, first to obtain an open tube and then to cross each successive regular torus up to the wall.

\newpage
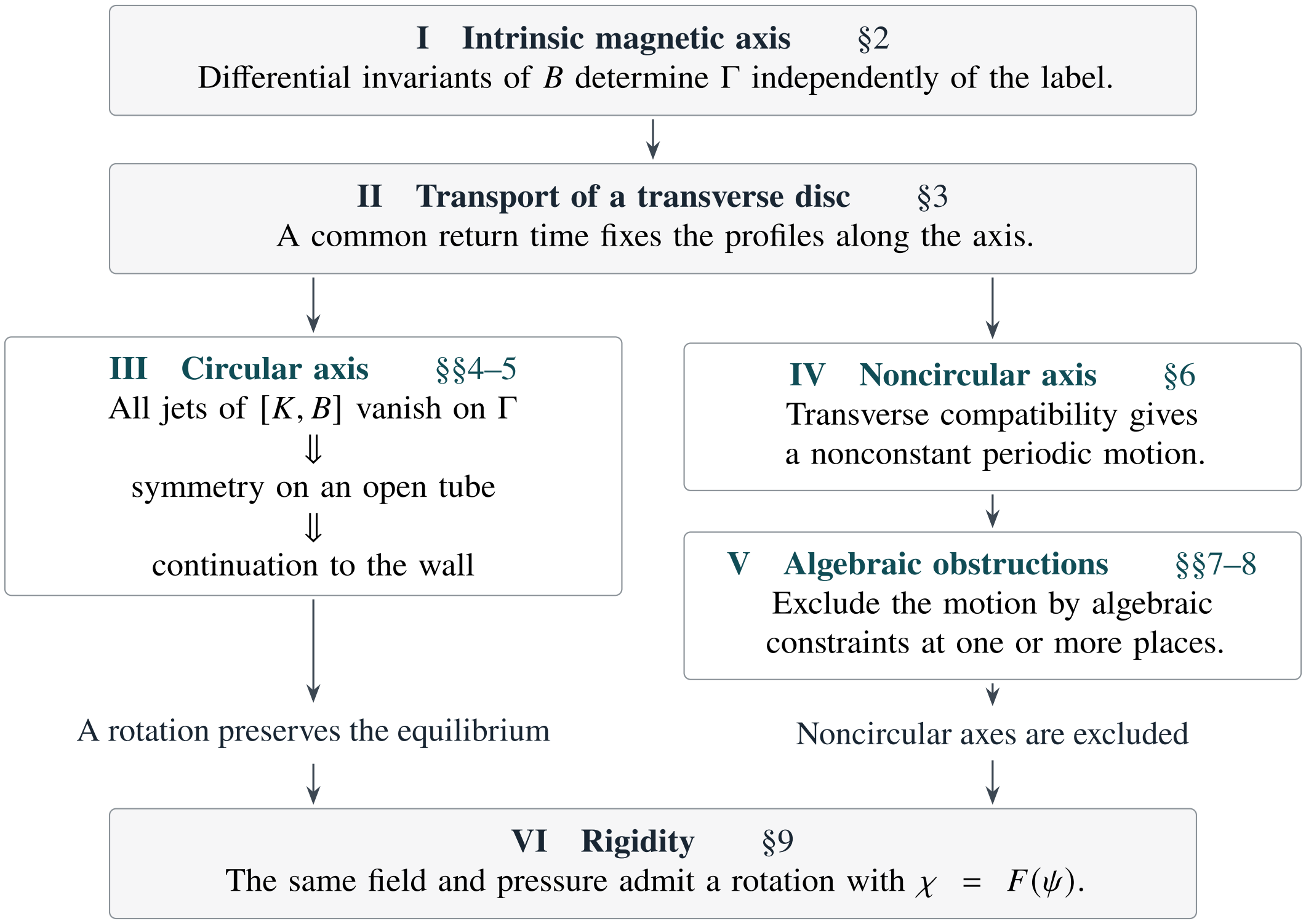
\begin{figure}[htbp]
\centering
\begin{tikzpicture}[font=\small,>=Stealth,
box/.style={draw=ink!50,rounded corners=2pt,align=center,text width=6.35cm,
 inner xsep=4pt,inner ysep=6pt,minimum height=1.18cm},
joint/.style={box,text width=11.4cm,fill=ink!4},
arr/.style={->,ink!85,semithick,shorten >=1pt,shorten <=1pt}]
\node[joint] (one) at (0,0)
 {\textcolor{ink}{\textbf{I\quad Intrinsic magnetic axis}\qquad \S\ref{sec:axis}}\\
 Differential invariants of $B$ determine $\Gamma$ independently of the label.};
\node[joint] (two) at (0,-1.7)
 {\textcolor{ink}{\textbf{II\quad Transport of a transverse disc}\qquad \S\ref{sec:section}}\\
 A common return time fixes the profiles along the axis.};
\node[box] (three) at (-3.65,-4.36)
 {\textcolor{sea}{\textbf{III\quad Circular axis}\qquad \S\S\ref{sec:circle}--\ref{sec:front}}\\
 All jets of $[K,B]$ vanish on $\Gamma$\\
 $\Downarrow$\\
 symmetry on an open tube\\
 $\Downarrow$\\
 continuation to the wall};
\node[box] (four) at (3.65,-3.83)
 {\textcolor{sea}{\textbf{IV\quad Noncircular axis}\qquad \S\ref{sec:jets}}\\
 Transverse compatibility gives a nonconstant periodic motion.};
\node[box] (five) at (3.65,-5.86)
 {\textcolor{sea}{\textbf{V\quad Algebraic obstructions}\qquad \S\S\ref{sec:sectors}--\ref{sec:ends}}\\
 Exclude the motion by algebraic constraints at one or more places.};
\node[align=center,text=ink] (left) at (-3.65,-7.23)
 {A rotation preserves the equilibrium};
\node[align=center,text=ink] (right) at (3.65,-7.23)
 {Noncircular axes are excluded};
\node[joint] (six) at (0,-8.63)
 {\textcolor{ink}{\textbf{VI\quad Rigidity}\qquad \S\ref{sec:end}}\\
 The same field and pressure admit a rotation with $\chi=F(\psi)$.};
\draw[arr] (one)--(two);
\draw[arr] (two.south -| three.north)--(three.north);
\draw[arr] (two.south -| four.north)--(four.north);
\draw[arr] (four)--(five);
\draw[arr] (three)--(left);
\draw[arr] (five)--(right);
\draw[arr] (left.south)--(six.north -| left.south);
\draw[arr] (right.south)--(six.north -| right.south);
\end{tikzpicture}
\caption{Logical structure of the proof. The left branch propagates a rotation conditional on circularity. The right branch establishes circularity from the measured data without using the left branch. Section~\ref{sec:end} identifies the formal results used in step~V.}
\lab{fig:route}
\end{figure}

\paragraph{The obstruction to a noncircular axis.}
In step IV the embedding of the transported disc can still vary around a hypothetical noncircular axis. At each transverse order some equations determine the new position coefficients. The others constrain the curvature and the shear. A singular coefficient matrix leads to a separate fifth-order test. Otherwise one obtains a differential field generated by finitely many functions of arclength.

Step V asks how many of these functions can be algebraically independent. The answer, denoted by $\mathfrak d$, is at most three. An algebraic place is a way to compare orders of growth in identities valid along the motion. At a curvature pole we can keep two observables independent if $\mathfrak d=3$, and one if $\mathfrak d=2$. When $\mathfrak d=1$ we compare different places of one curve, with the \emph{same} profile constants at both. Section~\ref{sec:cover} locates the seven cases. Step VI then applies step III to the resulting circle.

\clearpage
\begingroup
\setcounter{tocdepth}{2}
\small
\setlength{\baselineskip}{11pt}
\tableofcontents
\endgroup
\clearpage
\section{The magnetic field determines the axis}\lab{sec:axis}
\route{I}{We first remove the ambiguity of the flux label. Proposition~\ref{prop:axis} recovers the axis from the magnetic field alone.}

Set $h=|B|^2$, $g=Bh$, $C=B\cdot u$, and $T=h+2p$. Volume is denoted by $dV$. The Euclidean metric identifies vectors and covectors. A basic set of identities is
\begin{equation}\lab{eq:invariants}
 [u,B]=0,\quad \Lie_u\beta=0,\quad uh=ug=0,\quad
 [B,J]=0,\qquad 2D_BB=\nabla T .
\end{equation}
The bracket equations follow by taking curls of the cross-product equations and using the divergences. The covector equation follows from $d\beta=\iota_J dV$. Evaluate it on $B$ and commute the fields to obtain $uh=ug=0$. Finally use $D_BB=J\times B+\nabla h/2$. The two symmetry equations imply $S[u]B=0$. Even a trace-free symmetric matrix with this kernel may have two nonzero eigenvalues. This pointwise kernel condition leaves two independent strain components. The related problem of determining which prescribed fields $u$ can generate a quasisymmetry, without imposing force balance, is treated in \cite{BKMPP}. Here the equilibrium is prescribed, and we must allow the choice of $u$ to vary.

Smooth normal forms for integrable magnetic fields near a magnetic axis are developed in \cite{BDM}. Here the normal definiteness of a specified label allows a direct construction of the small tori. We will also need smooth dependence of scalar profiles at both ends of the flux interval.

\begin{lemma}[Levels and profiles]\lab{lem:levels}
The flux takes its two extreme values precisely on the axis and on the boundary. All other levels are connected tori. A smooth scalar constant on each regular level is a smooth function of the label on the closed range and admits a smooth extension of this profile to $\R$.
\end{lemma}
\begin{proof}
The value on the axis is constant by connectedness. The only possible extrema are there and on the boundary, and the two values must differ since the label is nonconstant. Any further interior point at either extreme would be critical. The Hessian kills the tangent by differentiation of $d\psi=0$ along the curve. In tubular normal coordinates $(s,z)$, Taylor's formula with integral remainder writes the signed difference from the axis value as $z^t A(s,z)z$ for a smooth symmetric positive definite matrix $A$. The change $z\mapsto A^{1/2}z$ has invertible derivative along the zero section. The oriented normal bundle of the circle is trivial, as one sees by correcting the end rotation of a parallel frame by a linearly varying angle. Compactness therefore gives complete small levels diffeomorphic to tori. The flow of $\nabla\psi/|\nabla\psi|^2$ transports one such level to every other regular level, including the wall by a one-sided collar.

Transverse arcs give smooth profiles away from the axis. At the axis a diameter in the new coordinates gives an even smooth function $f(x)$. The operator
\[
 (2x)^{-1} f'(x)=\tfrac12\int_0^1 f''(tx)\dd t
\]
preserves smooth even functions. Iteration gives all one-sided derivatives with respect to $x^2$. To extend across an endpoint, realize its Taylor coefficients on the other side by summing monomials times cutoffs equal to one near zero. Shrink the support of term $j\ge1$ until its $C^{j-1}$ norm is at most $2^{-j}$. The resulting jets agree, so the extension is smooth. A final cutoff suffices away from the range.
\end{proof}

In particular one may now take a smooth representative $P$, and $dp=0$ on $\Gamma$. Since $u\psi=0$, both fields are tangent to each regular level. There $J=\lambda_0 B-P'u$ follows by crossing with $B$ in the force equation. The covector equation gives $dC=-\lambda_0 d\psi$. Thus $C=C(\psi)$ by connectedness, with a smooth profile by Lemma~\ref{lem:levels}. By continuity,
\begin{equation}\lab{eq:J}
 J=-C'B-P'u,\qquad \Lambda:=J\cdot B/h=-C'-P'C/h
\end{equation}
on the closure. Primes on profiles always denote flux derivatives. No division by $P'$ or $C$ has occurred.

\begin{proposition}[An intrinsic test]\lab{prop:axis}
On $\Gamma$, $u=cB$ for a single nonzero constant $c$, the speed of $B$ is constant, and the curvature is positive. On all of $\om$,
\begin{equation}\lab{eq:intrinsic}
 x\in\Gamma\quad\Longleftrightarrow\quad
 g(x)=Bg(x)=0,\qquad B\cdot(\nabla h\times\nabla g)(x)\ne0.
\end{equation}
\end{proposition}
\begin{proof}
Differentiating $B\psi=0$ on the axis puts $B$ in the kernel of the Hessian, precisely the tangent. The cross-product equation makes $u=cB$ there, and commutation gives $Bc=0$. Suppose $c=0$. Differentiation on the axis gives $B\cdot Du=0$ from $dC=0$ and $B\times Du=\Hess\psi$ as linear maps. Thus the image of $Du$ is the normal plane. Differentiating $uh=0$ shows that $dh$ annihilates this plane. By \eqref{eq:invariants} the normal acceleration of the field line vanishes along the entire axis, impossible for a regular closed curve.

Consequently $g=0$ on the axis, and $Bg=0$ there as well. A zero of $dh$ would propagate around the axis by invariance under $u$, again giving a straight line. Since $D_B B=\nabla h/2$ there, the curvature is $|\nabla h|/(2h)>0$. Put $V=u-cB$ with the same constant $c$ and $v=B\times\nabla h$. On the axis $V=0$ and $v$ is a nonzero normal vector. Differentiating $Vh=-cg$ and $B\times V=\nabla\psi$ gives
\[
 \Hess\psi(v,v)=(B\times D_vV)\cdot v
 =-ch\, B\cdot(\nabla h\times\nabla g).
\]
Definiteness proves the forward implication. Conversely the two independent covectors in \eqref{eq:intrinsic} annihilate both $B$ and $u$. Their common kernel is one-dimensional. Hence $B\times u=0$ and the closed-domain hypothesis locates $x$ on $\Gamma$.
\end{proof}

\begin{corollary}\lab{cor:necessary}
Any Killing output for the same equilibrium forces the input axis to be a circle.
\end{corollary}
\begin{proof}
Apply \eqref{eq:intrinsic} to both pairs. The Killing equation, differentiated and cyclically permuted, gives vanishing second derivatives. On the connected domain its solution is $b+a\times x$. The common axis is a nonstationary closed orbit of this field. Hence $a\ne0$ and integration of the axial velocity gives $a\cdot b=0$. After moving the origin the field is a rotation, and a full nonstationary closed orbit is an entire circle.
\end{proof}

\subsection{Why magnetic time is analytic}
A continuation argument below uses the first spatial derivative of a flow as well as the flow itself. The required analyticity is in its time parameter.

\begin{lemma}[Interior magnetic time]\lab{lem:analytic}
On a compact flux band separated from the wall value, the flow $\Phi_t$ of $B$ and its spatial derivatives of any prescribed finite order are locally real analytic in $t$ along each trajectory. The band may include the axis.
\end{lemma}
\begin{proof}
Choose smooth cutoff functions of flux $f,\theta$, with $f=1$ around the band, $\theta=1$ near the support of $f$, both vanishing near the wall. Extend $B_0=\theta B$ and $Y=f B_0$ by zero into a large flat three-torus. These fields are divergence free. For $J_0=\curl B_0$ we have $[Y,J_0]=0$. Indeed, on the support of $f$ this follows from $[B,J]=0$ and $J\psi=0$ by \eqref{eq:J}, and off that support $Y$ is locally zero. The two cutoffs prevent the curl of the outer cutoff from entering this calculation.

Write the flow of $Y$ as $\eta=\mathrm{id}+v$ for small time and put $G=B_0\circ\eta$. Use the usual Jacobian convention for maps in this proof. Denote the divergence and curl operator by $\mathcal D$. Its left inverse modulo the mean is
\[
 L(d,w)=\Delta^{-1}(\nabla d-\curl w)
\]
with the inverse on nonzero Fourier modes. Let $\mathcal D_v$ take the same contractions of $DG(I+Dv)^{-1}$ as $\mathcal D$ takes of $DG$. Incompressibility and transport of $J_0$ yield
\[
 \langle G\rangle=\langle B_0\rangle,\qquad
 \mathcal D_v G=(0,(I+Dv)J_0).
\]
Here brackets mean spatial average. As $f$ is constant on trajectories, the actual displacement satisfies the closed equation
\begin{equation}\lab{eq:flow}
 \dot v=f\{I-L(\mathcal D-\mathcal D_v)\}^{-1}
 \{\langle B_0\rangle+L(0,(I+Dv)J_0)\}.
\end{equation}
Take $v$ in $H^m$ for an integer $m\ge3$. Multiplication is bounded in $H^{m-1}$ and $L$ gains one derivative by its Fourier symbol. Both inverses in \eqref{eq:flow} and in the definition of $\mathcal D_v$ therefore have convergent Neumann series near zero, also for complex $v$. Picard iteration on a sufficiently small complex time disc converges uniformly, since the analytic vector field and its derivative are bounded on a smaller ball. Real uniqueness identifies the solution with the given flow. Right composition by a fixed smooth flow map is bounded in $H^m$, so the group law restarts the argument at any time. Sobolev embedding with $m$ sufficiently large gives the claimed pointwise derivatives. Restriction to the band recovers $\Phi_t$.
\end{proof}

\section{A periodic section and the first compatibility equation}\lab{sec:section}
\route{II}{We now use the intrinsic test to compare all sections in a single coordinate system. The period in this construction belongs to the symmetry flow.}
Normalize $B$ and $u$ by their constant signed axial speeds so that both equal the oriented unit tangent $\mathbf t$ on $\Gamma$. Multiply $p$ by the square of the factor for $B$, and $\psi$ by the product of the factors, subtracting its axis value. These reversible constant changes preserve the equations. Let $s$ be arclength, $D=d/ds$, and let $(\mathbf t,\mathbf n,\mathbf b)$ be the Frenet frame, with curvature $k$ and torsion $\tau$ so $D\mathbf n=-k\mathbf t+\tau\mathbf b$. Write $\lambda$ for $\Lambda|_\Gamma$, constant by \eqref{eq:J}.

\begin{lemma}[Normal coordinates with fixed period]\lab{lem:mark}
There are smooth periodic coordinates $F(s,X,Y)$ around the entire axis with $u=\partial_s$, $\psi=\Psi=(bX^2+aY^2)/2$, $ab>0$, and
\begin{equation}\lab{eq:chart}
 F^*dV=M\,ds\,dX\,dY,\qquad
 B=\frac{I\partial_s+\mathcal J}{M},\qquad
 \mathcal J=-aY\partial_X+bX\partial_Y .
\end{equation}
Here $I,M$ are independent of $s$, $M=1-X+O(|z|^2)$, $I=1+X+O(|z|^2)$, where $z=(X,Y)$. The normal components of the two transverse coordinate vectors on the axis form the columns of
\[
 E=\begin{pmatrix}1/k&0\\ kS&k\end{pmatrix}.
\]
For $W=aS$ one has
\begin{equation}\lab{eq:riccati}
 DW=-ab-W^2+\frac{a(\lambda-2\tau)}{k^2}-\frac{a^2}{k^4}.
\end{equation}
The functions $k,\tau,S$ are real analytic and periodic in $s$.
\end{lemma}
\begin{proof}
Take a small normal disc at a mark. The two functions $h,g$ are coordinates on it by \eqref{eq:intrinsic}. The first return of the $u$-flow near one axial period exists by transversality and fixes both functions. Hence it is the identity. Its variable return time $\Theta$ contributes $\beta(u)d\Theta$ to the pulled-back disc covector. Since $\Lie_u\beta=0$ and $\beta(u)=1$ at the mark, $d\Theta=0$ after shrinking the disc. Short flow boxes at the two ends and separation of the intervening compact axial arc from the mark exclude earlier returns. The resulting cylinder modulo this period is an embedded tube.

Use oriented Morse coordinates $y$ on the disc with flux $\pm|y|^2/2$. Transport by $u$. The transverse vectors remain normal on the axis since $\beta$ is invariant. Volume, the components of $B$ and those of $\beta$ are independent of $s$. Temporarily write $B^s=I/M$ in these labels. The identity $\beta_s=C(\psi)$ has zero linear term. Differentiating the normality of the columns along $s$ gives the linear term of $|F_s|^2$ as $-2k\mathbf n\cdot F_y y$. The transverse contribution to $\beta_s$ starts in degree two. Thus the fixed nonzero row $\ell=\tfrac12 d_y(I/M)(0)$ equals $k\mathbf n\cdot F_y$. Change labels by the columns $\ell^t/|\ell|^2$ and $J_2\ell^t/M(0)$, where $J_2$ is rotation by $\pi/2$ and $M(0)$ is the old density. The new determinant is one on the axis, the first normal row is $(1/k,0)$, and the orthogonal columns of the label change give the claimed diagonal flux. The cross product in \eqref{eq:strong} gives the transverse term in \eqref{eq:chart}. A further label change by the $\mathcal J$-flow for a linear time $q(z)$ adds $\mathcal J q$ to the linear density. This ranges over all linear forms, so we may fix $M_1=-X$, whence $I_1=X$.

The matrix of linear terms of $(\beta_X,\beta_Y)$ equals
\[
 Q+E^t(DE+\tau J_2 E)+E^t E
       \begin{pmatrix}0&-a\\b&0\end{pmatrix},
\]
where $Q$ is symmetric, coming from the second tangential displacement. The difference of entries $21$ and $12$ equals $d\beta(F_X,F_Y)=\lambda$. Subtraction gives
$\lambda=2\tau+k^2 DS+a/k^2+k^2(b+aS^2)$, which is \eqref{eq:riccati}. By Lemma~\ref{lem:analytic} the unit speed axis is analytic in $s$. Positive curvature gives analytic Frenet data. Equation \eqref{eq:riccati} is an analytic scalar ODE for $W$, so $S$ is analytic even though its original definition involved transverse derivatives.
\end{proof}

\section{From a circle to a symmetric open tube}\lab{sec:circle}
\route{III}{The next two sections prove the conditional implication from a circular axis to a rotation of the whole equilibrium.}

Assume for now that $\Gamma$ is a circle of radius $R_0$ about the $Z$-axis. Orient the coordinates so that the normalized axial velocity is $e_\varphi$ and let $K=R e_\varphi$. Write $\mathcal R_\theta$ for rotation through angle $\theta$. The purpose of this section is to establish an actual open set of symmetry before any argument on the outer flux surfaces.

\begin{lemma}[Infinite order contact]\lab{lem:flat}
Every derivative of $[K,B]$ vanishes on $\Gamma$.
\end{lemma}
\begin{proof}
Here $k$ is constant and $\tau=0$. The periodic solution of the autonomous scalar equation \eqref{eq:riccati} is constant by uniqueness at an extremum. Thus the axis and the two linear columns of $F$ in Lemma~\ref{lem:mark} rotate rigidly. Average the position in the rotating frame,
\[
 A(\varphi,z)=\mathcal R_\varphi\frac1{2\pi}
 \int_0^{2\pi}\mathcal R_{-\theta}F(R_0\theta,z)\dd\theta .
\]
This map has the same first jet along the axis and is an embedding on a smaller tube. Indeed, local injectivity follows from the first jet and pairs outside any neighbourhood of the diagonal on the axis are separated by compactness. Put $H=F\circ A^{-1}=\mathrm{id}+\xi$, using $s=R_0\varphi$ in this formula. Let $\bar B$ be the push-forward by $A$ of the components in \eqref{eq:chart}. Then $H_*\bar B=B$. Both $H^*dV$ and $(H^*g_{\rm Eucl})(\bar B,\cdot)$ are rotation invariant. The cylindrical components of $\xi$ have zero angular mean at fixed $(R,Z)$, since the actual angle of $A$ differs from its label angle by a function of $z$ alone.

Use $X=R-R_0$, $Y=Z-Z_0$ temporarily, and $\rho^2=X^2+Y^2$. Denote the linear normal components of $\bar B$ by $P_1=L_{11}X+L_{12}Y$, $Q_1=L_{21}X+L_{22}Y$. Their matrix is similar to the matrix of $\mathcal J$ since $A_\varphi$ is purely azimuthal. Thus $\operatorname{tr}L=0$, $\det L=ab>0$ and $L_{12}\ne0$.

Suppose $\xi=O(\rho^j)$, initially $j=2$. The nonlinear Jacobian remainder is $O(\rho^{2j-2})$. In the metric the nonlinear term contracted with $\bar B$ is $(D\xi)^tD_{\bar B}\xi=O(\rho^{2j-1})$ because the normal velocity vanishes on the axis. Remove the angular averages. The degree $j-1$ divergence and the degree $j-1,j$ parts of $(D\xi+D\xi^t)\bar B$ vanish. This uses equivariance of the linear operators and the zero mean of $\xi$.

Write $(r_j,f_j,z_j)$ for the homogeneous degree $j$ components of the displacement in the radial, azimuthal and vertical directions. The mixed entries of twice the strain are $f_X+(r_\varphi-f)/R$ and $f_Y+z_\varphi/R$ and the azimuthal entry is $2(r+f_\varphi)/R$. The lower normal equations give $\partial_Xf_j=\partial_Yf_j=0$, hence $f_j=0$. The degree $j$ azimuthal equation then gives $r_j=0$, and the divergence gives $z_j=c(\varphi)X^j$. The remaining normal equations, with axial speed one, are
\[
 \partial_X f_{j+1}=-jc X^{j-1}Q_1,\qquad
 \partial_Y f_{j+1}=-R_0^{-1}c_\varphi X^j-jc X^{j-1}P_1 .
\]
Equality of mixed derivatives in the coefficient of $X^{j-2}Y$ implies $j(j-1)cL_{12}=0$. This advances the induction without discarding the unknown next angular coefficient. Differentiating the resulting identities along the axis proves full flatness. The push-forward relation and $[K,\bar B]=0$ give the assertion.
\end{proof}

\subsection{A common elliptic operator}
For any rotation $K$ define
\begin{equation}\lab{eq:correction}
 W_K=[K,B],\quad y=Kp,\quad z=K\Lambda,\quad
 U=W_K+(y/h)B,\qquad S_0=KT=2B\cdot U .
\end{equation}
The variable $U$ is chosen to cancel a derivative of the pressure error. Indeed $By=-W_Kp=-Up$, $Kh=S_0-2y$ and $J=\Lambda B+B\times\nabla p/h$. Differentiate the last identity by rotations, which preserve the Euclidean operations. The term $B\times\nabla y/h$ cancels with the corresponding part of $\curl(yB/h)$. This gives
\begin{align}
 \curl U&=\Lambda U+zB+U\times\nabla p/h
       -S_0 B\times\nabla p/h^2+yB\times\nabla T/h^2,\lab{eq:curl}\\
 \Div U&=-Up/h-yg/h^2,\qquad
 Kg=Uh-yg/h+B S_0+2Up . \lab{eq:div}
\end{align}

\begin{lemma}[Factorization]\lab{lem:factor}
Suppose $y=\alpha B S_0+M_0U$ and $z=\eta B S_0+N_0U$ with smooth scalar coefficients and order-zero linear maps. Then, in Cartesian components,
\begin{equation}\lab{eq:product}
 (A:D^2)\Delta U_i=\sum_{|\mu|\le3}L_{i\mu}\partial^\mu U,\qquad
 A=\mathrm{Id}+\frac{\alpha}{h}(\nabla T\otimes B+B\otimes\nabla T)
\end{equation}
with smooth rows $L_{i\mu}$.
\end{lemma}
\begin{proof}
Let $v=\nabla(B S_0)$. By $\Delta U=\nabla\Div U-\curl\curl U$, the second order terms form the vector operator
\[
 Q S_0=-\alpha g v/h^2
      -v\times(\eta B+\alpha B\times\nabla T/h^2).
\]
The rest is $M_1 U$ of order at most one. Taking the dot product gives $B\cdot Q S_0=-\alpha\nabla T\cdot v/h$ by $BT=g$. Therefore
$L S_0=N_1U$ for $L=\Delta+(2\alpha/h)\nabla T\cdot\nabla B(\,\cdot\,)$, where the last operation means $\nabla T\cdot\nabla(B S_0)$ on $S_0$. Each $Q_i$ is scalar, so $[L,Q_i]$ has order at most three. Applying $L$ to $\Delta U_i$ gives $Q_i N_1U+[L,Q_i]S_0+L(M_1U)_i$. Moving the first-order part of $L$ to the right proves \eqref{eq:product}.
\end{proof}

\begin{proposition}[Open tube]\lab{prop:tube}
For a circular magnetic axis, $[K,B]=K\psi=0$ on an open neighbourhood of the entire axis.
\end{proposition}
\begin{proof}
On the tube in Lemma~\ref{lem:mark}, $h,g$ are transverse coordinates. Both $p$ and $\Lambda$ are $u$-invariant by \eqref{eq:J}. On a smaller full tube they are smooth functions $\Pi(h,g)$ and $\mathcal B(h,g)$, obtained by restriction to the fixed disc. The chain rule and \eqref{eq:div} give
\[
 d_0y=\Pi_h S_0+\Pi_g(B S_0+Uh+2Up),\qquad
 d_0=1+2\Pi_h+g\Pi_g/h .
\]
Since $dp=0$ on the axis and $dh,dg$ are independent there, $\Pi_h=\Pi_g=0$ there. Hence $d_0$ stays nonzero and $\alpha=\Pi_g/d_0$ vanishes on the axis. The same substitution into $K\mathcal B$ gives the required expression for $z$. The matrix in \eqref{eq:product} is the identity at each axial point and uniformly positive nearby. Lemma~\ref{lem:flat} makes $Kh,Kg,y,U$ flat. The common-weight estimate of Lemma~\ref{lem:point} gives $U=0$ in a neighbourhood of each such point. The formula for $y$ recovers $W_K=0$. By compactness these neighbourhoods contain a full tube. There $K$ annihilates $h,g$ and so is a multiple $f u$ of their common tangent. Now $0=\Lie_K\beta=C\,df$ and $C$ is nonzero near the axis. Thus $f$ is a nonzero constant on a connected smaller tube, giving $K\psi=0$ there.
\end{proof}

\section{Continuation to the last magnetic surface}\lab{sec:front}

\route{III (continued)}{Starting from the symmetric tube, we show why no regular magnetic surface can stop the rotation symmetry.}

Return to the unscaled fields. Take a putative last interior level $\Sigma$ reached from the symmetric tube. Use $r=\pm(\psi-\psi_*)$, increasing outwards, and change the sign of $u$ accordingly. The profiles $P,C$ now refer to $r$. In a compact regular band set $\delta=Kr$. Equations \eqref{eq:J}, \eqref{eq:curl} and \eqref{eq:div} give
\begin{equation}\lab{eq:basic}
 B\delta=-Ur,\qquad
 |\Div U|+|\curl U|\le c(|U|+|\delta|),\qquad
 \Delta U=L_1(U,\delta)
\end{equation}
for a smooth linear operator of order at most one. Indeed $y=P'\delta$ and $z$ is linear in $\delta,Kh$. All derivatives of $W_K,\delta$ vanish on $\Sigma$ by continuity from the inside.

\subsection{The continuation problem}
The field $K$ is tangent to $\Sigma$ and cannot vanish there. At a zero, $W_K=d\delta=0$ would put both $B$ and $\nabla r$ in the one-dimensional kernel of $DK$. Thus the torus is a surface of revolution away from the rotation axis. Its meridian is a single smooth closed simple curve by connectedness. On $\Sigma$ write
\[
 B\times K=A\nabla r,\qquad B\cdot K=I_* .
\]
Both coefficients are constant there. For $A$, use $\curl(B\times K)=0$ on the open inner side and pass to the limit. For $I_*$, use $d I_*=-\iota_K d\beta$ and tangency of $J$. In fact $A\ne0$. Otherwise the magnetic orbits are rotation circles, $Bh=uh=0$ makes the speed constant, and all their minimal periods agree by transitivity of the commuting $B,u$ flows. They would have the same radius, which is impossible for a closed meridian in a half-plane.

Consequently the projection of $B$ to the meridian circle is everywhere nonzero. An open neighbourhood of a single complete rotation circle on which $W_K=\delta=0$ suffices. Saturate it by the magnetic flow $\Phi_t$ within the band. For each starting point $x$ in that neighbourhood the identity
$D\Phi_t(x)K(x)=K(\Phi_t x)$ holds first for small times and then for all times by Lemma~\ref{lem:analytic}. Differentiation recovers $W_K=0$, and $B\delta=-W_Kr$ preserves $\delta=0$. The saturation is open and covers $\Sigma$, hence contains a full collar.

Below $\norm{\cdot}_t$ denotes the $L^2$ norm with the multiplier $e^{t\phi}$, and $E_2$ is defined in Appendix~\ref{sec:estimates}. Cutoffs $\chi$ are one on a smaller neighbourhood. Terms supported on their derivatives where the solution can be nonzero are bounded by $R_t=c(1+t)^N e^{t\phi_*}$, with $\phi_*$ strictly below the minimum on a still smaller neighbourhood. This is achieved by using $\phi=e^{-L(r+\eps |x-x_0|^2)}$ at a point, replacing the square by a transverse label square on a circle and by zero on an entire torus. In each case negative $r$ is the known side. A bound by $R_t$ implies vanishing there in the smaller neighbourhood as $t\to\infty$.

\subsection{Nonconstant strength on the torus}\lab{sec:variable}
Here $g$ is nonzero somewhere, as $uh=0$. On $\Sigma$, $K=A u+d B$ with $d\,h=I_*-AC$. Applying the two fields to $h$ gives $d=0$ wherever $g\ne0$, and the product identity then gives $d=0$ everywhere. Put $Z=B\times\nabla T$. The identities $Zr=-Cg$ and $[K,Z]=W_K\times\nabla T+B\times\nabla S_0$ imply
\begin{equation}\lab{eq:Z}
 Z\delta=-h\,uS_0+g\,U\cdot u-C\,UT-C'g\delta .
\end{equation}
Indeed $Kg=W_KT+B S_0$, and the two terms introduced by replacing $W_K$ with $U$ cancel.

If $C(0)\ne0$, take a rotation circle with $g\ne0$. At each point $Z\phi$ stays away from zero locally. Integration by parts against $e^{2t\phi}f$ gives $t\norm{f}_t\lesssim\norm{Zf}_t$ for compactly supported $f$ there. Apply this to $\chi V$ for $V=(\delta,D\delta)$, differentiating \eqref{eq:Z} once. Equation \eqref{eq:basic} and the scalar estimate give
\[
 E_2(\chi U)\lesssim\norm{\chi V}_t+R_t,\qquad
 t\norm{\chi V}_t\lesssim\norm{\chi V}_t+\sqrt t E_2(\chi U)+R_t .
\]
Absorb for large $t$. Taking the union over the circle proves the required local result.

\paragraph{A characteristic circle.}
Suppose $C(0)=0$. The central field is purely meridional. At some point $g$ and the signed curvature of the meridian are both nonzero. Indeed the curvature is nonzero on an arc, and $g$ is analytic in magnetic time, nontrivial on the full meridian. By $2D_BB=\nabla T$ the normal derivative of $T$ there is nonzero. Use $r,l=T$ as coordinates on a section to $u$ near that circle. Since the return map preserves both, it is the identity. Its return time depends only on $r$ by commutation with $B$ and $Bl=g\ne0$. In a periodic angle $\theta$ we obtain
\[
 u=\nu(r)\partial_\theta,\qquad B=g\partial_l+B^\theta\partial_\theta,
 \qquad Z=-Cg\partial_r+A_1\partial_\theta .
\]
All coefficients are independent of $\theta$. For $Z$ this follows from $[u,Z]=0$ by invariance of $\beta\wedge dT=\iota_ZdV$ and integration of the angular component around the circle. On the central circle $Z=-h(\nabla T\cdot\nabla r)u/|\nabla r|^2$, so $A_1$ stays away from zero.

Let $P_0$ subtract the angular mean, $a_1=-A_1/g$, $b_1=h\nu/A_1$ and $\eta=\delta+b_1 S_0$. Then \eqref{eq:Z} gives
\[
 (C\partial_r+a_1\partial_\theta-C')P_0\eta=F_0+C F_1,\quad
 F_0=P_0(-U\cdot u+(C/g)UT-C'b_1 S_0),\quad
 F_1=P_0\partial_r(b_1 S_0).
\]
On nonconstant modes use the inverse $G_j=(ij a_1-C')^{-1}$. It and $\partial_\theta G$ are uniformly bounded on angular $L^2$, also after any fixed number of label derivatives. Set
\[
 n=P_0\eta-G F_0,\quad F_2=F_1-\partial_r(G F_0),\quad
 w=G(F_2-n_r),\qquad v=a_1w_\theta-F_2 .
\]
The equation gives $n=Cw$ and $v=-Cw_r$ wherever $C\ne0$. There
\[
 v_r+(a_1/C)v_\theta=E,\qquad E=(a_{1,r}/a_1)(v+F_2)-\partial_r F_2 .
\]
On intervals of zeros of $C$ one has $v=0$ directly. Taking the real angular inner product before passing to other zeros gives everywhere
\[
 \tfrac12\partial_r\norm{v}_{2,\theta}^2=\pair{v}{E}_\theta,\qquad
 n_r=C'w-v,\quad n_\theta=C(v+F_2)/a_1 .
\]
No rate of vanishing of $C$ is required.

To recover the mean, take $X_i=R$ or the vertical coordinate. Write $k_1=K\theta$. On the central circle $k_1$ is a nonzero constant and the section Jacobian of the two cylindrical coordinates is invertible. Thus for one choice the mean of $X_{i,r}/k_1$ stays away from zero. Average
$0=\delta X_{i,r}/k_1+S_0 X_{i,l}/k_1+X_{i,\theta}$ to solve for the mean of $\delta$ from $P_0\delta,S_0$. Differentiate this identity in $r$. To avoid a division by $C$, use $a_1 w_\theta=v+F_2$ and the zero mean of $w$ to bound $w$ by the angular Poincaré inequality. Finally $g\delta_l=-Ur-B^\theta\delta_\theta$. Thus in angular norm $(\delta,D\delta)$ is bounded by $v,U,DU$, and $E$ by $v,U,DU,D^2U$.

Use $\phi=e^{-L(r+\eps(l-l_0)^2)}$ and a label cutoff. Integrate the radial identity against $\chi^2e^{2t\phi}$ and use $-\phi_r>0$. The scalar estimate for \eqref{eq:basic} gives, after absorbing lower orders,
\[
 E_2(\chi U)\lesssim\norm{\chi v}_t+R_t,\qquad
 t\norm{\chi v}_t\lesssim\sqrt t E_2(\chi U)+R_t .
\]
The coordinate and physical measures are uniformly comparable. A finite angular partition in the scalar estimate costs at most first derivatives of $\chi U$, absorbed on the left. This proves vanishing on a neighbourhood of the entire circle.

\subsection{Constant strength with a varying first derivative}\lab{sec:first}
Write $T=T_*+r f$ and suppose $f|_\Sigma$ is nonconstant. Put $e=B/\sqrt h$, $N=\nabla r/|\nabla r|^2$, $q=eT=r v$, $v=ef$. Both $T,q$ are invariant under $u$. On the set where
$D_0=(NT)ev-v Nq\ne0$, one has
\[
 dr=\ell\,dT+m\,dq,\qquad \ell=ev/D_0,\quad m=-v/D_0 .
\]
Check this on $N,e,u$ using $eT=rv$, $eq=r\,ev$. On $\Sigma$, $D_0=f ev-v^2$. There are points where $|m|$ is arbitrarily small. A finite $e$-arc can join the values at the two extrema, since the flows of $e,u$ commute and act transitively and $uf=0$. Start at an extremum of nonzero value. If $|D_0|\le M|v|$ throughout, then $|ev|\le c|v|$ while $|f|$ stays away from zero. Uniqueness from $v=0$ keeps $f$ constant along the arc, a contradiction.

Now $[K,e]=U/\sqrt h-S_0B/(2h^{3/2})$. Hence
$\delta=\ell S_0+m(e S_0+[K,e]T)$ gives the hypotheses of Lemma~\ref{lem:factor} with $\alpha=P'm/\sqrt h$, by \eqref{eq:J}. At a sufficiently small $|m|$ the matrix in \eqref{eq:product} is positive. All quantities used to choose this point on the front are rotation invariant there by interior symmetry. The local product estimate in Appendix~\ref{sec:estimates} applies at every point of the resulting circle. It gives $U=0$, hence $\delta=0$, as required.

\subsection{Two constant coefficients}\lab{sec:two}
Assume now that $T$ and $NT$ are constant on $\Sigma$. Use smoothly varying angles $y$ in which $B=b(r)\cdot\partial_y$, $u=v(r)\cdot\partial_y$. To see this, identify the band by a transverse flow. The dual coframe to $B,u$ on each leaf is closed there by commutation. Normalize its periods on the two transported fundamental cycles and integrate from a section. The periods form a lattice of full rank since the commuting action is transitive with discrete stabilizer and compact quotient. The resulting map to the angle torus is a local diffeomorphism of degree one by its periods. The volume density depends only on $r$ by the two divergences.

Let $j=T_r$ at fixed angles. Its central value is $NT$ and is nonzero, for otherwise $\nabla T=0$ there and every complete magnetic trajectory on a compact torus would be straight. Set
\[
 \alpha=L(r)dy,\quad Lb=1,\quad Lv=0,\quad k_1=\alpha(K),
 \qquad D_1=g/j,\quad n=D_1 k_1,\quad S_1=S_0/j .
\]
Then $\delta+n=S_1$ by decomposing $dT$. Also $uD_1=0$, since $uj=-v'\cdot\partial_y T$ is itself invariant along $u$ and $j$ stays bounded on complete orbits.

\paragraph{Nonzero pairing.}
For $C(0)\ne0$ set $Z_1=B\times\alpha^\sharp$ and $-Z_1=C\partial_r+a_1u$. Write $v'=e_1 b+j_1 v$. Then $\Lie_u\alpha=e_1\,dr$ gives $[u,Z_1]=e_1(CB-hu)$, hence $ua_1=Cj_1+e_1h=0$, again by boundedness. Evaluate $[K,Z_1]r$ using first $Z_1r=-C$, then the cross product. Since $(\Lie_K\alpha)(u)=uk_1-e_1\delta$ and $(\Lie_K\alpha)(B)=-\alpha(W_K)$, one obtains
\[
 (C\partial_r+a_1u-c_0)\delta=h\,uk_1+A_0U,\quad
 c_0=C'-he_1,\quad A_0=-u^\flat+C\alpha .
\]
Substituting $\delta=S_1-n$ gives
\[
 n_r+(h+a_1D_1)uk_1/C=(c_0/C)n+
 ((C\partial_r+a_1u-c_0)S_1-A_0U)/C .
\]
Multiply by $n$ and integrate in the angles. The second term integrates to zero as the derivative $u(k_1^2/2)$ times an invariant coefficient. A radial cutoff and integration by parts with $\phi=e^{-Lr}$ now give
\begin{equation}\lab{eq:radial}
 t\norm{\chi n}_t\lesssim\norm{\chi U}_t+\norm{D(\chi U)}_t+R_t .
\end{equation}

\paragraph{Zero pairing and the sign of a geometric coefficient.}
Let $C(0)=0$. We claim $I_*\ne0$. Otherwise $B=\sqrt h\,\mathbf t$ is purely meridional on $\Sigma$ with constant speed. With $K=R e_\varphi$, arclength $s_1$ and unit tangent $\mathbf t$ of that meridian,
\[
 \frac{d\mathbf t}{ds_1}=\frac{j}{2A\sqrt h} R(\mathbf t\times e_\varphi).
\]
The integral of the left side is zero. The radial component on the right integrates to a nonzero constant times the signed enclosed area by the planar divergence theorem. This contradiction proves the claim. Thus $k_1=I_*/h$ on the front and $\sigma b_1\ge d>0$ on a smaller band for $b_1=k_1/j$ and some sign $\sigma$.

\begin{lemma}[Finite magnetic time estimate]\lab{lem:signed}
In this band $\norm{\chi\delta}_t\le c_*\norm{\chi U}_t$ uniformly for radial weights and cutoffs.
\end{lemma}
\begin{proof}
Choose a section point $x(r)$ and put $v_1=T-T(x(r))$. Every point in a small band reaches $v_1=0$ within magnetic time $|s|\le H$ for a common $H$. Indeed the section and the two flows give a local chart. Undo the magnetic time there and use $uT=0$. Translate this patch by the two flows and take a finite cover of the central torus, then shrink the band. Commutation changes the time bound by at most the finitely many fixed translations.

Use the measure $\chi^2 e^{2t\phi}dV$, invariant under $B$, omitting it from the norm notation. From $Bv_1=g$,
\[
 |v_1(x)|^2\le 2H\int_{-H}^H |g(\Phi_s x)|^2\dd s,\quad
 \norm{v_1}\le 2H\norm g,\qquad
 \pair{\delta}{g}=-\pair{v_1}{B\delta}.
\]
Here no selection of a hitting time is integrated. Since $\delta+b_1g=S_1$, $\norm{S_1}\le c\norm U$ and $\norm{B\delta}\le m\norm U$, we get
\begin{equation}\lab{eq:signed}
 d\norm g^2\le\pair{\sigma b_1 g}{g}
 =\pair{\sigma S_1}{g}+\pair{\sigma v_1}{B\delta}
 \le(c+2Hm)\norm U\norm g .
\end{equation}
Separate $\norm g=0$ before cancelling. Boundedness of $b_1$ completes the proof.
\end{proof}

Apply the div--curl estimate \eqref{eq:dc} to $\chi U$. Using \eqref{eq:basic}, the right side is bounded by $c(\norm{\chi U}_t+\norm{\chi\delta}_t)+R_t$. In the first case use $\delta=S_1-n$ and \eqref{eq:radial}, in the second use Lemma~\ref{lem:signed}. In either case the resulting cost is at most $O(t^{-1/2})$ times the left side plus $R_t$. Absorption proves vanishing throughout a smaller band. This exhausts all cases for $T$ and its first normal derivative.

\begin{proposition}[Closed rotation output]\lab{prop:closed}
A circular axis gives \eqref{eq:output} for every choice of nonzero normal of its plane.
\end{proposition}
\begin{proof}
The supremum of the symmetric flux intervals starting at the tube must be the wall, since the preceding arguments cross any interior endpoint. Continuity gives $[K,B]=K\psi=0$ up to the wall. Undo the sign convention for $r$ and allow any nonzero constant multiple of $K$. On regular levels $B\times K=A(\psi)\nabla\psi$ with smooth nonzero $A$, including the wall by the same geometric argument. At the axis $A$ is a nonzero constant on an entire tube by Proposition~\ref{prop:tube}. Extend $\log |A|$ smoothly to $\R$ by the endpoint argument of Lemma~\ref{lem:levels}, and integrate the signed exponential to obtain $F$. The critical set and definiteness are preserved since $F'$ never vanishes. The cross product is $\nabla F(\psi)$ and $\Lie_K\beta=0$ by the Killing equation and commutation. Tangency gives a complete rotation action on the closure. The pressure is a function of $F(\psi)$ by injectivity, with arbitrary extension outside its attained range.
\end{proof}

\begin{corollary}\lab{cor:iff}
For a fixed input pair, existence of a Killing output for the same equilibrium is equivalent to roundness of its axis.
\end{corollary}
\begin{proof}
Combine Corollary~\ref{cor:necessary} and Proposition~\ref{prop:closed}.
\end{proof}

\section{Necessary conditions on a noncircular axis}\lab{sec:jets}
\route{IV}{Assume from this point that the axis is noncircular. Only the common construction of steps I and II is used in deriving the transverse constraints.}
The near-axis construction of \cite{GBA} and its cylindrical and numerical developments \cite{LSI,LSPII} use the freedom in the transverse geometry to construct candidate surfaces. Here the starting point is an existing equilibrium. We return to the normalization of Lemma~\ref{lem:mark}. The argument will use finite Taylor coefficients of \emph{actual} smooth functions. Convergence of a transverse series never enters. We give the recurrence since a large expanded polynomial can obscure which coefficients are free to change from one section to another.

\subsection{A triangular construction}\lab{sec:rows}
For a polynomial or smooth germ let $[\,\cdot\,]_j$ denote its homogeneous part of degree $j$ in $X,Y$, including factorial divisors. Define
\[
 H_0=-MP'(\Psi)-IC'(\Psi),\qquad K_0=-\lambda-2C'(0).
\]
The symbol $P$ here is the pressure profile. The four identities for the position map $F$ are
\begin{align}
 \beta_i&=\frac{(I F_s+\mathcal J F)\cdot F_i}{M}
 \quad (i=s,X,Y),\qquad \beta_s=C(\Psi),\lab{eq:pull}\\
 \det(F_s,F_X,F_Y)&=M,\qquad
 \partial_X\beta_Y-\partial_Y\beta_X=H_0 .\lab{eq:rows}
\end{align}
The curl identity evaluates $\iota_JdV$ on the transverse columns using \eqref{eq:J}. For a phase shift $F(s,z)\mapsto F(s+f(z),z)$ starting at degree two, the label covector gains $C\,df$ and $I$ loses $\mathcal J f$. With $C(0)=1$, Euler's identity permits one to set the degree $j$ part of $X\beta_X+Y\beta_Y$ to any prescribed polynomial successively. At $j=2,3,4$ use respectively
\[
 0,\qquad K_0X^2Y/2,\qquad Y\int_0^X [H_0]_2(\xi,Y)\dd\xi .
\]
The phase is chosen once on the disc. It acts on all sections simultaneously.

Write $I_j=[I]_j,M_j=[M]_j$ and
\[
 P_0 X^2+P_1 XY+P_2Y^2=I_2-M_2-C'(0)\Psi,\qquad f_i=I_i-M_i\quad(i=3,4).
\]
The remaining constant data through this order are the coefficients of $M_2,M_3,f_3,f_4$, together with $a,b,\lambda,K_0,C''(0)/2$ and $P''(0)+C'(0)^2+C''(0)$. The ratio $I/M$ through degree four uses only the difference at that degree. One must form the ratio before deleting the common fourth coefficient.

\begin{lemma}[Six necessary equations]\lab{lem:rows}
For the same constants at all arclengths one obtains six vanishing differential expressions by the following recurrence. At degree $j=2,3,4$, use the radial contraction, longitudinal covector and volume in degrees $j,j,j-1$, then cancel the coefficient of $X^{j-2}Y$ in the degree $j-1$ curl discrepancy. Read the other coefficients of this discrepancy in the order
\[
 (X),\qquad(Y^2,X^2),\qquad(XY^2,Y^3,X^3).
\]
\end{lemma}
\begin{proof}
Write the unknown position term as $t_j\mathbf t+u_j\mathbf n+v_j\mathbf b$. The radial change is $jt_j$ and the change of $\beta_s$ is $2Dt_j+\mathcal Jt_j-2ku_j$, by differentiating the Frenet frame. The degree $j-1$ volume change is
$k(\partial_Xu_j-S\partial_Yu_j)+\partial_Yv_j/k$.
Thus the first two equations determine $t_j,u_j$, and the third determines $v_j$ up to $c_j X^j$. To compute the curl use the antisymmetrized derivative of \eqref{eq:pull}. The as yet unknown degree $j+1$ affects the degree $j$ label covector only by the exact form $d_z t_{j+1}$ and drops out. For $c_j X^j\mathbf b$ the term $\mathcal J(c_j X^j)$ dotted with $F_Y$ contributes $-akj c_j X^{j-1}Y$ to $\beta_Y$. In $\partial_Y\beta_X$ the terms with $\partial_X(c_j X^j)$ have no $Y$ left after differentiation, and the other terms give no $X^{j-2}Y$. The pivot is $-akj(j-1)$, nonzero. This proves uniqueness at each stage. A true solution has zero remaining discrepancies, as asserted.
\end{proof}

Call the six expressions $R,Y_3,X_3,F_1,F_2,F_3$ in order. Replace $Y_3$ by $H=Y_3-k^2 D^2R/6$ and use \eqref{eq:riccati} to eliminate torsion \emph{before} differentiating. Substitution of \eqref{eq:pull} gives the following convenient leading rows. Put
\[
 g_1=Dk/k-aS,\quad g_2=\tau+a/k^2-\lambda/2,\qquad
 p_1=8g_1/(ak),\quad q_1=-4k^2g_2/a .
\]
The coefficient of $(D^3k,D^3S)$ in $R$ is $(p_1,q_1)$. The subtraction removes the fifth derivatives in $H$, whose fourth-derivative row is
\begin{equation}\lab{eq:pivot}
 -\frac{aSk^2}6(p_1,q_1)+(-a q_1/k^3,ak^3p_1/4).
\end{equation}
These affine coefficients can be calculated without expanding the lower terms. In the recurrence differentiate a triple $(t,u,v)$ by replacing it with $(Dt-ku,Du+kt-\tau v,Dv+\tau u)$ and differentiate each solved coefficient by the product rule, retaining the derivative of its pivot. Extract the two linear coefficients after the subtraction. The determinant with the row of $DR$ is
\[
 \Delta=\frac{ak^3p_1^2}4+\frac{a q_1^2}{k^3}
       =\frac{16 k}{a}(g_1^2+g_2^2).
\]
A real point where $\Delta\ne0$ will be called ordinary. The square test here uses real values.

\subsection{The exceptional oscillator}\lab{sec:pinney}
If $g_1=g_2=0$ identically, then $W=Dk/k$ and $\tau=\lambda/2-a/k^2$. Substituting into \eqref{eq:riccati} gives
\begin{equation}\lab{eq:pinney}
 D^2k+abk=a^2/k^3 .
\end{equation}
Constant $k,S$ force constant torsion. The vector $\tau\mathbf t+k\mathbf b$ is then constant, and its dot product with the integral of $\mathbf t$ yields zero torsion. The centre $\gamma+\mathbf n/k$ is constant, giving a circle. The Pinney equation \eqref{eq:pinney} \cite{Pinney} also permits nonconstant positive periodic solutions. This is why a further order is needed.

We give the scale change explicitly. Put $f=\sqrt{ab}$ and use the embedding $f F(s/f,X,Y/f^2)$ in the new variables. Its Jacobian is unchanged. The new curvature is $k/f$ and the flux becomes $f\Psi(X,Y/f^2)$. The two coefficients are therefore $a/f^3,bf$. A spatial reflection together with $Y\mapsto-Y$ keeps the orientation of the parametrization. Reversing the flux sign then negates both coefficients as required by the cross product. We can thus arrange $a=-c,b=-1/c$ with $c>0$. Set $u_0=k^2$, $v_0=Du_0/2$, $t_0=\lambda/2$. Multiplication by $2Dk$ and integration give
\begin{equation}\lab{eq:conic}
 v_0^2=M_*u_0-u_0^2-c^2,\qquad Dv_0=M_*-2u_0,\qquad
 \tau=t_0+c/u_0 .
\end{equation}
The equation $D^2u_0=2M_*-4u_0$ makes the geometry particularly simple. For a nonconstant solution,
\begin{equation}\lab{eq:opposites}
 u_0=M_*/2+\rho\cos(2s+\phi),\qquad
 v_0=-\rho\sin(2s+\phi),\qquad \rho^2=M_*^2/4-c^2>0 .
\end{equation}
Thus $M_*>2c$. Each interior value of $u_0$ occurs with two opposite nonzero velocities. Adding and subtracting any equation $A(u_0)+v_0B(u_0)=0$ at these marks forces both Laurent polynomials to vanish on an interval. The Gram matrix of the columns of $E$ now has entries $(M_*-u_0)/c^2,-v_0/c,u_0$.

\begin{proposition}[Fifth transverse order]\lab{red:pinney}
For a nonconstant solution of \eqref{eq:conic} the position recurrence through degree five has incompatible curl coefficients.
\end{proposition}
\begin{proof}
The advantage of \eqref{eq:conic} is that a single identity along the motion gives two Laurent polynomial identities, one for each power $1,v_0$. Through second and third order the equations in Appendix~\ref{app:pinney} give
\begin{align*}
 P_1&=0,\qquad P_2=c^2(P_0-2),\\
 K_0&=M_*P_0/c+M_*t_0/c^2+2t_0^2/c+6t_0,\qquad
 P_0=1/2-t_0/c-M_*t_0^2/(2c^2).
\end{align*}
At order four two separated coefficients are multiples of the same expression
\begin{align}
 F_*={}&(M_*^2-4c^2)\bigl(-3M_*t_0^4-4ct_0^3-(M_*+4c^2)t_0^2+c^2\bigr)
           \nonumber\\
 &{}+c^4(3M_*+16ct_0).\lab{eq:pinF}
\end{align}
Their multipliers are $2t_0^2/(3M_*c^3)$ and $(M_*t_0^2-5c^2)/(6M_*c^5)$. They cannot vanish simultaneously, so $F_*=0$ even if $t_0=0$. A further combination removes the remaining profile data at this order. The same data also enter at degree five. Two contractions of the new rows with the previous ones remove them again.

Thus there are four necessary scalar equations in $M_*,c,t_0$. To exclude their common zeros put
\[
 h=1-4c^2/M_*^2,\qquad x=c^2/M_*,\qquad y=M_*t_0/c .
\]
Here $0<h<1$ and $x>0$. Appendix~\ref{app:pinney} gives the contractions and eliminates $y$ and then $x$ by resultants. Two necessary univariate equations remain. The first preserves degree 158 modulo 23. In the quotient by its reduction the Euclidean calculation for the second ends in a unit. The two equations are therefore relatively prime modulo 23. Lemma~\ref{lem:lift} gives the contradiction in characteristic zero.
\end{proof}

\subsection{The ordinary differential field}\lab{sec:field}
By Proposition~\ref{red:pinney}, a noncircle has an ordinary arc and only finitely many nonordinary marks per period by analyticity. In an ordinary chart solve $R=0$ for one third derivative and $(DR,H)=0$ for both fourth derivatives. The two possible charts agree because the differentiated equation keeps the motion on the same graph. This produces a rational autonomous vector field on seven coordinates, the jets of $k,S$ through order two and one third derivative. An isolated zero of $\Delta$ is crossed by the original analytic motion. No quotient is evaluated there without removing its singularity.

\begin{proposition}[Finite generation]\lab{prop:seven}
On a nonconstant ordinary motion, let $L_j=\C(D^i k,D^i S:0\le i\le j)$, and let $\field=\C\langle k,S\rangle_D$ be the differential field they generate. Then $\field=L_3$ and $1\le \mathfrak d:=\trdeg_\C\field\le7$.
\end{proposition}
\begin{proof}
Analytic functions on the real arclength line form an integral domain by unique continuation. Take its fraction field after complexification as complex-valued analytic functions. The chosen nonzero pivot is invertible in this field. The chart identities, cleared of denominators, extend from the arc to all arclengths. Thus $D L_3\subset L_3$ and one of its eight generators is redundant by $R=0$. A nonconstant analytic function has infinite image and cannot be algebraic over $\C$.
\end{proof}

\paragraph{The period of the measured motion.}\lab{sec:period}
The closed curve supplies a period of all the coefficients. The periods of $(k,S)$ form a closed proper subgroup of $\R$ and hence have a least positive generator. A period of $(k,\tau)$ is also a period of $W$. Indeed the translated and original Riccati solutions have a difference of opposite weak signs at a maximum and at its inverse translate, so meet and agree by uniqueness. The converse follows from \eqref{eq:riccati}. Two equal ordinary seven-coordinate states differ by a period by local uniqueness followed by analyticity. This period need not equal the length required for the spatial frame and position to return.

\paragraph{Retaining the physical data.}\lab{sec:measured}
Call a motion measured if it comes from a single input by the construction of Lemmas~\ref{lem:mark} and~\ref{lem:rows}, including the additional coefficients when degree five is needed. A counterexample therefore supplies a measured nonconstant motion. Conversely a measured motion with noncircular underlying curve contradicts existence of a Killing output by Corollary~\ref{cor:necessary}. This equivalence uses the retained physical input. A periodic orbit of the rational system alone would leave unresolved all the other rows, spatial closure and embedding, convergence or smooth realization, and the wall equations.

\section{Transcendence degree and higher-dimensional cases}\lab{sec:sectors}
\route{V}{We test the necessary equations of step IV by dimension. Section~\ref{sec:ends} treats the one-dimensional case.}
One arclength variable can carry several algebraically independent functions. For instance $s$ and $\exp s$ satisfy no polynomial relation over $\C$, as comparison of the fastest growing exponential term at $+\infty$ shows. The size of the ordinary differential system in Section~\ref{sec:field} therefore gives only a preliminary bound. We need to measure how many of its coordinates can vary independently in polynomial identities.

\paragraph{Guide to the variables.}
From here on $D$ always differentiates with respect to physical arclength. We use $X$ for the logarithmic derivative of curvature after the disc coordinates have been eliminated. In the pole calculations $c=ab>0$. The letter $d$ in a pair denotes a coordinate of velocity. The dimension is $\mathfrak d$. The following table specifies which quantities are held fixed when a row is differentiated.
\begin{center}\small
\begin{tabularx}{.985\linewidth}{@{}lXl@{}}
\toprule
Operation & Meaning & Where used\\\midrule
$D$ & Differentiate the measured functions, keeping all profile coefficients fixed. & \eqref{eq:firstfield}\\
$[\,\cdot\,]$ & Take the residue of an integral quantity at the chosen place. & Lemma~\ref{lem:log}\\
$\delta=\mu D$ & Differentiate a normalized quantity, including the scale. A dot denotes this derivative after reduction. & \eqref{eq:speeds}, \eqref{eq:actual}\\
$\nabla$ & On a quantity with factor $\mu^j$, subtract $jD\mu$ times the quantity from $\delta$. & \eqref{eq:planeparts}\\
$\partial$ & Differentiate with both scale factors held constant, then insert their values at the mark. & \eqref{eq:radder}\\
\bottomrule
\end{tabularx}
\end{center}
For example $\delta(\mu X)=\mu^2DX+(D\mu)\mu X$, whereas $\nabla(\mu X)=\mu^2DX$. A frozen identity can be evaluated at a new scale even if differentiation there does not descend to the residue field.

\subsection{Places and choice of scale}\lab{sec:select}
A valuation ring $\val$ of $\field$ contains $z$ or $z^{-1}$ for every $z\ne0$. We use rings containing $\C$. Write $[z]$ for reduction of an integral element modulo the maximal ideal. A pole means $z\notin\val$, equivalently $[z^{-1}]=0$. Constants embed in the residue field, so the characteristic is zero. A pole is an algebraic test on the differential identities. It need not be reached in real magnetic time.

Two simple rules account for many of the subsequent cancellations. Given a finite list of integral deviations, some nonzero, select one, $\sigma$, dividing every entry in $\val$ by comparability. The reduced deviations after division cannot all vanish. Also, suppose $\eta Dz/z$ is integral for all relevant nonzero $z$. If $[Lz]=0$, then $[L\eta Dz]=0$ since $L\eta Dz=(Lz)(\eta Dz/z)$. This argument differentiates the unscaled relation. It does not assume $DL=0$ or differentiate a residue class arbitrarily.

\begin{lemma}[A scale that controls every logarithmic derivative]\lab{lem:log}
Let $K$ be a differential field of characteristic zero, finite over $E(t)$ with $t$ transcendental over a subfield $E$. Choose any place over $t=0$ that is trivial on $E$. For its valuation ring $\val$, suppose
\[
 \mu\,DE\subset\val,\qquad \mu\,Dt/t\in\val .
\]
Then $\mu\,Dz/z\in\val$ for every $z\in K^\times$. In particular $\mu D$ preserves both $\val$ and its maximal ideal. It induces a derivation on the residue field, and $\mu^jD^jz/z\in\val$ for $j\ge1$.
\end{lemma}
\begin{proof}
Here one can use a discrete valuation. Indeed the integral closure of $E[t]$ in $K$ is finite. To see this, clear denominators in a field basis to make it integral. The trace pairing is nondegenerate by separability. Pairing with the integral basis elements puts every integral element in the $E[t]$-span of the trace-dual basis, since $E[t]$ is integrally closed. Localizing the integral closure at a prime over $t$ gives a discrete valuation ring, being a one-dimensional normal Noetherian local domain. Its residue field is finite over $E$. This also constructs the required places.

Write $\pi$ for a uniformizer and $\partial=\mu D$. There is a least integer $m\ge0$ such that $\delta=\pi^m\partial$ preserves the ring and its maximal ideal. Indeed the ring is a localization of a finitely generated $E[t]$-algebra. Clear the finitely many poles of the derivatives of the generators and of $\partial\pi/\pi$, then use the quotient rule for unit denominators.

If $m>0$, the derivation induced by $\delta$ on the residue field kills $E$. It vanishes since this field is separable algebraic over $E$. Hence $\delta\val\subset\pi\val$. Writing $t=u\pi^h$ with $u$ a unit, we have
\[
 h\,\delta\pi/\pi=\delta t/t-\delta u/u\in\pi\val .
\]
Characteristic zero in the residue field gives $\delta\pi\in\pi^2\val$. Thus $\delta/\pi$ still preserves the ring and its maximal ideal, contradicting minimality. We have proved $m=0$. Express any nonzero element as a unit times an integral power of $\pi$ to get the logarithmic bound. Multiplying consecutive logarithmic bounds proves the last assertion, with a vanishing derivative handled directly.
\end{proof}

\subsection{The bound on transcendence degree}\lab{sec:dimension}

The reduction has two parts. We first hold the curvature and shear and their first derivatives fixed. If an acceleration were still transcendental, it could have a pole with all four of these entries fixed in the residue field. Appendix~\ref{app:fibre} excludes such a pole. We then vary the first derivatives. A bound on the logarithmic derivative of curvature costs more to prove, but it will also eliminate an entire class of motions in the subsequent analysis.

Put
\begin{equation}\lab{eq:firstfield}
 \begin{gathered}
 X=Dk/k,\quad W=aS,\quad T=k^{-2},\quad c=ab,\quad U_*=a\tau/k^2,\\
 Z=c+W^2+DW=-2U_*+a\lambda T-a^2T^2,\qquad
 L_1=\C(k,W,X,Z)=\C(k,W,X,U_*) .
 \end{gathered}
\end{equation}
These are identities on the actual motion by \eqref{eq:riccati}.

\begin{proposition}[Radial bound]\lab{prop:radial}
At any place with $T$ small and $W$ a unit, $TX$ cannot have a pole with $Z/(TX)$ small.
\end{proposition}
Section~\ref{case:3} proves this bound from the three ordinary equations alone. It uses polynomial identities on freely differentiated jets. Neither a dimension estimate nor the existence of a derivation on the residue field enters its proof. It is important here that the assertion permits $Z$ to have a pole.

\begin{lemma}[Which observable can be independent]\lab{lem:velocity}
If $k,W$ are algebraically independent, $X$ is algebraic over $\C(k,W,Z)$.
\end{lemma}
\begin{proof}
Suppose $X$ were transcendental over that field. Let $E=\C(W,Z)$ if $Z$ is transcendental over $\C(k,W)$, and $E=\C(W)$ otherwise. Then $k$ is transcendental over $E$, and $Z$ is algebraic over $E(k)$. Choose $m\ge0$ so that $k^{-m}Z$ satisfies a monic polynomial regular at $1/k=0$. Indeed in a monic relation of degree $n$, the coefficient of degree $n-j$ acquires a factor $k^{-mj}$, enough to remove its pole for $m$ large.

Set $u=X/k^{m+3}$. The pair $k,u$ is algebraically independent over $E$. Extend it to a transcendence basis of $\field$ over $E$. Take a place over $1/k=0$ keeping every other basis element and $E$ in the coefficient field, as in Lemma~\ref{lem:log}. Then $W,u$ are units and $k^{-m}Z$ is integral by its monic equation. But
\[
 TX=k^{m+1}u,\qquad Z/(TX)=k^{-1}(k^{-m}Z)/u .
\]
The first is a pole and the second is small, contradicting Proposition~\ref{prop:radial}.
\end{proof}

\begin{proposition}[Dimension and closure under differentiation]\lab{prop:dim}
The field $\field$ is finite over $L_1$, and
\[
 \field=L_2,\qquad 1\le \mathfrak d=\trdeg_\C L_1\le3 .
\]
If $\mathfrak d=3$, then $k,W,U_*$ are algebraically independent.
\end{proposition}
\begin{proof}
By Lemma~\ref{lem:accel}, $L_2/L_1$ is finite. For $z\in L_2$ take its monic minimal polynomial $\sum c_i t^i=p(t)$ over $L_1$. Differentiate $p(z)=0$ to get
\begin{equation}\lab{eq:separate}
 Dz=-\frac{\sum_i (Dc_i) z^i}{p'(z)}\in L_2.
\end{equation}
Indeed $DL_1\subset L_2$ and $p'(z)\ne0$ by separability. Thus $L_2$ contains every higher derivative. The lower bound follows from nonconstancy.

If $k,W$ are dependent and one is nonconstant, the other is algebraic over its rational function field. The same differentiation formula then expresses its derivative using the two functions and one derivative, so $\mathfrak d\le2$. If both are constant, so is the motion. For independent $k,W$, Lemma~\ref{lem:velocity} gives $\mathfrak d\le3$ with equality only if $Z$ is transcendental over $\C(k,W)$. Equation~\eqref{eq:firstfield} gives the assertion about $U_*$.
\end{proof}

\subsection{Comparing curvature with the speed of differentiation}\lab{sec:speeds}
In dimension three take a place of $\field$ over $1/k=0$ with coefficient field $\C(W,U_*)$. This is possible by Proposition~\ref{prop:dim}. The three triangular combinations $\mathcal P,\mathcal H,\mathcal G$ in Appendix~\ref{app:polar} remove the highest derivatives and separate growth due to large curvature from growth due to rapid differentiation. For the following computation write
\begin{equation}\lab{eq:speeds}
 T=k^{-2},\quad c=ab,\quad Z=c+W^2+DW,\quad Y=DZ/Z+2X .
\end{equation}
By \eqref{eq:firstfield}, $Z=-2U_*+a\lambda T-a^2T^2$. Consequently $w=[W]$ and $s=[Z]=-2[U_*]$ are independent. In particular $Z$ is a unit. If $\mu,\mu X,\mu Y$ are integral then $\mu DU_*$ and $\mu DW$ are integral, so Lemma~\ref{lem:log} applies. Write a dot for the induced residue derivation of $\mu D$ when the scale $\mu$ is specified. In particular for $z_j=[\mu^j D^j z]$ and $\ell=[D\mu]$ we have
\[
 \dot z_j=z_{j+1}+j\ell z_j
\]
whenever the entries are defined. This accounts for the derivative of the chosen scale.

\begin{proposition}[A single place and scale]\lab{prop:scale}
At this place at least one of $X,DU_*$ has a pole. Choose $\eta$ as the reciprocal of the larger of the two in the valuation ordering, choosing $1/DU_*$ in a tie. Then
\[
 \eta/T\in\val,\qquad TX\in\val^\times,\qquad [\eta DU_*]\ne0 .
\]
If $[\eta/T]=0$, then $[\eta X]=0$ and $\eta DU_*=1$.
\end{proposition}
Proposition~\ref{prop:radial} already makes $TX$ integral since $Z$ is a unit. We prove the remaining assertions in four steps. A monomial of weights $(i,j)$ in Appendix~\ref{app:weights} becomes integral on multiplication by $k^{-i}\mu^j$ at any controlling scale. We will compare the surviving terms of the same three zero equations. The strict inequalities in the weight table are what permit taking residues.

\paragraph{Step 1. The derivative cannot be regular.}
If $X,Y$ are integral, use $\mu=1$. Divide the three rows by $k^4 Z^2,k^6 Z^3,k^6 Z^4$ respectively. Equations~\eqref{eq:largest} give their residues, with $X,Y,DX,DY$ read as $x,y,\dot x,\dot y$ and $Z,W$ as $s,w$. Here
\[
 \dot w=s-c-w^2,\qquad \dot s=s(y-2x).
\]
The second equation gives $y=(c-5s+5w^2)/(13w)$. Insert this and its derivative into the first, which is linear in $x$.

Here is a short way to check that the coefficient of $x$ is nonzero and that the third equation is inconsistent. Evaluate the rational expressions at $s=0,w^2=-c$. At this point both displayed derivatives vanish, $y=4w/13$, and the coefficient of $x$ is $2w-8y=-6w/13\ne0$. Hence the first equation determines $x$ rationally and regularly at this point, giving $x=47w/26$ there. Its derivative is zero there as well. The third equation divided by $w^2$ would now give
\[
 0=-\frac72-\frac{22\cdot47}{26}+\frac{37\cdot4}{13}
      +4\left(4\left(\frac{47}{26}\right)^2
       -6\frac{47}{26}\frac4{13}+8\left(\frac4{13}\right)^2\right)
   =\frac{3407}{338}.
\]
This is a test of a rational identity in two independent variables. The factors of $s$ were cancelled in the function field before evaluation. No such point of the physical motion is assumed.

\paragraph{Step 2. A speed slower than $k^2$ is impossible.}
Take $\mu=\eta$. We have $[\mu]=0$. Put $x=[\mu X]$, $y=[\mu Y]$, $d=[\mu^2DX]$, $e=[\mu^2DY]$. At least one of $x,y$ is nonzero by the choice of $\eta$ and \eqref{eq:speeds}. Suppose $[T/\mu]=0$. Multiplying $\mathcal P,\mathcal G$ by $\mu^2T^2,\mu^2T^3$ respectively leaves only the terms of derivative weight two in \eqref{eq:largest}. For instance the contribution of $(i,j)=(0,4)$ to the first carries $(T/\mu)^2$. Thus
\[
 e=2xy-2y^2,\qquad d=4x^2-6xy+8y^2.
\]
If $x=0$, then $d=\dot x-\ell x=0$, forcing $y=0$. We may therefore multiply the scale by a unit and take $\mu=1/X$, so $x=1$, $\ell=-d$. The residue equations become
\begin{equation}\lab{eq:slowflow}
 \dot w=0,\qquad \dot s=s(y-2),\qquad
 \dot y=-2y(1-2y+4y^2).
\end{equation}

We show first that $y=0$. The residue field is finite over $\C(w,s)$. Were $y$ transcendental over $\C(w)$ it would also be finite over $\C(w,y)$. Divide the derivation by $\dot y$. The logarithmic derivative of the norm of $s$ down to $\C(w,y)$ would be a positive integer multiple of
\[
 \frac{2-y}{2y(1-2y+4y^2)} .
\]
Indeed the logarithmic derivative of a norm is the trace of the logarithmic derivative, by differentiating the product over embeddings in characteristic zero. The displayed rational function has nonreal residues $-1/2\pm i/(4\sqrt3)$ at the two nonreal poles. A rational logarithmic derivative has integer residues by factorization. Hence $y$ is algebraic over $\C(w)$ and $\dot y=0$.

If $1-2y+4y^2=0$, then $d=2-2y$. Write $m,h$ for the positive orders of $\mu,T$. The unit $\mu^h/T^m$ has a nonzero residue with logarithmic derivative $-hd+2m$. By the same norm argument with parameter $s$, its ratio to $y-2$ must be rational. Yet the ratio is $2h+2(h+m)/(y-2)$, which is nonreal. This proves $y=0$.

It follows successively that $d=4$, $[\mu^3D^2X]=32$, $[\mu^4D^3 X]=384$, and all correspondingly scaled $Y$ derivatives have zero residue. Put $q=T/\mu^2$. In $T^3\mathcal H$ the only possible terms of size at least one or $q^2$ are displayed below, with an error in $(1,q^2)\mathfrak m$, where $\mathfrak m$ denotes the maximal ideal and $(1,q^2)$ the fractional ideal they generate.
\begin{equation}\lab{eq:slowH}
 0=Z^3(-c+5Z-5W^2+13WY)+48a^2Zq+3840a^2Zq^2
       \pmod{(1,q^2)\mathfrak m}.
\end{equation}
Indeed \eqref{eq:mixed} gives the values $24$ and $480$ after removal of its two prefactors. The remaining terms carry an extra $\mu$ or $T$, using $T/\mu\in\mathfrak m$. This proves $Y\in(1,q^2)\val$. Multiplying \eqref{eq:slowH} by $\mu$ and using $[\mu Y]=0$ gives $\mu q^2\in\mathfrak m$ (divide first by $q^2$ if $q$ is a pole). In $\mu T^2\mathcal P$ the term of weight $(0,4)$ is thus small. The first row of \eqref{eq:largest} gives
\[
 \mu DY=2Y-w/2\pmod{(1,q^2)\mathfrak m},
\]
where the constant term is read using its lift $W$. Here $\mu Y^2$ is small relative to $(1,q^2)$.

If $q$ is a pole then $z=[Y/q^2]$ satisfies $13w s^2 z+3840a^2=0$. Since $[\mu Dq/q]=6$, we have $\dot z=-10z$, whereas $\dot s=-2s$. Differentiation gives a contradiction. If $q$ is integral, put $z=[Y]-w/4$, $q_0=[q]$. Then $\dot z=2z$, $\dot q_0=6q_0$. Dividing \eqref{eq:slowH} by $Z$ and reducing gives
\[
 s^2(-c-7w^2/4)+5s^3+13w s^2 z+48a^2q_0+3840a^2q_0^2=0 .
\]
The five terms have distinct derivative eigenvalues $-4,-6,-2,6,12$. Applying the product of the four operators $\partial-\lambda$ for the eigenvalues other than $-6$, with $\partial$ the dot derivation, isolates the nonzero term $5s^3$. This contradiction proves $\eta/T\in\val$.

\paragraph{Step 3. The varying observable.}
When $[\eta/T]=0$, the equality $\eta X=(\eta/T)(TX)$ gives $[\eta X]=0$. Thus the choice of scale gives $\eta DU_*=1$.

It remains to exclude $[\eta DU_*]=0$ when $\eta/T$ is a unit. Here $\mu=\eta=1/X$. The induced derivation kills $w,s$ and hence the entire residue field by separability. Put $b_0=[\mu/T]$. Its derivative gives $\ell=-2$. The scaled residues of $X,DX,D^2X,D^3X$ are $1,2,8,48$, respectively. For $J=k^2 Z$ those of $J,DJ,D^2J,D^3J$ are the same list multiplied by $C=b_0s$. Substitution into $P_8$ in \eqref{eq:nullparts} gives $C^2=-4a^2$. Thus $C$ is a complex constant.

Set $F=J-CX$. Then $[\mu F]=0$. If $F$ has a pole, $\rho=[\mu DF/F]$ is positive rational. Indeed writing $T$ and $F$ as powers of the uniformizer times units gives $\rho=-2\,\operatorname{ord}(F)/\operatorname{ord}(T)$ since all unit logarithmic derivatives reduce to zero. Thus $[\mu^2D^2 F/F]=\rho(\rho+2)$. In $P_8$ the substitution $J=CX$ gives zero for arbitrary jets of $X$. Substitute $J=CX+F$, multiply by $\mu^3/F$ and reduce. Quadratic terms in $F$ are small since $[\mu F]=0$. The remaining linear term is $4C(\rho+2)^2$, impossible.

If $F$ is integral, set $z=[F]$. All its positive derivatives multiplied by the corresponding powers of $\mu$ reduce to zero. Substituting $J=CX+F$ in \eqref{eq:nullparts} and multiplying by $\mu^3,\mu^4$ gives
\[
 16Cz+8b_0a^2-64a^2w=0,\qquad
 576a^2z+24Cb_0a^2+576Ca^2w=0 .
\]
Again $H_{10}$ vanishes identically at $J=CX$. Adding nine times $C$ times the first equation to the second gives $96Cb_0a^2=0$, a contradiction.

\paragraph{Step 4. The curvature derivative cannot be too small.}
Suppose $[TX]=0$. We have $[\eta X]=0$ and $[\eta Y]\ne0$. Take $\mu=1/Y$ and $b_0=[\mu/T]$. Then $T\mu^jD^jX$ is small for $j\ge0$. Use the first and third equations with factors $T^2\mu^2,T\mu^4$, respectively. To check the error, a monomial of weight $(i,j)$ with $n$ occurrences of $X$ or its derivatives costs at most $k^{i+2n}\mu^{-(j-n)}$, with strict improvement when $n>0$. Outside the retained entries $(4,2)$ in $\mathcal P$ and $(6,2),(2,4)$ in $\mathcal G$, the bounds are $j-n\le 2,4$ and $i+2j\le8,10$ respectively. Equality in the latter bound requires $n>0$ there. This follows termwise from the table and the pure curvature parts in \eqref{eq:top9}.

The first row gives $[\mu^2 DY]=-2$, whence $\ell=2$ and $[\mu^3D^2 Y]=8$. The last equation in \eqref{eq:mixed} has value $12$ after removing its prefactor and substituting these values and zero for the scaled curvature jets. Thus the third row gives
\[
 32b_0^2s^4+32a^2s^2=0 .
\]
In particular $b_0s$ is a nonzero complex constant. Yet $\dot b_0=2b_0$ and $\dot s=s$, impossible. This proves $X\ne0$ and $1/(TX)\in\val$, completing the proof of Proposition~\ref{prop:scale}.\hfill$\square$

\begin{claim}[Lower-dimensional selection]\lab{red:selection}
In dimension two there is a pole of $k$ with $[W]$ transcendental over $\C$ and $\tau/k$ integral. In dimension one $k,W,k^2W$ are each nonconstant.
\end{claim}
When $k,W$ are independent in dimension two, taking a pole over $\C(W)$ retains one independent observable. The other assertions involve the physical equations.
\scope{The elementary choice of a pole accounts only for the independent case. The remaining projection, the bound on the torsion ratio and the three nonconstancy statements are inputs to the following exposition. Section~\ref{sec:formal} identifies the formal exclusions used for these dimensions.}

\subsection{The seven alternatives}\lab{sec:cover}
It is useful to make the decisions in their mathematical order. The transcendence degree gives three choices. Only the largest one requires a further division by relative speed. We include the radial possibility in the table to show where Proposition~\ref{prop:radial} has already been used. In dimension three Proposition~\ref{prop:scale} leaves $\eta/T$ either a unit or small, where $T=k^{-2}$. When it is small we shall obtain a planar position and its successive derivatives. The radial bound makes the position finite. The quadratic form is $x^2+s^2$. Its zero set over a complex residue field contains the entire line $(x,s)=(is,s)$, so positivity of a real square cannot be used here.

\begin{center}\small
\begin{tabularx}{.98\linewidth}{@{}clXc@{}}
\toprule
$\mathfrak d$ & Relative speed & Further decision & Case\\\midrule
1 & & Compare places of the same curve. & \hyperref[case:0]{0}\\
2 & & Retain one independent residue. & \hyperref[case:1]{1}\\
3 & $\eta/T$ a unit & Compare the leading motion with its first correction. & \hyperref[case:2]{2}\\
3 & $\eta/T$ small & A pole of the first coordinate is excluded by the radial bound. & \hyperref[case:3]{3}\\
 & & The position is finite and $x^2+s^2=0$. & \hyperref[case:4]{4}\\
 & & The position is non-null and the acceleration vanishes. & \hyperref[case:5]{5}\\
 & & The position is non-null and the acceleration is nonzero. & \hyperref[case:6]{6}\\\bottomrule
\end{tabularx}
\end{center}
The table classifies a choice of place. Uniqueness of that choice is unnecessary.

\paragraph{From three scalar rows to two vectors.}
Work at the faster scale $[\eta/T]=0$. Since $[\eta X]=0$ and $\eta DU_*=1$, we have $[\eta DZ]=-2$. Replace $\eta$ by $\mu=-2/DZ$. The ratio $\mu/\eta$ is a unit of residue one. Define
\[
 u=\frac{\mu}{aT},\quad x=2aT(X-W),\quad s=Z-a^2T^2,\qquad
 (x_j,s_j)=(2aT\mu^jD^j X,\ \mu^jD^j Z)\quad(j\ge1).
\]
The two small shifts in $x,s$ remove terms that would otherwise contaminate a later linearization. All these symbols are local to this calculation. Write
\[
 \begin{array}{c|ccccc}
 \text{Pair}&R&V&A&J&M\\\hline
 \text{Index}&0&1&2&3&4\\
 \text{Coordinates}&(x,s)&(d,p)&(f,q)&(z,r)&(m,n)
 \end{array}
\]
Here $p=-2$ exactly. Write $L=R\cdot V$, $C=V\times R$, $N=R\cdot R$, $B=V\cdot V$, and $H=A\times R$, using the planar determinant. Throughout the fast case $\delta=\mu D$ preserves the valuation ring and its maximal ideal. Assign degree $j$ to entries of the $j$th pair and degree one to $u$. The derivative on an expression of degree $j$ will be $\nabla=\delta-jD\mu$. With this convention the product rule holds across degrees.

The three zero rows in \eqref{eq:poleforms} are now multiplied by $T^2\mu^2/4,T^2\mu^3/(4a),T\mu^4/(8a^2)$ and called $P_*,H_*,G_*$. Their terms independent of $u$ are
\begin{equation}\lab{eq:planeparts}
 P^{(0)}=R\cdot A+B,\qquad
 H^{(0)}=J\times R+A\times V,\qquad
 G^{(0)}=V\cdot J+A\cdot A .
\end{equation}
Appendix~\ref{app:plane} derives these parts and their first two corrections.

\paragraph{When the first coordinate has a pole.}
In this case divide the position by $2aTX$ and choose a new scale for derivatives. This is case 3, treated in Section~\ref{case:3}. The advantage of treating it separately is that we only need a bound on polynomial degrees at infinity. We shall never differentiate a residue at the new scale.

\paragraph{When the position is finite.}
All pairs are integral by Lemma~\ref{lem:log}, and $x$ is a unit since $TX$ is a unit. Temporarily use the same letters for residues and write $\ell=[D\mu]$. For example
\[
 \dot R=V,\qquad \dot V=A+\ell V,\qquad
 \dot A=J+2\ell A,\qquad \dot J=M+3\ell J,\qquad q=-\ell p .
\]
In addition to \eqref{eq:planeparts} we have $R\cdot J+3V\cdot A=0$ from $\nabla P_*$. If $N=0$, $x=is$ for a complex constant $i$ with $i^2=-1$. Differentiation gives $d=ip,f=iq,z=ir$. This is case 4.

\begin{lemma}[Motion at a non-null position]\lab{lem:motions}
For $N\ne0$ the acceleration is parallel to $R$. The two possibilities are
\[
 \begin{array}{ll}
 A=J=M=0,\quad d=ip,\quad \ell=0,\quad i^2=-1,&\text{or}\\[2pt]
 L=0,\quad A=\alpha R,\quad J=\alpha V,\quad M=\alpha^2R,\quad
 \alpha=-p^2/x^2.&
 \end{array}
\]
\end{lemma}
\begin{proof}
Put $U=V\cdot A$. Resolve $V,A,J$ along $R$ and its perpendicular. The four equations give
\[
 NB=L^2+C^2,\quad NU=CH-LB,\quad 4LU=H^2,\quad
 (NH-2LC)^2=-4L^4 .
\]
Indeed $N(A\times V)=HL+BC$ gives $C(A\times V)=LU+B^2$. In $NG^{(0)}$ the terms are therefore $-3LU-(LU+B^2)+H^2+B^2$, giving the third identity, and the fourth follows from the first three.

If $H\ne0$, then $L\ne0$ and $i=(NH-2LC)/(2L^2)$ is a complex square root of $-1$. With $Z_1=x+is$, $T_1=-iC/(2L)$ we have
\[
 Z_1\ne0,\qquad \dot Z_1/Z_1=\dot T_1=-iH/(2L)\ne0 .
\]
Indeed $\dot L=\ell L$, $\dot C=H+\ell C$, and $(d+ip)(x-is)=L-iC$. Since $\dot w=0$, $T_1$ is transcendental over $\C(w)$. The residue field is finite over $\C(w,T_1)$. Dividing the derivation by $\dot T_1$ and taking the norm of $Z_1$ would give a rational function of $T_1$ with nonzero constant logarithmic derivative. A rational logarithmic derivative tends to zero at infinity. Thus $H=0$.

Write $A=\alpha R$. Now $\alpha L^2=0$. If $\alpha=0$, then $B=0$ and $q=0$, and differentiation gives the first alternative. Otherwise $d=-sp/x$ and $\alpha=-B/N=-p^2/x^2$. Also $\ell=-q/p=-d/x$ and $\dot\alpha=2\ell\alpha$. Differentiating $A=\alpha R$ and then $J=\alpha V$ proves the second alternative.
\end{proof}

\subsection{One identity excludes both non-null motions}
For the full, unreduced rows form
\begin{align}
 \mathcal B={}&N\nabla G_*-L\nabla^2P_*-C\nabla H_*
    -3(R\cdot J+V\cdot A)P_* \nonumber\\
 &{}-3H H_*+6L G_*+B\nabla P_* .\lab{eq:planarB}
\end{align}
Its term of degree zero in $u$ vanishes identically. One can find this combination by first cancelling the terms in $M$ using the two directions through $R$, and then collecting coefficients of $J,A$. Appendix~\ref{app:plane} gives the product calculation. The quotient $\mathcal B/u$ is therefore a regular expression at this place. It is zero on the motion because $u$ is nonzero in the field.

\paragraph{Case 6. Nonzero acceleration.}\lab{case:6}
In the second alternative of Lemma~\ref{lem:motions} the coefficient of $u$ in \eqref{eq:planarB}, evaluated at $T=0$, is
\[
 [\mathcal B/u]=\frac{p^4(x^2+s^2)^2}{2x^3}.
\]
This is nonzero. The formula is obtained by the seven products in Appendix~\ref{app:plane}, using only the first correction of the three rows. Thus the leading motion cannot be lifted.

\paragraph{Case 5. Zero acceleration.}\lab{case:5}
We need one more order here. Return to field elements and fix the root $i$ from the first alternative of Lemma~\ref{lem:motions}. Let $\mathfrak d$ be the ideal of $\val$ generated by
\[
 v=d-ip,\quad f,q,z,r,m,n,\quad u .
\]
It is nonzero since $u\ne0$ and is contained in the maximal ideal $\mathfrak m$. We compute modulo $\mathfrak m\mathfrak d$. Products of two deviations disappear. Both ideals and their product are preserved by $\delta$ since every nonzero generator has integral logarithmic derivative. This is why a linearized equation here can itself be differentiated.

The six rows $P_*,\nabla P_*,H_*,\nabla H_*,G_*,\nabla G_*$ have a minor $8p^4(x-is)^2$ in columns $f,m,n,r,v,z$. It is a unit. The resulting solution modulo $\mathfrak m\mathfrak d$ is
\begin{align*}
 f&\equiv iq+up(5ix-s)/2,&m&\equiv n\equiv0,\\
 r&\equiv-7iup^2/2,&z&\equiv up^2/2,\\
 v&\equiv u(-3x^2+5ixs-2s^2)/4+q(-x+is)/(2p).
\end{align*}
The additional equation $\mathcal B/u=0$ gives
\[
 16q\equiv-up(27x+26is).
\]
The underlying coefficient identity at zero deviation is exact in $T$ (Appendix~\ref{app:plane}). This matters because $T/u$ need not be integral. Since $\ell=0$, $\delta u\equiv0$, $\delta q\equiv r$ and the reductions of $\delta x,\delta s$ are $ip,p$. Differentiating the last equation gives $16r\equiv-53iup^2$, whereas the first system gives $16r\equiv-56iup^2$. Hence $u\equiv0$, then $q\equiv0$, and every generator belongs to $\mathfrak m\mathfrak d$. A nonzero generator of smallest order cannot do so. This contradiction excludes the first alternative.

\subsection{Case 3. A pole of the first coordinate}\lab{case:3}

We prove Proposition~\ref{prop:radial}. Suppose $T$ is small, $W$ is a unit, $TX$ has a pole and $Z/(TX)$ is small. The failure of the finite chart is informative. We know which coordinate is large, so we can use its reciprocal as a length scale. A second choice is needed for time. If the motion is very fast on the new length scale, the first correction to the planar equations still detects it. At the remaining speed the equations admit a whole family of leading solutions. In that case we must measure displacement from the family, including its dependence on the small position coordinate.

\paragraph{Two scales at one point.}
Put $\beta=(2aTX)^{-1}$. Both $\beta$ and $\beta Z$ are small by hypothesis. No bound on $Z$ separately is needed. Take the reciprocal $\sigma$ of a largest member of the list
\[
 (a\beta T)^{-1},\qquad DX/X,\qquad \beta DZ .
\]
Here largest means that division by it makes the whole list integral. Denote the resulting triple by $(E,d,p)$. Thus $E=\sigma/(a\beta T)\ne0$ and at least one entry equals one. Replace the pairs of the finite chart by
\begin{equation}\lab{eq:radcoords}
 x_j=2a\beta T\sigma^j D^j X,\qquad s_j=\beta\sigma^jD^jZ
 \qquad(0\le j\le6).
\end{equation}
Use the names $(x,s),(d,p),(f,q),(z,r),(m,n)$ as before, followed by $(l,h),(j_6,k_6)$. At the chosen point $x=1$ and $s$ is small. Form the three rows $P,H,G$ by multiplying \eqref{eq:poleforms} by
\[
 \frac{\beta^2T^2\sigma^2}{4},\qquad
 \frac{\beta^2 T^2\sigma^3}{4a},\qquad
 \frac{\beta^2 T\sigma^4}{8a^2},
\]
respectively. For differentiation only, freeze $\sigma,\beta$ as auxiliary constants. The product rule for $\partial=\sigma D$ is
\begin{align}
 \partial x_i&=x_{i+1}-Exx_i,&\partial s_i&=s_{i+1},\nonumber\\
 \partial E&=E^2x,&\partial T&=-ExT,&
 \partial W&=aET\big(s-\beta(c+W^2)\big).\lab{eq:radder}
\end{align}
The rule for $x_0$ is used before setting $x=1$. Indeed the identities for the measured motion hold with arbitrary constant scale factors, which can be evaluated after taking the indicated derivatives. There is no need for $\sigma D$ to preserve the valuation ring.

\begin{lemma}[A bound from one quadratic]\lab{lem:radbound}
All seven pairs in \eqref{eq:radcoords} are integral.
\end{lemma}
\begin{proof}
By the monomial calculation in Appendix~\ref{app:rad}, the rows are polynomials in the normalized variables over the valuation ring. Give each pair its index as weight, and all other variables weight zero. The weights in $P,H,G$ are bounded by $2,3,4$, respectively. The rule \eqref{eq:radder} increases a bound by at most one.

In $P$ the coefficients of $f,q$ reduce to $1,0$. In $\partial P,H$ those of $z,r$ form the matrix
$\left(\begin{smallmatrix}1&0\\0&-1\end{smallmatrix}\right)$ after reduction. These entries involve only integral lower coordinates. Thus $f=f_0+f_1q$ with $f_0,f_1$ integral and $f_1$ small. Both $z,r$ are also affine in $q$ with integral coefficients. In $G$ they enter linearly with coefficients independent of $f,q$. The part quadratic in $f,q$ reduces to $f^2+q^2$. Consequently the remaining equation is $Aq^2+Bq+C=0$ with $A$ a unit and $B,C$ integral. If $q$ were a pole, $q=-A^{-1}(B+C/q)$ would be integral, a contradiction. This proves the assertion through the third pair. In $\partial^iP,\partial^{i-1}H$ for $i=2,3,4$ the new pair has the same invertible matrix. Induction finishes the proof.
\end{proof}

\paragraph{The very fast limit.}
Suppose $[E]=0$. We will use the cancellation \eqref{eq:planarB} again. Take for its position
\[
 \widetilde R=(x-2a\beta TW,\ s-a^2\beta T^2).
\]
Use the higher pairs without further change and replace $\nabla$ by $\partial$ in the formula. Denote the result by $\widehat{\mathcal B}$. Its constant term in $E$ vanishes identically, since the shifted rows have precisely the three planar parts. Hence
$F=\widehat{\mathcal B}/E$ and $\partial F$ are polynomial identities on the motion. This step uses $E\ne0$ before reduction.

Use the nine rows $\partial^iP$ for $0\le i\le4$ and $\partial^iH$ for $0\le i\le3$ to remove all but $d,p,q$ in residue. Appendix~\ref{app:rad} gives the elimination. The three conditions $G,F,\partial F$ become
\begin{align*}
 (q-2dp)^2+4d^4&=0,\\
 13d^4+14d^2p^2+20dpq+p^4-9q^2&=0,\\
 39d^5+50d^3p^2-40d^2pq+11dp^4-11dq^2-12p^3q&=0 .
\end{align*}
These symbols denote residues in this display. If $d=0$, the first two equations force $q=p=0$, contrary to the normalization. Otherwise rescale $\sigma$ by a unit to make $d=1$. The equations are homogeneous for weights $1,1,2$ on $d,p,q$. Write $q=2p+2i$, $i^2=-1$, and $p=it$. The last two equations become
\begin{equation}\lab{eq:direction}
 (t+1)(t^3-t^2-17t+49)=0,\qquad
 (t+1)^2(13t^2-2t-83)=0 .
\end{equation}
Their monic greatest common divisor is $t+1$ by Euclidean division. Thus $q=0$, $d=ip$, and back substitution makes all pairs from index two on vanish in residue.

Now choose the unit multiple of $\sigma$ for which $p=1$ exactly. Set $v=d-i$. Take the ideal generated by
\[
 v,f,q,z,r,m,n,l,h,E
\]
in $\val$. All entries are small. Reduce the equations modulo the product of this ideal with $\mathfrak m$. At zero deviations the equations vanish identically for all $\beta,T$, as proved in Appendix~\ref{app:rad}. Thus we can evaluate their linear coefficients at $\beta=T=s=0$. The six polynomial equations computed for the straight motion in Appendix~\ref{app:plane} apply, now at $x=p=1$. Two further rows give $l=h=0$ to this order. The result is
\[
 f\equiv iq+5iE/2,\quad r\equiv-7iE/2,\quad z\equiv E/2,\quad
 v\equiv-3E/4-q/2,\quad m\equiv n\equiv l\equiv h\equiv0 .
\]
After substitution $F,\partial F$ give, respectively,
\begin{equation}\lab{eq:rdiff}
 i(16q+27E)\equiv0,\qquad 3E\equiv0 .
\end{equation}
Here the derivative was taken in the original polynomial identities. These two congruences make every generator zero to first order. Since $E\ne0$, a generator of smallest order gives the required contradiction.

\paragraph{A family of centres at finite speed.}
We may now take $\sigma=a\beta T$, so $E=1$ at the mark. The same nine rows eliminate nine unknowns. The last four equations $G,\partial G,\partial^2G,\partial^3G$ force
\begin{equation}\lab{eq:radpoint}
 [d]=0,\qquad 2[p]^2=1,\qquad [q]=-3[p].
\end{equation}
For clarity, the calculation in Appendix~\ref{app:rad} reduces these equations to two univariate resultants of degree 23. They have just the common factor $d$. In particular no root with a vanishing pivot has been discarded.

Knowing the point \eqref{eq:radpoint} alone is insufficient. The terms proportional to $s=\beta Z$ may be much larger than the first term proportional to $\beta T$. A centre depending on $s$ removes these larger terms all at once. Put $\nu=p+2s$ in the field and introduce the auxiliary derivation
\[
 \mathcal D\xi=\upsilon(\upsilon-\nu),\qquad
 \mathcal D\upsilon=\xi(\nu-\upsilon),\qquad \mathcal D\nu=0 .
\]
It preserves $\xi^2+\upsilon^2$. Define the centre pairs by evaluating
\begin{equation}\lab{eq:radcenter}
 (\mathcal D^i\xi,(\mathcal D-\xi)^i\upsilon)
 \quad\text{at}\quad (\xi,\upsilon)=(1,s).
\end{equation}
In particular the vertical velocity is $\nu-2s=p$. To see how the circle enters, use only the parts of $P,H,G$ independent of $\beta,T$. On the family \eqref{eq:radcenter}, before evaluation at $(1,s)$, the first two vanish identically and the third is
\[
 \left(\nu^2-\frac{\xi^2+\upsilon^2}{2}\right)
 \frac{(\xi^2+\upsilon^2)(2\xi^2+\nu\upsilon-\upsilon^2)}2 .
\]
The invariance of the first factor makes every differentiated row divisible by it as well. This is a circle in an auxiliary plane of coefficients. No circularity of the magnetic axis has been used.

\begin{lemma}[The displaced family cannot satisfy the first correction]\lab{lem:radial}
The finite speed alternative is impossible.
\end{lemma}
\begin{proof}
Use the eleven differences from \eqref{eq:radcenter} at indices $1$ through $6$ horizontally and $2$ through $6$ vertically. Include the two entries
\[
 C_*=\nu^2-(1+s^2)/2,\qquad \eps=\beta T.
\]
All have zero residue by \eqref{eq:radpoint} and the nine uniquely solved equations. Divide them by a common dominant member and take residues. The column so obtained is nonzero since $\eps\ne0$. The neglected terms of the rows belong to $\eps\mathfrak m$ after removing the principal part and the coefficient of $\beta T$. Products of two differences vanish after division and reduction.

Write $n_*=[\nu]$. In the normalized column write each vertical difference as $n_*$ times a new unknown. Replace the last two coordinates $(C_0,\eps_0)$ by
$(C_1,E_1)=(C_0-a\lambda n_*\eps_0,aw\eps_0)$, where $w=[W]$. These changes are invertible since $2n_*^2=1$ and $aw\ne0$. The same nine pivots leave just the horizontal velocity difference $d_1$, the new vertical acceleration difference $q_1$, and $C_1,E_1$. As calculated in Appendix~\ref{app:rad}, their equations are
\begin{equation}\lab{eq:radmatrix}
 \begin{pmatrix}
 44&-10&8&48\\
 -120&22&-14&-84\\
 286&-33&10&50\\
 -384&-47&89&608
 \end{pmatrix}
 \begin{pmatrix}d_1\\q_1\\C_1\\E_1\end{pmatrix}=0 .
\end{equation}
The determinant is $-96$. Back substitution now makes the entire column zero, a contradiction.
\end{proof}

\subsection{Case 2. The unit-speed regime}\lab{case:2}

Suppose $\eta/T$ is a unit in Proposition~\ref{prop:scale}. We use the same length normalization as in Section~\ref{case:3}. Now $\beta=(2aTX)^{-1}$ is a unit. Set $\sigma=a\beta T$, $e=\beta T$ and use \eqref{eq:radcoords} with $E=x=1$. All pairs are integral by Lemma~\ref{lem:log}. Write
\[
 w=[W],\qquad \rho=[s]=[\beta Z] .
\]
Both are nonzero. We still have $w,[Z]$ algebraically independent. The question is whether the normalized position $\rho$ moves. The answer need not follow from motion of $[Z]$ since the scale $\beta$ also moves.

We need two differentiation rules. Equation~\eqref{eq:radder} still generates polynomial identities at the mark. For the evolution of the normalized coordinates themselves use $\delta=\sigma D$, including the derivatives of both scales. This derivation preserves every fractional ideal. It gives
\begin{equation}\lab{eq:actual}
 \begin{gathered}
  \delta T=-T,\quad \delta\beta=(1-d)\beta,\quad
  \delta e=-de,\quad \delta W=ae(s/\beta-c-W^2),\\
  x_{j+1}=\delta x_j+(j+1)d x_j,\qquad
  s_{j+1}=\delta s_j+((j+1)d-1)s_j .
 \end{gathered}
\end{equation}
In particular $\dot w=0$ for the derivation induced on the residue field. The ordinary equations at the mark take the form
\begin{equation}\lab{eq:unitcoeff}
 \sum_{i,j}\beta^{i-j}e^j U_{ij}=0,\qquad U=P,H,G ,
\end{equation}
where $U_{ij}$ is the coefficient of $\beta^iT^j$ in Appendix~\ref{app:rad}. For $j=0$ only $i=0$ occurs, and for $j=1$ only $i=1,2$ occur, by \eqref{eq:radcost}. Thus we have the old principal equations and just one extra column at first order.

\begin{proposition}[Exclusion of non-null positions]\lab{prop:unit}
At unit speed one must have $1+\rho^2=0$.
\end{proposition}

\paragraph{Moving position.}
Assume $\dot\rho\ne0$. The main benefit of a second place is that it allows us to use a calculation at a single point of a whole family. Indeed $\rho$ is transcendental over $\C(w)$ by separability. The residue field is finite over $\C(w,\rho)$ since it is finitely generated and finite over $\C(w,[Z])$. Inside this field take a place over $\rho=0$ keeping $\C(w)$ fixed.

The thirteen principal equations of Appendix~\ref{app:rad} hold exactly in the first residue field, with $E=1$. Rescale the $j$th pair by $\zeta^j$ and set $E=\zeta$, where $\zeta$ is the reciprocal of a largest member of $1,[d],[p]$ at the second place. The equations remain true by homogeneity, giving $E$ weight one and the pairs their indices as weights. This observation requires no logarithmic bound at the second place. Lemma~\ref{lem:radbound} applies verbatim to these principal equations. If $E$ were small, $Q/E$ of Appendix~\ref{app:rad} and its first frozen derivative would vanish by the same thirteen equations, since $E\ne0$ in the field. The very fast calculation through \eqref{eq:rdiff} applies with both lower scales set to zero. This is impossible.

We can therefore return to $E=1$. The closed point is \eqref{eq:radpoint}. If any of the eleven differences or $C_*$ of Lemma~\ref{lem:radial} is nonzero in the first residue field, normalize at the second place by a largest one. The identical nine pivots and \eqref{eq:radmatrix}, now with last variable zero, kill the normalized column. Thus all twelve differences vanish in the first residue field. In particular, with $\nu=[p]+2\rho$,
\begin{equation}\lab{eq:unitflow}
 2\nu^2=1+\rho^2,\quad [d]=\rho(\rho-\nu),\quad
 \dot\rho=(\nu-\rho)(1+\rho^2),\quad\dot\nu=-[d]\nu .
\end{equation}
The last identity follows by differentiation. Both $\nu$ and $\nu-\rho$ are units at the second place. By \eqref{eq:actual} and \eqref{eq:unitflow}, $[\beta](\nu-\rho)/\nu^2$ has derivative zero. It is algebraic over $\C(w)$, since otherwise the derivation would vanish on a transcendence basis and hence on $\rho$. A nonzero algebraic element over the fixed coefficient field is a unit. Thus $[\beta]$ is a unit at the second place.

Return to the original place. Form the eleven differences, $C_*$ and $e$ from the original entries, and normalize there. At first order the resulting system is the Jacobian on the moving family, the column for $C_*$ and the correction column for $e$. Its coefficients lie in the first residue field and are integral at the second place. Indeed the centre formula and the quotient by $C_*$ are polynomial, and the correction is $U_{11}+[\beta]U_{21}$ and its frozen derivatives. Those derivatives of each coefficient are obtained by the rule $\partial-Ex$ at $\beta=T=0$ as in Appendix~\ref{app:rad}. Terms from differentiating $W$ cost an extra $T$.

To check invertibility we can now reduce the \emph{matrix} at the second place. Make the same column changes and nine eliminations as in \eqref{eq:radmatrix}. For the new term $U_{21}$ the last four entries, with the factor $a^2$ removed, are
\begin{equation}\lab{eq:extracol}
 (9,-35,233/2,-609/2)^t=\tfrac12 C_1+\tfrac12 C_2-C_3,
\end{equation}
where $C_i$ denote the first three columns of \eqref{eq:radmatrix} in order. One obtains the left side by retaining $(i,j)=(2,1)$ in \eqref{eq:radcost} in the last calculation of Appendix~\ref{app:rad}, before the final change of the variable for $e$. Thus the determinant after the unit changes is still $-96$ regardless of the multiplier of this column. The matrix was invertible in the first residue field. This contradicts the nonzero normalized column there, since $e\ne0$.

\paragraph{Fixed position.}
Suppose $\dot\rho=0$ and $1+\rho^2\ne0$. Temporarily write $d,f,z$ for residues. Equation~\eqref{eq:actual} gives
\[
 [p]=\rho(d-1),\quad [q]=\rho(f-3d+1),\quad
 [r]=\rho(z-4f-3d^2+6d-1).
\]
The first two principal rows become $(1+\rho^2)(d^2-d+f)=0$ and zero. Thus $f=d-d^2$, $\dot d=d-3d^2$ and $z=(1-2d)\dot d+3df$. Substitution into the third row and division by $(1+\rho^2)/4$ gives
\[
 16d^4-2d^3+16d^2\rho^2-7d\rho^2+11d+2\rho^2-2=0.
\]
It follows by separability over the constant field that $\dot d=0$. The two possibilities, restoring $d$ to its original meaning, are
\begin{equation}\lab{eq:unitpoints}
 (d_0,\rho^2)= (1/3,-145/117)\quad\text{or}\quad (0,1),
 \qquad d_0=[d].
\end{equation}

Here is a useful way to organize the next calculation. Linearizing \eqref{eq:unitcoeff} about a constant solution yields a matrix with polynomial entries in $\delta$. If the maximal minors have greatest common divisor one, the matrix has a polynomial left inverse. Indeed, multiply each square submatrix by its adjugate and combine by B\'ezout's identity. For a three by two matrix the cross product of its columns gives a row annihilating both. We can use these identities on any quotient of fractional ideals since $\delta$ preserves the ideals and commutes with complex constants. In particular for $v$ small, $\delta^j v$ remains in the ideal generated by $v$ for every $j$.

\paragraph{The point with $d_0=1/3$.}
Let $I=(d-d_0,s-\rho,e)$. Modulo $\mathfrak m I$, the three equations are
\[
 M(\delta)\binom{d-d_0}{s-\rho}+e V_1+\beta e V_2=0 .
\]
To compute $M(L)$ set $d=d_0+tD_1$, $s=\rho+tY_1$. Use \eqref{eq:actual} to index three with $\delta t=Lt$ and all other letters fixed. Take the coefficients of $tD_1,tY_1$ in $U_{00}$ and the constant terms in $U_{11},U_{21}$ for $V_1,V_2$. For example $f=2d_0^2+(L+4d_0)tD_1$ to first order. For $\ell=M_1\times M_2$ the entries up to nonzero constant multiples are
\begin{align*}
 &L(L+2)(3L+4)(3744L^2+5499L+4619),\\
 &5967L^3+16623L^2+9588L+364,\qquad L(L+1)(L+2)(3L+4).
\end{align*}
They have no common zero. The two forcing terms have respective derivative rates $-1/3,1/3$, since $\delta W$ is small. Using the unscaled cross product gives
\[
 43243551\,\ell(-1/3)\cdot V_1=-1207360\,aW,\qquad
 43243551\,\ell(1/3)\cdot V_2=885920\,a^2
\]
in residue. Apply $\ell(\delta)^t$ to the three equations and then $\delta-1/3$. The second term disappears and the coefficient of $e$ is a unit. This gives $e\in\mathfrak m I$. The left inverse puts both other generators there as well, impossible for the nonzero finitely generated ideal $I$.

\paragraph{The point with $d_0=0$.}
The two columns now lose rank at $L=-1$. The undetected direction is tangent to the moving solutions already found. Subtract that whole family before estimating the error. This step matters because a power of an unknown small displacement can be larger than the term being tested.

Write
\begin{align*}
 A&=a(-9W+2a\beta+4\rho\lambda)/4,& B&=a(W-2a\beta)/4,\\
 u&=s/\rho-1-eA,& v(u)&=\sqrt{(1+(1+u)^2)/2},\\
 D_0(u)&=(1+u)(1+u-v(u)),&
 Q_0(u)&=(v(u)-1-u)(1+(1+u)^2),\\
 R&=d-D_0(u)-eB,& J&=\delta u-Q_0(u).
\end{align*}
We use the series with $v(0)=1$ in the completed discrete valuation ring. The derivation extends continuously since it preserves all powers of the maximal ideal. Here $D_0=u/2+O(u^2)$ and $Q_0=-u+O(u^2)$. With $e,R,J$ set to zero, $s=\rho(1+u)$ and $\nu=\rho v(u)$ satisfy \eqref{eq:unitflow}. The pairs computed by \eqref{eq:actual} then agree with \eqref{eq:radcenter}. Indeed its polynomials of index $j$ are homogeneous of degree $j+1$ in $\xi,\upsilon,\nu$. Restricting to $\xi=1$ subtracts $(j+1)D_0$ times each polynomial from its auxiliary derivative, giving exactly \eqref{eq:actual}. Thus all pure powers of $u$ cancel.

Multiply the middle row by $\rho$. Let $I=(u,e)$ and $I_1=(R,J)$. The three equations modulo $\mathfrak m I_1+eI$ become
\begin{equation}\lab{eq:resmat}
 M_*(\delta)\binom R J=0,\qquad
 M_*(L)=
 \begin{pmatrix}
 2(L-1)&L-1\\
 0&-L^2\\
 (28L^2-37L+21)/6&7L^2/3-85L/12+15/4
 \end{pmatrix}.
\end{equation}
For verification, take the same first variation as at $d_0=1/3$, now in $d,s/\rho$. Denote the columns by $M_1,M_2$. The new columns are $M_1,(M_2+M_1/2)/(L+1)$ because $(\delta+1)u=J$ to first order. For the order $e$ terms insert $(B,A)^t$ in that first variation, putting $L=0$ on its constant part in $\beta$ and $L=1$ on the coefficient of $\beta$. They cancel $(aW/2,0,a(29W-16\rho\lambda)/8)^t$ and $(0,a^2,5a^2/2)^t$, respectively. These two cancellations explain the choice of $A,B$.

The cross product
\[
 \ell_*(L)=\big(L^2(28L^2-37L+21)/6,\ 
 4(L-1)(2L-1),\ -2L^2(L-1)\big)^t
\]
has relatively prime entries. The polynomial left inverse gives $I_1\subset eI$. Indeed if a generator of $I_1$ were larger than $eI$, both summands in $\mathfrak m I_1+eI$ would be strictly smaller than a largest generator.

We can now work modulo $\mathfrak m eI$. The terms linear in $R,J$ are still \eqref{eq:resmat}, and $\ell_*(\delta)^t$ kills them. Of the remaining terms only $eu,e^2$ can contribute. Their projection gives
\begin{equation}\lab{eq:secondunit}
 0\equiv 3aW eu+a^2 e^2\left(\frac{12\rho}{\beta}
                  -\frac{7W^2+4c}{2}\right)\pmod{\mathfrak m e I}.
\end{equation}
Here are details to reproduce the second variation without series expansion of high order. In the terms independent of $R,J$ discard $u^2,ue^2,e^3$ and their multiples, using the separate cancellation of pure powers. Set $d=u/2+eB$, $s=\rho(1+u+eA)$ and use the polynomial derivative
\[
 -u\partial_u-de\partial_e+(1-d)\beta\partial_\beta
          +ae(\rho/\beta-c-W^2)\partial_W .
\]
The omitted parts of $\delta W$ first enter multiplied by $e$. Generate $f,z,p,q,r$ by \eqref{eq:actual}. For each row in \eqref{eq:unitcoeff} retain $j\le2$. For example the $eu$ column after the middle row change is
\[
 a\left(\frac{-W+4a\beta+4\rho\lambda}{4},\
 2W,\ -\frac{497W+108a\beta+172\rho\lambda}{48}\right)^t.
\]
For each power $\beta^h$, take the scalar product with $\ell_*(h-1)$ for $eu$ and $\ell_*(h)$ for $e^2$, by \eqref{eq:actual}. The nonzero entries are $3aW$ at $h=0$ in the first column, $12\rho a^2$ and $-a^2(7W^2+4c)/2$ at $h=-1,0$ in the second. This gives \eqref{eq:secondunit}.

Apply $\delta+1$ to \eqref{eq:secondunit}. Only the term with $7W^2+4c$ remains. Its coefficient is a unit since $w$ is transcendental. Hence $e^2\in\mathfrak m e I$, and then $eu\in\mathfrak m e I$ by the original equation. Since $e\ne0$, both generators of $I$ lie in $\mathfrak m I$, a contradiction. This proves Proposition~\ref{prop:unit}.\hfill$\square$

\subsection{Null positions at the two speeds}
A sum of two squares can vanish in the residue field even though each summand is a unit. We follow the same two complex factors at both speeds. Different choices of the time scale reveal a single surviving limit in the fast case and three candidate curves at unit speed.

\begin{proposition}[Case 4. A null position at fast speed]\lab{case:4}
At the fast place of Section~\ref{sec:cover} the finite position cannot be null.
\end{proposition}

\paragraph{Two factors and a clock.}
Write $A=k^{-2}$ and $w=W$. With $i^2=-1$ chosen so that $[x]=i[s]$ in the planar coordinates, put
\[
 Z_\pm=2a(X-W)\ \pm\ i(k^2 Z-a^2 A).
\]
Their product is $4a^2(g_1^2+g_2^2)\ne0$ by the existence of an ordinary point. Now $AZ_+=x+is$ is a unit and $AZ_-=x-is$ is small. In the preceding clock $\mu D$, the derivative of $AZ_+$ has residue $-4i$, since $[p]=-2$ and $[d]=i[p]$ in that chart. Since $[\mu X]=0$, the scale $\rho=Z_+/DZ_+$ differs from $\mu$ by a unit factor. Denote $\rho D$ by a dot. It preserves all order bounds by Lemma~\ref{lem:log}. Put
\begin{equation}\lab{eq:nullclock}
 d=(AZ_+)^{-1},\quad E=\rho Z_+/(2a),\quad
 g=a\rho/(2AZ_-),\quad \chi=Z_-/Z_+,\quad T_0=Ad .
\end{equation}
Here $d$ is a unit. The small quantities $A,E,\chi$ satisfy $g\chi=a^2Ad^2 E$. Also $\dot T_0=-T_0$ exactly. The two remaining variables are $t=\rho DZ_-/Z_-$ and $v=\rho^2D^2Z_+/Z_+$. They measure how the small factor moves and how the clock changes.

\begin{lemma}[The surviving limit]\lab{lem:nullchart}
The three position equations force $[g]=-1$, $[t]=0$, $[v]=1$. All three quantities
\begin{equation}\lab{eq:nullcentre}
 \xi=t+v+g+E,\qquad \zeta=t-E,\qquad \pi=v-1+E
\end{equation}
are $O(A)$.
\end{lemma}
The proof in Appendix~\ref{app:null} eliminates three higher derivatives to leave one scalar equation $F=0$. At the singular limit $g,t,v\to0$ in the valuation sense, solve $F$ for $v$ and differentiate this solution. The first mismatch at $E=0$ is $gt(g+2t)/4$. Its derivative is a multiple of itself. Subtracting that multiple makes the next equation divisible by $E$. The resulting quadratic and two cubics leave only $[t/g]=-1/2$. The same comparison excludes this direction and the other limit with $[v]=0$. The bound in the lemma is proved before dividing by $A$.

\paragraph{A separation principle.}
Set $x=\xi/T_0,\ z=\zeta/T_0,\ u=\pi/T_0$, which are integral by the lemma. Use the subring
\[
 S=\C[A,E,d,w,g,g^{-1},x,z,u]\subset\val,\qquad I=(A,E)S.
\]
We use the derivative $\mathcal D=(1+E)^2\rho D$ to clear the denominators in a finite expansion. The equations of Appendix~\ref{app:null} give $\mathcal DS\subset S$ and
\begin{equation}\lab{eq:nullspeeds}
 \mathcal DA\in AI,\quad(\mathcal D-1)E\in EI,\quad
 (\mathcal D+1)d\in dI,\qquad
 \mathcal Dw,\ \mathcal Dx,\ \mathcal Dz+x,\ \mathcal Du\in I .
\end{equation}
Also $g=-1-E+T_0(x-z-u)$, so $\mathcal Dg,\mathcal D(g^{-1})\in I$. Write $o(s)=s\mathfrak m$ for the elements strictly smaller than a nonzero scale $s$. We call $n$ the rate of a term $f$ at this scale if $(\mathcal D-n)f\in o(s)$. All differentiations of errors below are valid by the logarithmic derivative bound.

\begin{lemma}[Separation by rates]\lab{lem:ratesep}
Let $b_*=A$ or $Ad$ and put $n=0$ or $-1$ respectively. If $b_*E^\ell\in o(s)$ for $\ell\ge1$, every element of $b_*S$ is killed modulo $o(s)$ by a nonzero polynomial in $\mathcal D$ whose roots are integers at most $n+\ell-1$.
\end{lemma}
\begin{proof}
Modulo $I$, each monomial of $S$ is killed by a power of $\mathcal D+j$, where $j$ is its exponent of $d$. Indeed the only remaining differentiation after this shift replaces a $z$ by $-x$. The exponent of $d$ is nonnegative even though $d$ is a unit of $\val$.

Choose $K$ with $b_* A^K\in o(s)$ using discreteness at the chosen place. For a term $b_*A^iE^h f$, $f\in S$, the prefactor shifts rates by $n+h$ modulo terms of higher total degree in $A,E$. Only $i<K,\ h<\ell$ matter. Starting with the largest total degree, apply the shifted annihilator of $f$ modulo $I$ and then the already constructed annihilators of the higher terms. Products of the polynomials handle sums. This finite induction uses no uniqueness of the representation in $S$.
\end{proof}

\begin{proof}[Proof of Proposition~\ref{case:4}]
We explain how three successive coefficients are read. Appendix~\ref{app:nullend} gives the finite calculation. Two linear equations eliminate $x,z$, leaving a quadratic $q$ and a linear polynomial $r$ in $u$ for which
\[
 E q(u),\ E r(u)\in (Ad,E^6)S .
\]
The factor $E$ must be retained. At $A=E=0$ the first polynomial is
\[
 q(u)=8u\{u-a(w+i(3\lambda-K_0))\}.
\]
Apply Lemma~\ref{lem:ratesep} to $AdS$ with $s=E,\ \ell=1$. The leading term has rate one and the annihilator has roots at most $-1$. Hence $[u]=\varphi[a(w+i(3\lambda-K_0))]$ with $\varphi=0$ or $1$.

Next set $A=0$ in the polynomial $r$. Its first possible term has degree three in $E$. At the selected root its coefficient is $-384a^2 P_\varphi(w)$, where
\begin{align*}
 P_\varphi(w)={}&ab(b\lambda+2P_0-9-4bP_2/a)\\
 &+\bigl(i(1+2\varphi)(3\lambda-K_0)-6bP_1\bigr)w\\
 &+(b\lambda-4P_0+2bP_2/a+4+2\varphi)w^2 .
\end{align*}
Thus $E^4 P_\varphi(w)\in AS+o(E^4)$. The rate is four. Apply the lemma with $b_*=A,\ \ell=4$. The residue of $P_\varphi(w)$ vanishes. Since $[w]$ is transcendental over $\C$, all three coefficients vanish. Separate real and imaginary parts in the middle one and solve the other two to get
\begin{equation}\lab{eq:nullprofile}
 K_0=3\lambda,\quad P_1=0,\quad
 P_0=b\lambda/2+(4\varphi-1)/6,\quad
 P_2=a\lambda/2-a(7-\varphi)/(3b).
\end{equation}

Finally follow the chosen simple root of $q$ one order further at $A=0$. At centre one we also need its continuation at $d=0$ in the polynomial calculation. The divided difference in Appendix~\ref{app:nullend} places each term in the middle column in $AdS+o(s)$.
\[
 \begin{array}{c|l|l}
 \varphi&\text{term}&s\\\hline
 1&-2880a^4 w^2 E^5d & E^5\\
 0&1584a^4 w^2 E^5d+64i a^4 w^2 AE^2&
       \text{a dominant member of }E^5,AE^2 .
 \end{array}
\]
At centre one take $\ell=5$. The roots of the annihilator are at most three, while the displayed term has rate four and nonzero leading coefficient. At centre zero take $\ell=3$, since $AdE^3=o(AE^2)$. All roots are at most one. Both rates four and two survive. Apply $\mathcal D-2$ and $\mathcal D-4$ separately to isolate each term. Both would have to be $o(s)$, although at least one has the size of $s$. This excludes both centres, even if $E^5$ and $AE^2$ have the same order.
\end{proof}

\paragraph{Returning to case 2. The same factors at unit speed.}\lab{case:2null}
The choice of a clock matters here. At a fast place we had a large derivative and a controlled position. At unit speed we can divide by the position itself. Choose the sign of $i$ as before and keep $A,w,Z_\pm,d,\chi$ from \eqref{eq:nullclock}. Thus $AZ_+$ is a unit, $\chi$ is small, and $\sigma=2a/Z_+$ has the order of $A$. Write $\partial=\sigma D$ and use a prime for this derivative. By Lemma~\ref{lem:log} it preserves all order bounds. In this paragraph $g,t,v$ use the new clock. Put
\begin{equation}\lab{eq:unitnull}
 h=\sigma DZ_+/Z_+,\quad t=\sigma DZ_-/Z_-,\quad
 v=\sigma^2 D^2 Z_+/Z_+,\quad g=a^2d/Z_- .
\end{equation}
In particular $g\chi=a^2Ad^2$. The variables which distinguish the three possible motions are
\[
 p=1+h,\qquad B=g+h+t,\qquad V=v-h^2+h .
\]
The first two record logarithmic velocities and their mismatch. The third measures the deviation from $p'=p(1-p)$. In fact $p'=p(1-p)+V$ exactly.

\begin{lemma}[Three curves in the residue field]\lab{lem:unitnull}
All these variables are integral. Their residues satisfy $B=0$ and lie on the following three curves, with the common point counted only in I.
\[
\begin{array}{c|ccc|l}
 &p&g&V&\text{motion}\\\hline
 \mathrm{I}&0&g&0& g'=g(1+g)\\
 \mathrm{II}&p\ne0&-p&0&p'=p(1-p)\\
 \mathrm{III}&p\ne0&-2p&-p^2&p'=p(1-2p)
\end{array}
\]
Curve III is impossible.
\end{lemma}
\begin{proof}
Freeze $\sigma$ in \eqref{eq:nullraw} in place of $\rho$. The two pivots for integrality and the elimination of the last three jets are given in Appendix~\ref{app:unull}. Reducing the resulting scalar equation and the velocity field gives
\begin{equation}\lab{eq:unitface}
 \begin{aligned}
  g'&=g(1+g-B), & B'&=B(2+g-p-B),\\
  p'&=p(1-p)+V, & V'&=V(2+g-2p-2B)+pB.
 \end{aligned}
\end{equation}
The scalar equation is
\begin{align*}
 0={}&p(p-3)(g+p)+B\{p(B-g-2p)+9(p-1)\}\\
 &+V\{3+3g+5p-g(g+p)+B(3g-2B-2)\}-2V^2 .
\end{align*}
To test which mismatches $B$ are possible, eliminate all other variables from the equation and its derivatives. Then retain only $g,p$ in a second elimination. The two row spaces in Appendix~\ref{app:unull} give
\[
 B^5=0,\qquad \{p(g+p)(g+2p)\}^3=0.
\]
They explain the three lines in Figure~\ref{fig:nullcurves}. Since we are in a field, $B=0$. On each line differentiate its defining equation using \eqref{eq:unitface} to recover $V$ and the indicated motion.

For III return to the original valuation ring. Now $g$ is a unit, so replace $\chi$ by $a^2Ad^2/g$. The column
\[
 \big(g+2p,\ v-2+3p,\ t-1-p,\ A\big)^t
\]
is small and nonzero. Each of the four equations obtained from the scalar observation by zero to three differentiations vanishes identically on the curve. The matrix of first variations in this column has determinant
\[
 -96a^2d^2 p^{11}(28p^3+157p^2-286p+83)
\]
on the curve, by Appendix~\ref{app:unull}. A moving $p$ is transcendental over $\C$ by separability. At the only stationary value $p=1/2$ the cubic is $-69/4$. Thus the matrix is invertible. Divide the column by a largest entry and reduce. All quadratic remainders drop out and the resulting nonzero column lies in the kernel, a contradiction.
\end{proof}

\begin{figure}[tbp]
\centering
\begin{tikzpicture}[x=4.35cm,y=1.87cm,>=Stealth,font=\small]
\draw[->,ink!55] (-.19,0) -- (1.68,0) node[right] {$p$};
\draw[->,ink!55] (0,-.24) -- (0,1.93) node[above] {$-g$};
\draw[gray!70,densely dashed] (-.12,1) -- (1.25,1);
\draw[gray!65,densely dotted] (.5,0) -- (.5,1) (1,0) -- (1,1);
\node[below] at (.5,0) {$1/2$};
\node[below] at (1,0) {$1$};
\node[left] at (-.11,1) {$1$};
\draw[ink,very thick] (0,-.13) -- (0,1.58);
\draw[sea,very thick] (-.13,-.13) -- (1.52,1.52);
\draw[ink!70,dashed,very thick] (-.08,-.16) -- (.83,1.66);
\node[ink,left] at (0,1.52) {I};
\node[sea,right] at (1.55,1.52) {II};
\node[ink,right] at (.83,1.66) {III};
\foreach \z in {0,.5,1}{\fill[ink] (\z,1) circle (2.15pt);}
\filldraw[fill=white,draw=ink,thick] (0,0) circle (2.3pt);
\node[below right,xshift=2pt,yshift=-1pt,ink] at (0,0) {$O$};
\node[anchor=west,align=left,text=ink,text width=4.9cm] at (1.93,.87)
 {Each line determines $V$ as well.\\[4pt]
 $\bullet$ Stationary with $g\ne0$\\[3pt]
 $\circ$ Common stationary point\\[3pt]
 The first variation excludes the whole dashed line away from $O$.};
\end{tikzpicture}
\caption{The three residue curves projected to $(p,-g)$. The real drawing displays the incidence of the lines. The calculation works over the entire residue field.}\lab{fig:nullcurves}
\end{figure}
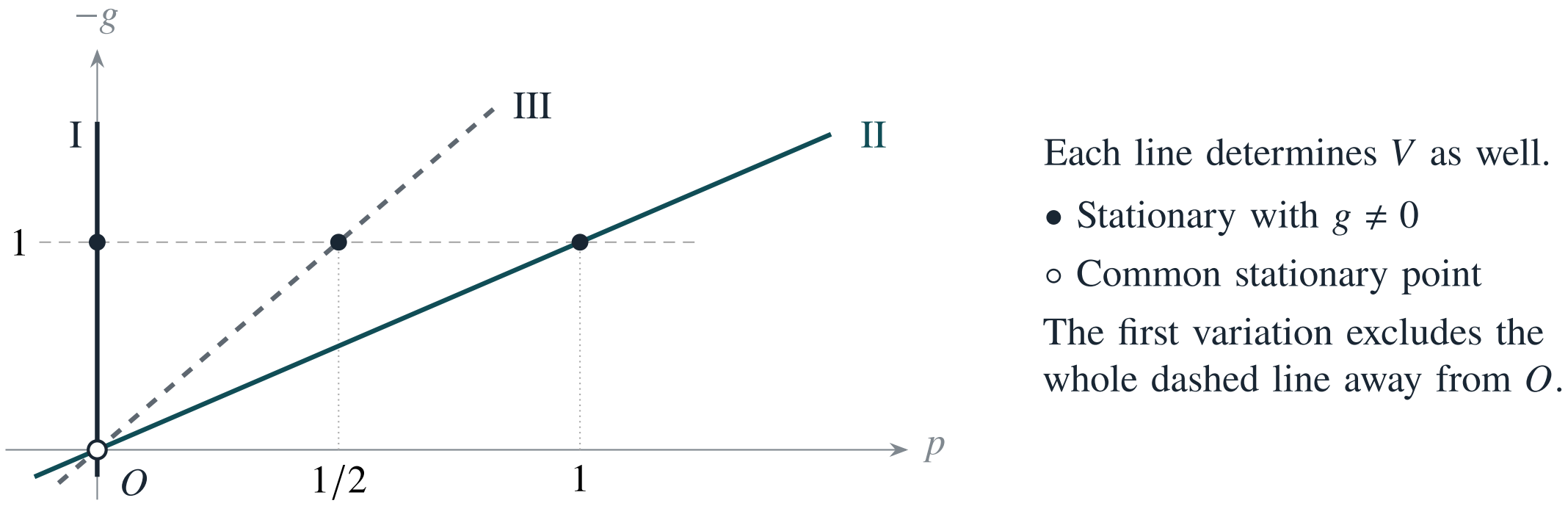

\begin{proposition}[The nonzero centres]\lab{prop:unonzero}
In the unit-speed null case the only remaining residue is $O$.
\end{proposition}
\begin{proof}
Suppose $[g]\ne0$. On I and II use $B$ as the last transverse variable. Indeed, the first two scalar equations and the definition of $B$ have invertible linear part in the three displacements of Appendix~\ref{app:unitvar}. If a displacement strictly dominated both $A$ and $B$, division by a largest displacement and reduction would contradict \eqref{eq:unitminor}. Hence all three are $O(A,B)$, meaning bounded by the larger of the two scales. Those same rows give each successive homogeneous part of the displacements in $A,B$.

We use two further observations. The first, $Q$, comes from differentiating the scalar equation twice. The second, $Z_4$, comes from the coefficient of $Y^3$ in the fourth position step of Lemma~\ref{lem:rows}. In both, we remove the two linear pivots just used. This subtraction makes the quadratic parts depend only on the \emph{first} variations of the displacements. Appendix~\ref{app:unitforce} derives the coefficients used below. Put
\[
 \ell=ad,\qquad s=A\ell,\qquad J=i(3\lambda-K_0).
\]

\smallskip\noindent\emph{Curve II.}
Here $p$ is a unit. In $Q$ the coefficient of $B^2$ is $-8p^5(p^3+3p^2-9p+4)$. It is a unit since $[p]$ is either transcendental or one. If $s=o(B)$, division by $B^2$ gives a contradiction. Thus $B=O(s)$. Work now in the residue field, omitting brackets on units. Define
\[
 q=\left[\frac{B/s+\ell-w}{p}\right],\qquad
 z=\ell(1-p)/p^2.
\]
Both are constants for the induced derivation. In fact $p'=p(1-p)$, $\ell'=(2-p)\ell$, $w'=0$ and the first variation of $B$ gives
\[
 B'=2(1-p)B+s\{(p-1)w-\ell\}+o(s).
\]
With $[s'/s]=1-p$ these give $q'=z'=0$.

Set $C_p=p^3+p^2-5p$. The sum of the two rescaled quadratic equations is
\begin{align}
 0={}&-(C_p+3)q^2-(C_p-1)qw-(C_p+2)Jq+2Jw-2ab\nonumber\\
 &+\frac{3\ell}{4p^2}
 \big\{(11p-3)w-(2p^4-12p^2+15p-13)q\big\}.\lab{eq:unitII}
\end{align}
We claim $q=-w$. At $p=1$ the last line becomes $6\ell(w+q)$ and all other terms are constant. Differentiate and use $\ell'=\ell\ne0$. If $p$ moves, replace $\ell/p^2$ by $z/(1-p)$, where $z\ne0$. Now $p$ is transcendental over the field of constants. Multiply by $1-p$ and evaluate the polynomial identity at $p=1$ to get the same conclusion.

Substitution of $q=-w$ gives
\[
 0=-4w^2-2ab+Jw(C_p+4)-\tfrac32 zw(C_p+8).
\]
At $p=1$ this says $4w^2-Jw+2ab=0$. For moving $p$, comparing the coefficient of $C_p$ gives $J=3z/2$, hence $4w^2+4Jw+2ab=0$. Both violate transcendence of $w$ over $\C$.

\smallskip\noindent\emph{Curve I.}
The term in $B^2$ has disappeared. Fortunately the two pure cubic terms are proportional. With
$\mathcal E=(B^4,sB^2,s^2B,s^3)\val$, the observations read modulo $\mathcal E$
\begin{align}
 0&\equiv-459g^3 B^3+18s\ell g^4(g+1)
 \big\{-19B+s((16g+19)w-19\ell)\big\},\nonumber\\
 0&\equiv-816g^2 B^3+16s\ell g^3
 \big\{-(32g+41)(B+s\ell)+s(g+1)(26g+41)w\big\}.\lab{eq:unitI}
\end{align}
The first equation gives $B^2=O(s)$. Otherwise the cubic alone would dominate. Subtract $16/(9g)$ times the first from the second. The remainder outside $\mathcal E$ is
\[
 48s\ell g^3(2g-1)\{B+s\ell-s(g+1)w\}.
\]
Since $B^4=O(sB^2)$ and $2g-1$ is a unit, this gives
$B=s((g+1)w-\ell)+O(s^2)$, first absorbing the $O(B^2)$ term. Returning to the first equation and dividing by $s^2$ gives $g+1=O(s)$, since the coefficient of $g+1$ is now $-54\ell g^5w$, a unit.

It remains to check the stationary centre $[g]=-1$, where $B=-s\ell+O(s^2)$. Write $e=[(g+1)/A]$. By $g'=(1+\chi+4sw-B+g)g$ and $\chi=A\ell^2/g$ we obtain $e'=-4\ell w$ in the residue field. At this centre $\ell'=2\ell$, so $e+2\ell w$ is constant. One more coefficient of the first observation, computed in Appendix~\ref{app:unitforce}, gives
\[
 e+72\ell^2+c_1\ell+c_0=0,\qquad c_0,c_1\in\C(w).
\]
This is a nonzero quadratic over the field of constants, since $e$ may be replaced by a constant minus $2\ell w$. It cannot hold for $\ell'\ne0$ in characteristic zero.
\end{proof}

\paragraph{The common point.}
At $O$ the two determinants \eqref{eq:unitminor} vanish. A different choice of the variable to solve for makes an exact comparison possible. We describe it in some detail because a finite-order estimate on each of two nearly coincident points can give no information about their difference.

\begin{proposition}[Exclusion of the common point]\lab{prop:uorigin}
The residues $[g]=[p]=[V]=[B]=0$ are impossible.
\end{proposition}

Put $c=1/(ad)$ and substitute $A=c^2g\chi$. Assign weights
\[
 \begin{array}{c|ccc}
    &c,w&g,p&B,V,\chi\\\hline
 \text{weight}&0&1&2 .
 \end{array}
\]
In the scalar equation the terms of weight at most two are
\[
 -9B-9\chi-3p(g+p)+3V .
\]
Solve for $B=\Phi(g,p,V,\chi)$ at the origin, keeping $c,w$ as coefficients. We use formal power series in these four small variables. Their evaluation in the completed valued field converges. The measured $B$ equals the resulting series since the divided difference in $B$ is a unit. This step requires no analyticity in a transverse spatial variable. The logarithmic bound makes the derivation continuous in the valuation topology, so termwise differentiation gives the measured derivative.

Write $\mathcal L$ for the derivative of the remaining variables after $B=\Phi$ has been inserted in the velocity field. Let $F_B$ be the right side for $B'$ before substitution and use $Z^\circ$ from \eqref{eq:fourthunit}. Define
\begin{equation}\lab{eq:fourorigin}
\begin{aligned}
 \mathsf Q&= F_B|_{B=\Phi}-\mathcal L\Phi,&
 \mathsf W&= Z^\circ|_{B=\Phi}-24\mathsf Q,\\
 \mathsf T&=(\mathcal L-4-g+7p/3)\mathsf Q,&
 \mathsf U&=(\mathcal L-5)\mathsf W .
\end{aligned}
\end{equation}
The first tests preservation of the solved equation. The second subtracts its leading multiple from the fourth row. The other two compare their derivatives with the speeds of the leading terms. All four vanish on an actual motion. Their initial weights are $4,5,6,6$, as computed in Appendix~\ref{app:origin}.

\begin{lemma}[Directions at the common point]\lab{lem:udirections}
Normalize the variables by a largest scale of $g,p,\sqrt V,\sqrt\chi$, dividing $g,p$ by that scale and $V,\chi$ by its square. The nonzero reduced tuple belongs to one of the following sets, with letters denoting normalized residues.
\begin{align*}
 &\chi\ne0,\qquad V=\chi,\qquad 2\chi+p^2+gp=0,\\
 &g\ne0,\qquad \chi=0,\qquad
    (p/g,V/g^2)=(0,0),\ (-1,0),\ (-1/2,-1/4).
\end{align*}
\end{lemma}
\begin{proof}
One may extend the valuation to take square roots for this comparison. All differentiations precede the normalization. On $g\ne0$ choose $g$ as scale. With $H=2\chi+p^2+p$, the four initial forms give
\[
 3(V-\chi)=p(38p^2+33p+1)H,\qquad
 \chi H=p^2(p+1)(2p+1)H=0
\]
by the small elimination in Appendix~\ref{app:origin}. These give exactly the stated possibilities. On $g=0$ the initial forms and one more derivative give $p\ne0$ and $V=\chi=-p^2/2$, as verified there.
\end{proof}

\begin{proof}[Proof of Proposition~\ref{prop:uorigin}]
We use the following convention throughout the proof. If the scale is $s$ and the weights of the variables are $m$, substitute $s^m$ times the new variables, then divide each observation by $s$ to its initial weight. We call these the normalized rows. They are regular at $s=0$.

\smallskip\noindent\emph{Directions with nonzero normalized $\chi$.}
Here $p$ has the size of the scale and we may set
\[
 z=g/p,\qquad u=\chi/p^2,\qquad y=V/p^2 .
\]
Thus $[u]=[y]=-(1+[z])/2\ne0$. The normalized rows have rank two in $u,y$ along this family, by Appendix~\ref{app:originsecond}. Consequently the measured values agree through first order with
\begin{equation}\lab{eq:originshift}
 u=-\tfrac12(1+z)+\tfrac14 p(1+z)(3z-2)+O(p^2),\qquad
 y=-\tfrac12(1+z)+\tfrac94 pz(1+z)+O(p^2).
\end{equation}
Indeed the first variations displayed here solve all four linear equations. An invertible pair first bounds the error by $O(p)$ and then fixes the first correction.

At second order there are still only two free coefficients. The two compatibility determinants of Appendix~\ref{app:originsecond} have greatest common divisor $z(z+1)^3$ up to a unit. They vanish at $[z]$, so $[z]=0$. The determinant from $\mathsf Q,\mathsf W,\mathsf T$ has a \emph{simple} zero there. This is where the exact comparison enters.

At $z=0$ take $g=B=0$ and
\begin{equation}\lab{eq:referencenull}
 2\chi+(p-\chi)^2=0,\qquad V=\chi(1-p).
\end{equation}
There is a unique branch with $\chi$ small, since the derivative in $\chi$ at zero is two. It starts with $-p^2/2$. It satisfies all four rows identically, by the factorization and tangency calculation in Appendix~\ref{app:origin}. Now solve the normalized $\mathsf Q,\mathsf T$ exactly for $u,y$ near $(p,z)=(0,0)$, where their minor is a unit. The remaining normalized $\mathsf W$ after substitution is divisible by $p^2$ by \eqref{eq:originshift}. Its restriction to $z=0$ vanishes identically by \eqref{eq:referencenull} and uniqueness. Hence it is divisible by $p^2 z$. The quotient is a unit. Indeed at $p=0$ the coefficient of $p^2$ in the remaining row is, up to sign, the compatibility determinant divided by the invertible minor. Its zero at $z=0$ is simple, with leading coefficient a nonzero constant times $cw$. This forces $z=0$, impossible since $g\ne0$ in the field.

\smallskip\noindent\emph{Directions with zero normalized $\chi$.}
Use $g$ as scale. At $(-1/2,0,-1/4)$ in the coordinates $(p/g,\chi/g^2,V/g^2)$, the first three normalized rows have determinant $1/243$. The line $p=-g/2,\ \chi=0,\ V=-p^2$ solves them exactly for every $g$ near zero. The unique small perturbation would still have $\chi=0$. This contradicts $Z_-\ne0$.

The two remaining directions have $p/g$ tending to $-k$ for $k=0,1$. Write
\[
 x=p/g+k,\qquad u=\chi/g^2,\qquad y=V/g^2 .
\]
All three are small. Solve the first normalized row for $y$. By Appendix~\ref{app:originlast}, the remaining two rows $\mathsf W,\mathsf T$ start in degree two in $x,u$ for every small $g$. At $g=0$ the quadratic parts are
\[
\begin{array}{c|cc}
 k&\mathsf W&\mathsf T\\\hline
 0&-656u(x+2u)/9&38u(x+2u)/9\\
 1&-16(x-5u)(x-2u)/3&2(16x-5u)(x-2u)/27 .
\end{array}
\]
There is one possible extra direction, namely $u=o(x)$ for $k=0$. The coefficient of $x^2$ vanishes \emph{identically in $g$} in that row of the table, by the pure cubic calculation in Appendix~\ref{app:originlast}. The coefficients of $xu,x^3$ at $g=0$ in the two equations are
\[
 (-656/9,-272/27),\qquad (38/9,17/27).
\]
The two pairs are independent. Divide by a largest one of $xu,x^3$. The other terms, including $u^2$, are smaller, giving a contradiction.

Thus $r=x/u$ is integral and $[r]=4k-2$. Divide the two remaining rows by $u^2$ and solve $\mathsf W$ for $r$ near this simple root. We obtain one equation $G(g,u)=0$ from $\mathsf T$. It is divisible by $g^2$ as a formal series. To see why, first let $u$ be an indeterminate and work over its Laurent series field. The conic of Lemma~\ref{lem:udirections} has a unique branch
\[
 2u+(ur-k)^2+(ur-k)=0,\qquad r(0)=4k-2 .
\]
Here the common factor $u$ is removed before solving for $r$. On this branch the $p$ and $g$ charts overlap over the Laurent series field, since $p/g=ur-k$ is nonzero there. The first-order solution \eqref{eq:originshift} holds on the overlap, with $u$ now fixed. The change of parameter is legitimate because the derivative of $P(P+1)$ in $P=p/g$ is nonzero at $P=-k$. Thus the constant and linear coefficients in $g$ of $G$ vanish over the Laurent series field. They already vanish in the power series ring by injectivity.

Finally, the two constant terms of $G/g^2$ at $(g,u)=(0,0)$ are
\[
 -\tfrac6{41}cw\quad(k=0),\qquad \tfrac{58}{9}cw\quad(k=1)
\]
by Appendix~\ref{app:originlast}. Both are units. This contradicts $g\ne0$ and completes all directions at the common point.
\end{proof}
Together with Proposition~\ref{prop:unit}, this excludes case~2.

\subsection{Dimension two}\lab{case:1}

In dimension two the curvature pole leaves one free variable, $w=[W]$. Each case will supply one scalar observation, a known linear combination of several unknown functions. Differentiating the observation recovers the functions as rational functions of $w$. Their differential equations restrict their poles and finally their coefficients. We begin with torsion of the same order as curvature.

\paragraph{The leading data needed.}
At the place of Local input~\ref{red:selection}, suppose $[\tau/k]\ne0$. The leading data used in this case are
\begin{equation}\lab{eq:equalhead}
 [(\tau/k)^2]=-1,\qquad [X]=[D\tau/\tau]=2w/3 .
\end{equation}
\scope{The ensuing calculation assumes \eqref{eq:equalhead}. It does not classify the possible leading ratios at the selected place. The formal exclusion for dimension two applies before this choice of leading data.}
By \eqref{eq:firstfield}, $[DW]=-c-w^2$. Since $w$ is transcendental and $k$ has a pole, $W,k$ are algebraically independent. Indeed a valuation trivial on $\C(W)$ is trivial on every algebraic extension of that field. In dimension two $\field$ is therefore finite over $\C(W,k)$. Lemma~\ref{lem:log} with scale one applies by \eqref{eq:equalhead}. Denote the residue derivation by a prime. On rational functions it is
\[
 f'=-(c+w^2)\frac{df}{dw}.
\]

Normalize the four deviations
\[
 X-2W/3,\qquad D\tau/\tau-2W/3,\qquad (\tau/k)^2+1,\qquad 1/\tau
\]
by a member of least valuation $\rho$. Write $(A,B,C,L)$ for their residues after division, and $\nu=[D\rho/\rho]$. They are not all zero. Set $\mathscr D f=f'+\nu f$. For each deviation $q$ the product rule gives $[Dq/\rho]=\mathscr D[q/\rho]$. In particular $\mathscr D C=2(A-B)$ and $\mathscr D L=-2wL/3$.

Appendix~\ref{app:two} derives the remaining equations from the same position coefficients as in Section~\ref{sec:rows}. Put $Y=(A,B,C)^t$. The equations have the form
\begin{equation}\lab{eq:threeobs}
 \begin{gathered}
 45\,\mathscr D Y=M Y+45 L\, (U,V,0)^t,\qquad bY=-P L,\\
 M=\begin{pmatrix}
 -53w&278w&19c-78w^2\\
 58w&-103w&-14c+18w^2\\
 90&-90&0
 \end{pmatrix},\qquad b=(13w,-40w,21w^2-2c).
 \end{gathered}
\end{equation}
Here the row $b$ is local to this argument, and $U,V,P$ are polynomials over $\C$ of degree at most two. Only one combination of their coefficients will matter,
\begin{equation}\lab{eq:physicalforce}
 4V-U=6a+\frac{\lambda}{9}(4w^2-3c).
\end{equation}

\begin{lemma}[A rational function test]\lab{lem:rank}
Let $U,V,P\in\C[w]$ have degrees at most two. Suppose \eqref{eq:threeobs} and $\mathscr D L=-2wL/3$ hold for a nonzero column $(Y,L)$, with $w$ transcendental, $w'=-c-w^2$ and $c\ne0$. Then $L\ne0$. There exist complex constants $\alpha,\gamma$ such that
\begin{equation}\lab{eq:affinetest}
 4V-U=\alpha(4w^2-3c)+\gamma w.
\end{equation}
\end{lemma}
\begin{proof}
We first explain the choice of variables. In the scalar observation the first two entries are multiplied by $w$ and the third by a quadratic. Giving the third entry one extra factor of $w$ puts all three on the same scale at infinity. Put
\[
 t=c/w^2,\qquad \partial f=f'/w,\qquad Z=(A,B,wC)^t,\qquad
 \mathcal L f=\partial f+(\nu/w+2/3)f .
\]
Then $\mathcal L L=0$, and \eqref{eq:threeobs} becomes
\begin{equation}\lab{eq:weightedobs}
 \begin{aligned}
 45\mathcal L Z&=N Z+45L F,& b_*Z&=-PL/w,\\
 N&=\begin{pmatrix}
 -23&278&19t-78\\58&-73&18-14t\\90&-90&-15-45t
 \end{pmatrix},&
 b_*&=(13,-40,21-2t),
 \end{aligned}
\end{equation}
where $F=(U,V,0)^t/w$. The term $-45(1+t)$ added in the last diagonal entry comes from differentiating $wC$.

\emph{Recovering three quantities from one observation.}
Starting with $b_0=b_*$ and $g_0=-P/w$, form two more equations $b_j Z=g_j L$ by
\[
 b_{j+1}=45\partial b_j+b_jN,\qquad
 g_{j+1}=45\partial g_j-45 b_j F .
\]
This is just the product rule, since $\mathcal L(b_jZ)=(\partial b_j)Z+b_j\mathcal L Z$. Let $Q$ have rows $b_0,b_1,b_2$. They are polynomials in $t$ as $\partial t=2t(1+t)$. At $t=-1,0$ each differentiation of a polynomial in $t$ contributes zero. Thus the rows there are simply $b_*,b_*N,b_*N^2$. Here are both rank checks, with entries reduced modulo seven,
\begin{equation}\lab{eq:smallranks}
 Q(-1)\equiv\begin{pmatrix}6&2&2\\4&5&4\\5&2&4\end{pmatrix},
 \qquad Q(0)\equiv\begin{pmatrix}6&2&0\\6&3&2\\6&2&4\end{pmatrix}.
\end{equation}
Their determinants reduce to $4$ and $3$. In particular $Q$ is invertible over $\C(w)$, and even at both indicated values. If $L=0$ then $Z=0$, a contradiction. Solving for $Z/L$ gives rational functions $(x,y,wz)$ of $w$.

\emph{Where could a pole occur?}
In the unweighted variables $v=(x,y,z)^t=Y/L$ the common rate $\nu$ drops out,
\begin{equation}\lab{eq:unweighted}
 -45(c+w^2)\frac{dv}{dw}=(M+30w\,\mathrm{Id})v+45(U,V,0)^t .
\end{equation}
At a finite pole away from $w^2=-c$, a component of maximal pole order would gain one order on the left, while the right could not. At $w^2=-c$ the point is nonzero. All $g_j$ are regular there and $Q(-1)$ is invertible, so there is no pole there either. Thus $x,y,z$ are polynomials.

At infinity $\partial=-(w+c/w)d/dw$ preserves the bound $O(w)$ on rational functions. The $b_j$ are bounded and $g_0,F$ are $O(w)$, so all $g_j$ are $O(w)$. Invertibility of $Q(0)$ gives $x,y,wz=O(w)$. Consequently $z=z_0$ is constant and $x=x_0+x_1w$. The last row of \eqref{eq:unweighted} gives $y=x+wz_0/3$. Four times the second row minus the first now yields
\[
 4V-U=(x_1-z_0/9)(4w^2-3c)+7x_0w ,
\]
as claimed.
\end{proof}

Figure~\ref{fig:poles} separates the points used for the pole test from the two points that reveal the contradiction. At the two roots of $4w^2=3c$ the values in \eqref{eq:affinetest} sum to zero. The two values in \eqref{eq:physicalforce} sum to $12a\ne0$. We are evaluating polynomial identities, so the two points need not occur on a real magnetic axis. This rules out \eqref{eq:equalhead}.

\begin{figure}[htbp]
\centering
\begin{tikzpicture}[font=\small,>=Stealth,line cap=round,line join=round]
\definecolor{pointred}{RGB}{154,58,17}
\begin{scope}[scale=1.47]
 \draw[->,ink!60] (-1.78,0)--(1.78,0) node[below left] {$\Re$};
 \draw[->,ink!60] (0,-1.36)--(0,1.38) node[left] {$\Im$};
 \node[ink,below left] at (0,0) {$0$};
 \foreach \y/\labv in {1/i,-1/-i}{
  \draw[sea,very thick,fill=white] (0,\y) circle[radius=2.3pt] node[right=4pt] {$\labv$};
 }
 \foreach \x/\labv in {-.866025/-,.866025/+}{
  \fill[pointred] (\x-.05,-.05) rectangle (\x+.05,.05);
  \node[pointred,below=3pt] at (\x,0) {$\labv\sqrt{3}/2$};
 }
\end{scope}
\draw[ink!18] (2.92,-1.82)--(2.92,1.82);
\begin{scope}[shift={(3.42cm,0)}]
 \draw[sea,very thick,fill=white] (0,1.31) circle[radius=2.3pt];
 \node[anchor=west,text width=7.05cm] at (.21,1.31)
 {At $\pm i$ the differential equation degenerates.\\The observation matrix $Q(-1)$ is invertible.};
 \node[ink] at (0,.05) {$\infty$};
 \node[anchor=west,text width=7.05cm] at (.21,.05)
 {At infinity $Q(0)$ controls growth.\\Only affine functions and constants remain.};
 \fill[pointred] (-.07,-1.28) rectangle (.07,-1.14);
 \node[anchor=west,text width=7.05cm] at (.21,-1.21)
 {At $\pm\sqrt3/2$ the adjustable even term vanishes.\\The two predicted sums disagree.};
\end{scope}
\end{tikzpicture}
\caption{The complex plane of $w/\sqrt c$ in Lemma~\ref{lem:rank}. The matrix argument is $t=c/w^2$, so $t=0$ tests infinity. At the origin one uses the unweighted system \eqref{eq:unweighted}. These are points of a rational function identity.}
\lab{fig:poles}
\end{figure}
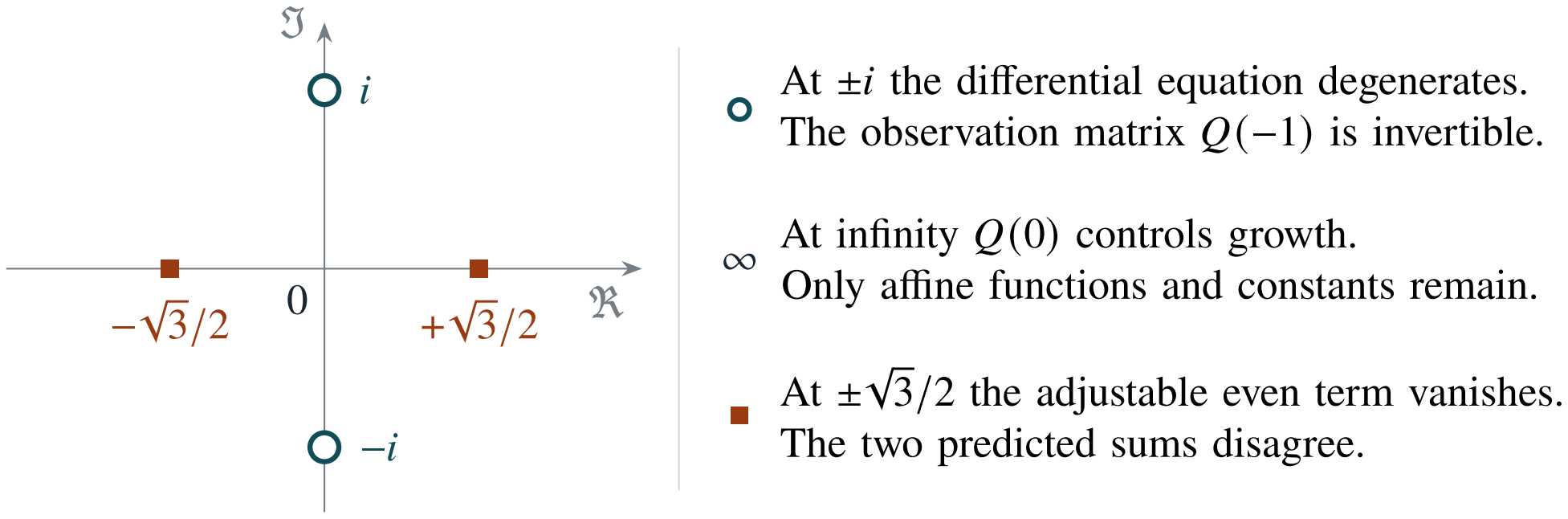

\paragraph{Smaller torsion.}

Now suppose $[\tau/k]=0$. We need the two further conclusions
\begin{equation}\lab{eq:smallhead}
 \tau\in\val,\qquad X\in\val,\quad [X]=w .
\end{equation}
\scope{We assume \eqref{eq:smallhead} in this calculation. The vanishing of $[\tau/k]$ alone would still allow a pole of $\tau$ of smaller order than that of $k$.}

The strategy is again to use one scalar observation to recover rational functions. There is a new difficulty. The quantities we want to recover are corrections divided by a small parameter, and at first we do not even know whether the quotients are integral.

Put $\xi=k^{-2}$, $f=D\tau$, $v=Wf$ and $U=c\tau+v$. The usefulness of $U$ is that the leading terms in $DU$ cancel when $Df$ agrees with $Wf$. As in the preceding argument $D$ preserves the valuation ring and its maximal ideal. In the following formulas we write $z=W^2$ before reduction and $z=w^2$ after it. In particular the reduced $z$ is transcendental. The operator $E=-WD$ induces $2z(z+c)d/dz$ on $\C(z)$.

\begin{lemma}[One observation for smaller torsion]\lab{lem:bounded}
Under \eqref{eq:smallhead} there are constants $\theta,d,n\in\C$ with
\begin{equation}\lab{eq:match}
 \begin{gathered}
 [\tau]=\theta,\quad [f]=0,\quad
 ad=c(2c\theta^2-c\theta\lambda-2a\theta+2a\lambda),\\
 2d\theta+n+2c\theta^2-4c\theta\lambda=0 .
 \end{gathered}
\end{equation}
Define three polynomials of a scalar argument $u$ by
\begin{align*}
 L(u)&=2(a-9d-12u+15c\lambda),\\
 B_0(u)&=6u^2+(4d-2a-9c\lambda)u-da+2nc+2ac\lambda,\\
 C_0(u)&=c\big(2u^2+(2d-4c\lambda)u+nc\big).
\end{align*}
Then the column $A$ is small, and the two quotients $h$ and $b_0 A/\xi$ are integral, where
\[
 A=(v^2,L(U)v,B_0(U),C_0(U))^t,\quad
 b_0=(18z-6c,z,z,1),\quad h=(Df-Wf)/\xi .
\]
Their residues $H(z)=[h]$ and $e(z)=[b_0 A/\xi]$ are polynomials of degrees at most one and three. Writing subscripts for coefficients, the entries we need are
\begin{equation}\lab{eq:initialobs}
 \begin{aligned}
 e_3&=-132c\theta^2,& H_1&=-8(a+\theta^3),\\
 e_2\big|_{\theta=0}&=-8ca\lambda,&
 H_0\big|_{\theta=\lambda=0}&=-3ca .
 \end{aligned}
\end{equation}
\end{lemma}
The proof in Appendix~\ref{app:bounded} first determines the leading torsion by testing for an algebraic primitive. A single product identity then produces $b_0 A$. Keeping the observation intact makes the following recovery possible.

\begin{proof}[Exclusion assuming the lemma]
Write $W_1=(DW+c+W^2)/\xi=a(\lambda-2\tau)-a^2\xi$. By direct differentiation,
\[
 Ez=2z(z+c)-2z\xi W_1,\quad E\xi/\xi=2WX,\quad
 Ev=cv+EU,\quad EU=-\xi(z h+W W_1f).
\]
Let $\Delta=\operatorname{diag}(2c,c,0,0)$ and $r=(0,L(c\theta),B_0'(c\theta),C_0'(c\theta))^t$, where primes differentiate the polynomial argument. The four expressions were chosen so that their derivatives separate to first order,
\[
 \left[(EA-\Delta A)/\xi\right]=-zH(z)r.
\]
Indeed $E(v^2)-2cv^2=2vEU$ and $E(Lv)-cLv=(L+vL')EU$. The remaining two entries follow by the chain rule.

\emph{Recovery.} Suppose $b$ is a polynomial row with $bA/\xi$ integral and residue in $\C(z)$. The same holds for
\[
 b_{\rm new}=2z(z+c)b'+b\Delta-m(z)b
\]
with any polynomial $m$. To see this, differentiate $bA/\xi$ by $E$. The correction $-2z\xi W_1 b'A/\xi$ is small because $A$ is small. All the other terms apart from $b_{\rm new}A/\xi$ have known rational residues. Starting from $b_0$, choose $m$ successively to clear the last nonzero column of each new row. The three steps are
\[
\begin{array}{c|rrrr}
m &1&2&3&4\\ \hline
0&12(-c^2+6cz+3z^2)&z(3c+2z)&2z(z+c)&0\\
2c+4z&192c^2z&3c^2z&0&0\\
3c+2z&192c^3z&0&0&0
\end{array}
\]
Together with $b_0$ the rows are triangular in reverse column order. Their pivots are units since $c\ne0$ and $w$ is transcendental. Only now can we conclude that every $A_j/\xi$ is integral with rational residue $F_j(z)$.

\emph{Comparison at infinity.} Each component satisfies a scalar equation
\begin{equation}\lab{eq:scalarres}
 2z(z+c)F_j'+(2z-\Delta_{jj})F_j=-zH(z)r_j .
\end{equation}
A leading power $z^m$ with $m>1$ would produce a nonzero term of degree $m+1$ with multiplier $2(m+1)$. Hence $F_j=O(z)$ and the coefficient of $z$ in its expansion at infinity is $-H_1r_j/4$. Since $e=b_0 F$ has growth at most quadratic, \eqref{eq:initialobs} gives $\theta=0$. Thus $d=2c\lambda$ and $r_2+r_3=-7c\lambda$. The coefficient of $z^2$ in $b_0F$ is now $2a(r_2+r_3)=-14ac\lambda$. Comparison with $-8ac\lambda$ forces $\lambda=0$.

\emph{One scalar equation suffices.} Now $r_2=2a$. A finite pole of $F_2$ could occur only at $0$ or $-c$, since elsewhere differentiation would increase its order. For a negative leading exponent $m$ at these two points the leading multipliers on the left of \eqref{eq:scalarres} are respectively $c(2m-1)$ and $-c(2m+3)$. Neither vanishes for an integer $m$. Thus $F_2$ is a polynomial, and substitution at zero gives $F_2(0)=0$. It must be $\alpha z$. Comparing $z^2$ and $z$ now gives
\begin{equation}\lab{eq:smalltest}
 4\alpha=16a^2,\qquad c\alpha=6ca^2 .
\end{equation}
This is impossible since $ac\ne0$.
\end{proof}

Both contradictions in dimension two exploit the same constraint. A local correction that looked like an additional unknown function has to be rational with very few possible poles. The equilibrium fixes more of its coefficients than such a function can accommodate.

\section{The curve case and two incompatible local conditions}\lab{sec:ends}
\route{V (continued)}{One case remains. Two local tests on a single algebraic curve must agree on the profile of the transported disc.}

A single place in dimension one has residue field $\C$. Hence the independent residues available in higher dimensions are lost. What replaces them is the possibility of comparing \emph{all} places. We first seek a pole shared by $k$ and $W$. Its expansion restricts constants of the transported disc. A second place tests those same constants in a different expansion. This is why two individually consistent local calculations can be mutually incompatible.

When $\mathfrak d=1$, $\field$ is the function field of a complex algebraic curve. Each nonconstant $f\in\field$ has a pole. Indeed $f$ is transcendental over $\C$, and the infinity valuation on $\C(f)$ extends to the finite extension $\field$. Thus a function integral at \emph{all} places is constant. If it is real on a real arc where its expression is defined, this constant is real. The condition at all places is crucial when the expression contains $1/k$.

Set
\[
 c=ab,\quad X=Dk/k,\quad U=k^2,\quad Y=UW,\qquad
 P=cU+(Y^2+a^2)/U .
\]
In this section $P$ is an auxiliary function. It collects the two competing terms in the Riccati equation. Direct differentiation gives
\begin{align}
 DU&=2XU,\qquad DY=2XY-P+a(\lambda-2\tau),\lab{eq:curve}\\
 DP&=2XU\bigl(c-(Y^2+a^2)/U^2\bigr)+2W DY .\nonumber
\end{align}
Along the real axis $U,P>0$. At a complex place the coefficient $c+W^2$ can vanish. The order of $P$ then drops, exposing the next coefficient.

\subsection{From all poles to one common pole}\lab{case:0}
Suppose that $k,W$ have no common pole. Every pole of $k$ is then either \emph{strong} ($X$ has a pole) or \emph{tangent} ($X$ is integral). At a tangent pole distinguish \emph{slow} and \emph{fast} according as $\tau$ is integral or has a pole. These names refer solely to orders in the function field. At a fast pole we shall use $N=[X]/[W]$. To separate the profile parameters from the local data write
\[
 d=P_0-bP_2/a,\qquad B_p=2bP_2/a-b\lambda,\qquad L=b\lambda .
\]
The symbols $P_j$ are still coefficients of the disc data in Section~\ref{sec:rows}.

\begin{claim}[Local input in the absence of a common pole]\lab{red:rates}
Strong and tangent poles cannot coexist. The all-strong and all-slow alternatives are excluded. In the remaining case every pole of $k$ is fast, $P_1=0$ and there is one ratio $N\in\{1,2/3,7/16\}$ at all poles. At finite $k$ the functions $P,Y,DU,DY$ are integral. If $DP$ has a pole at finite $k$, then $k$ and $X-W$ have zero residue and $Y$ is a unit. At every pole of $k$,
\begin{equation}\lab{eq:leadingfast}
 \begin{gathered}
 W=w+S_*/k+O(k^{-2}),\quad X=Nw+V_*/k+O(k^{-2}),\quad
 \tau=t_* k+t_1+O(k^{-1}),\\
 w^2=-c,\qquad t_*^2=E\ne0,\qquad
 (N-2)wS_*=2at_*,\qquad d=2N+(8N-2)E .
 \end{gathered}
\end{equation}
The extra conditions for $N=1$ are given below. The other two rates are treated in Appendix~\ref{app:orbit}.
\end{claim}
Here $O(k^{-j})$ denotes membership in $k^{-j}\val$. Finite places matter because $(Y^2+a^2)/U$ could have a pole at $k=0$. At a tangent pole the logarithmic derivative of $1/k$ is integral. In a uniformizer $t$ with $1/k=t^m$ one has $Dt=-Xt/m$. Thus $D$ preserves the orders of remainders in the sense $D(t^j\val)\subseteq t^j\val$. This only asserts a bound. The order of a differentiated term can increase.

\paragraph{What must be proved when $N=1$.}
Put $\kappa=16E$, $\alpha=\kappa a^2$. We need two global relations
\begin{equation}\lab{eq:energies}
 P^2-\alpha U-\beta P=\gamma,\qquad DY=-2cU+\eta P+\theta .
\end{equation}
The local input in this case includes $(2E-1)(6E+3+B_p)=1$ and a shared real $H_*$ with $wV_*=at_*H_*$. The signs of $w,t_*$ can depend on the place. At each pole we obtain
\[
 P=p k+O(1),\qquad p=2wS_*=-4at_*,\qquad p^2=\alpha .
\]
The coefficient of $k$ in $DY+2cU$ in \eqref{eq:curve} is $2wV_*-2at_*=\eta p$, where $\eta=(1-H_*)/2$. Thus $DY+2cU-\eta P$ is integral everywhere and equals a real constant $\theta$.

Write $V=DP$ and $D_*=DU-2Y$. At infinity $D_*=2(V_*-S_*)k+O(1)$. If $2+H_*=0$, the leading coefficient vanishes, so $D_*$ is constant and $\eta=3/2$. We treat this case separately. Otherwise put $s=2c/(2+H_*)$, $\ell=-\alpha H_*/2$. We claim that there are real constants $\mu,C$ such that
\begin{equation}\lab{eq:oneenergy}
 V-sD_*=\mu,\qquad V^2+c\alpha U-\ell P=C .
\end{equation}

\begin{proof}[Proof of \eqref{eq:oneenergy}]
First examine a pole of $k$. Write $W=w+S_*/k+R_2/k^2$, with $R_2$ integral. In the shear equation $DW=-c-W^2+a(\lambda-2\tau)/k^2-a^2/k^4$, multiplication by $k^2$ and cancellation of the term in $k$ give
\[
 DR_2=S_*V_*-S_*^2+a(\lambda-2t_1)+O(1/k)
\]
where $\tau=t_*k+t_1+O(1/k)$. The coefficient of $R_2$ cancels since $[X]=w$. The derivative of an integral element has zero residue at a tangent pole, so $DR_2=O(1/k)$. From $P=p k+2wR_2+S_*^2+O(1/k)$ it follows that
\[
 V=p(wk+V_*)+O(1/k).
\]
Now $2s(V_*-S_*)=pw$ and $2p^2wV_*=\ell p$. Thus both expressions in \eqref{eq:oneenergy} are integral at these poles.

The difficulty at finite $k$ is a possible pole of $V$. First form the difference of the second expression and the square of the first,
\[
 2sD_*V-s^2D_*^2+c\alpha U-\ell P.
\]
It is integral even at such a pole. Indeed the finite-place input gives $U$ small, $Y$ a unit and $X-W$ small, hence $D_*=2U(X-W)=o(U)$. Here and below $o(f)$ denotes $f\mathfrak m$. Since $DU=2Y+D_*$ is a unit, $D$ on the curve equals $(DU)\partial_U$ in the local Puiseux expansion. With $r=[P]$, write $P-r$ of order $q$ in $U$. A pole of $V$ requires $0<q<1$ and $UV/(P-r)$ has residue $2q[Y]$. In particular $D_*V=o(P-r)$.

The difference is therefore constant. At a proposed pole of $V$ its value is $-\ell r$. Subtract this value, divide by $P-r$ and take residues. This forces $\ell=0$, hence $\eta=1/2$. But the differentiated conic gives
\[
 UV=2Y\big((\eta-1)P+\theta\big)-(P-2cU)D_* .
\]
Its constant term implies $(\eta-1)r+\theta=0$ and the coefficient at order $q$ then gives $q=\eta-1$, impossible. This proves integrality of $V$ at every finite place. Both expressions in \eqref{eq:oneenergy} are now constant.
\end{proof}

\begin{lemma}[Completing the energy relation]\lab{lem:completeenergy}
Under \eqref{eq:oneenergy} the first equation in \eqref{eq:energies} holds with real $\beta,\gamma$.
\end{lemma}
\begin{proof}
Set $G=s-2c=2s(\eta-1)$. Differentiating $Y^2=UP-cU^2-a^2$ and eliminating $DU,DY$ gives
\begin{equation}\lab{eq:joined}
 GV+\frac P U(V-\mu)+2c\mu=W(GP+2s\theta).
\end{equation}
The energy implies $V$ is integral at finite $k$. At the poles, $V=O(k)$ and $V^2/U=-c\alpha+O(1/k)$. Suppose $G\ne0$. Square \eqref{eq:joined} and retain only terms modulo $\val$. Using $W^2=-c+P/U-a^2/U^2$ and $P^2/U=\alpha+O(1/k)$, the two sides become
\[
 G^2V^2-2Gc\alpha P+4Gc\mu V,\qquad
 -cG^2P^2+G^2\alpha P-4cGs\theta P .
\]
It follows that $G(V^2+cP^2)-s(\alpha-4c\theta)P+4c\mu V$ is integral everywhere, hence constant. On the real orbit differentiate to obtain
\[
 (2GV+4c\mu)DV=\bigl(s(\alpha-4c\theta)-2GcP\bigr)V .
\]
At an extremum of the periodic function $P$ we have $V=0$. If $\mu\ne0$, this equation and $DP=V$ are a regular system there. Uniqueness forces the constant solution locally and analyticity extends it, contrary to the pole of $P$. Therefore $\mu=0$. Divide the constant expression by $G$ and subtract the energy in \eqref{eq:oneenergy}. Division by $c$ gives the required quadratic.

If $G=0$, put $v=[V/k]$ at a pole. Equation~\eqref{eq:joined} gives $pv+2c\mu=2s\theta w$. Both $pv$ and $w$ are purely imaginary since $(pv)^2=-c\alpha^2$ and $w^2=-c$. Hence $\mu=0$. Now $PV=2s\theta Y$, so $D(P^2-2s\theta U+2\theta P)=0$. Dividing this constant expression by $U$ at a pole gives $2s\theta=\alpha$.
\end{proof}

\paragraph{The constant defect.}
Suppose $D_*=h$ is constant and $\eta=3/2$. Set $S_h=2U(P+2\theta)+h(2Y+h)$. Using $DU=2Y+h$ and $U\,DP=2Y\,DY-(P-2cU)DU$ gives
\[
 D(S_h/k^3)=-6h(Dk)^2/k^3.
\]
Integration over a real period gives $h=0$ since $k$ is positive and nonconstant. Thus $X=W$ and $P=r+e k$ with $r=-2\theta$, $e^2=\alpha$ by the leading term. These data violate the original row $R$. Indeed, put $f(k)=(r+e k)k^2-ck^4-a^2$. In the degree-two recurrence use
\[
 Y^2=f(k),\qquad Dk=Y/k,\qquad DY=f'(k)/(2k),\qquad S=Y/(ak^2).
\]
Upon replacing $Y^2$ by $f(k)$ the result is a Laurent polynomial with
\begin{equation}\lab{eq:defectlow}
 [k^j]R=0\quad(j<-2),\qquad [k^{-2}]R=e^2/(4a)\ne0 .
\end{equation}
Appendix~\ref{app:orbit} gives the coefficient calculation. This is impossible because $k$ is nonconstant.

\begin{example}[What the energy equations leave open]\lab{ex:trace}
Let $q=\cos s$ where $s$ now denotes arclength. Set
\[
 c=\alpha=1,\quad a^2=27/64,\qquad
 P=q+5/2,\quad U=(q+3/4)^2+5/16,\quad Y=(q+1)Dq .
\]
Then $Y^2=UP-U^2-a^2$, $DY=-2U+2P-9/4$ and $DP=-2(DU-2Y)$. Both $(DP)^2+U-3P/2$ and $(DP)^2+P^2-5P$ are constant. These are genuine periodic scalar data with $U>0$. To exclude such a motion we still need the physical row.
\end{example}

\paragraph{A real oscillator forced by the two global relations.}
We give the argument for all three ratios together. The letter $T$ in this calculation denotes an orbit parameter, replacing the scale used in Section~\ref{sec:sectors}.
\begin{lemma}[Real orbit]\lab{lem:realorbit}
Suppose $N\kappa\ne0$, $k$ is nonconstant, $DP$ is integral wherever $k$ is integral and
\begin{equation}\lab{eq:pairN}
 P^2-\kappa a^2 U-\beta P=\gamma,\qquad DY=-2NcU+\eta P+\theta
\end{equation}
with real constants. There are real $T,J$ and a nonconstant real observable $x$ with
\begin{equation}\lab{eq:orbit}
 \begin{gathered}
 v=x^2+2T(x-J),\qquad h=1+2J-(x+2T-1)^2,\\
 \frac{4b^2}{\kappa}U=v,\qquad \frac{4b^2}{\kappa}Y=x\sigma,\qquad
 Dx=N\sigma,\quad \sigma^2=ch,\quad D\sigma=Nc(1-2T-x),\\
 4ab^3=\kappa^2T(T-1)J^2,\qquad
 \eta=N(3/2-T),\qquad \beta b/a=\kappa((1-2T)J-T).
 \end{gathered}
\end{equation}
In particular $T(T-1)>0$, $J\ne0$, $1+2J>0$ and $\kappa T<0$.
\end{lemma}
\begin{proof}
Regard $U$ as a quadratic in $P$. The conic then makes $Y^2$ a quartic in $P$. Translate to remove its cubic term by setting
\[
 d_0=\frac{\beta b}{\kappa a}+\frac12,\qquad z=\frac{2bP}{\kappa a}-d_0,\qquad
 y=\frac{4b^2Y}{\kappa},\qquad C_0=d_0-d_0^2-\frac{4b^2\gamma}{\kappa^2a^2}.
\]
Thus $4b^2U/\kappa=z^2+z+C_0$, and $y^2=-cF(z)$, $Dy=-2NcG(z)$ with
\[
\begin{aligned}
 F(z)&=(z^2+z+C_0)(z^2-z+C_0-2d_0)+16ab^3/\kappa^2,\\
 G(z)&=z^2+mz+n,\qquad m=1-\eta/N,\qquad
 n=C_0-\eta d_0/N-2b\theta/(\kappa aN).
\end{aligned}
\]
Differentiation gives $(F'/4)Dz=NyG$. Hence
\[
 -\frac{(Dz)^2}{cN^2}=\frac{FG^2}{(F'/4)^2}.
\]
The right side has no pole at any finite $z$. Indeed a finite pole on the $z$-line would lift to a place of the curve with $U$ finite, where $Dz$ is integral by hypothesis. Consequently the fraction equals its polynomial part, which by division is $S(z)=(z+m)^2+2n$.

On a real arc where $Dz\ne0$ we have $S<0$, so $n<0$. The two roots of $S$ are simple. In $FG^2=S(F'/4)^2$ their multiplicities in $F$ must be odd, and all other multiplicities even. Thus $F$ is $S$ times the square of a monic linear polynomial. Its vanishing cubic term forces
\[
 F=(z-m)^2 S,\qquad F'/4=(z-m)G.
\]
Comparison of linear, quadratic and constant coefficients gives successively
\[
 d_0=2mn,\quad C_0=d_0+1/2+n-m^2,\quad
 16ab^3/\kappa^2=4(m+1/2)(m-1/2)(n+1/2)^2.
\]
Set $x=z-m$, $T=m+1/2$, $J=-n-1/2$ and $\sigma=Dx/N$. Cancelling $G$ in the differentiated identity gives $y=x\sigma$. These substitutions give \eqref{eq:orbit}, including $D\sigma$ by differentiating its square in the field. Since $ab^3>0$, the first two sign conditions follow. The third follows from $n<0$. Finally
\[
 v+Th=(1-T)(x+2T)^2.
\]
Here $h\ge0$ and $v$ has the sign of $\kappa$ on the real orbit. If $T>1$ then $v<0$, and if $T<0$ then $v>0$.
\end{proof}

\paragraph{Return to the physical equation.}
For $N=1$ the finite-place hypothesis on $DP$ in Lemma~\ref{lem:realorbit} follows from \eqref{eq:oneenergy}. Substitute the orbit in $R$ and let $c_j$ denote the coefficient of $x^j$ in $2b\kappa^4 vR$. The small number of independent coefficients is crucial here. Appendix~\ref{app:orbit} gives the recurrence and the two combinations used below. The expression is cubic at most, with
\[
 c_3=-2^{20} E^5(B_p+4ET+5E+2T+3).
\]
It vanishes identically since $x$ is nonconstant. Inserting the resulting $B_p$ into the centre condition gives
\[
 (2E+1)\big((4T-1)E-(2T-1)\big)=0.
\]
The coefficient of $bK_0$ is proportional to $v$. Passing to the remainder modulo $v$ removes it. Up to nonzero constant factors the coefficients of that remainder are
\begin{equation}\lab{eq:quadraticpair}
\begin{aligned}
 A={}&64E^2(T-1)(4T-1)J^2-2(T-1)(32ET^2+L^2)\\
    &+8EJ\{4ET(4T^2-T-2)-4T(2T+1)(T-1)+(4T-3)L\},\\
 B={}&32ET\{2T(T-1)-E(4T^2-7T+2)\}J\\
    &+64ET^2(E+T-1)+16ETL+(2T-1)L^2 .
\end{aligned}
\end{equation}

\begin{lemma}[Two real quadratics]\lab{lem:tworows}
Under these signs and the centre condition, $A$ and $B$ cannot both vanish.
\end{lemma}
\begin{proof}
If $(4T-1)E=2T-1$, then $T>1$ would give $E>0$, contrary to $\kappa T<0$. Put $t=-T>0$. The two coefficients of $L^2$ have opposite signs. Subtract the rows and absorb the factors in $E=(2t+1)/(4t+1)$ by putting
\[
 y=\frac{4(2t+1)J}{t},\qquad z=\frac{(4t+1)L}{4t}.
\]
Collecting powers of $t$ gives
\[
 \frac{(4t+1)^2}{4t^2}(A-B)=Q_0+tQ_1+t^2Q_2+256t^3,
\]
where
\[
\begin{aligned}
 Q_0&=(y-3z-1)^2+3z^2+10z+15,\\
 Q_1&=(4z-y+4)^2+4y^2-10y+144,\\
 Q_2&=4(y-2)^2+368.
\end{aligned}
\]
Both remaining univariate quadratics have positive leading coefficients and negative discriminants. Thus $A-B>0$.

If $E=-1/2$, the sign conditions give $T>1$. Both rows vanish at $(J,L)=(0,4T)$ and their sum is
\[
 A+B=(L-4T-(8T-6)J)^2+4(4T-5)J^2.
\]
Take the slope $r=(L-4T)/J$ from this point, using $J\ne0$. Write $r=8T-6+2u$. A zero of the sum requires $4T=5-u^2$, hence $|u|<1$. Restricting the second row to this conic gives
\[
 2B/J=(2T-1)(1+2J)r^2+(u-1)^4>0 .
\]
This again excludes a common zero.
\end{proof}

Together with the two other rates in Appendix~\ref{app:orbit}, this forces a common pole, subject to the local inputs.
\scope{This argument uses the pole classification in Local input~\ref{red:rates}, the finite-place restrictions, the exclusion of mixed, all-strong and all-slow poles, the fast expansions and the additional local conditions preceding \eqref{eq:oneenergy}. It supplies the global obstruction once those restrictions hold. The formal proof of the common-pole conclusion is described in Section~\ref{sec:formal}.}

\subsection{Transport of the common constants}\lab{sec:labels}
A change of section along the axis leaves the polynomials on the transported disc unchanged. This is the restriction that couples the two ends of the argument. The common pole determines several of their coefficients. A slow pole still has a free torsion value, but it has to accommodate those \emph{same} coefficients.

Put $\Xi=4P_0-2bP_2/a-L$, where $L=b\lambda$. Write $m_j,p_j$ for the coefficients of the monomials with $Y$-exponent $j$ in the homogeneous disc polynomials $M_2,I_3-M_3$, respectively, and put $n_2=P''(0)+C'(0)^2+C''(0)$ using the pressure profile. In this subsection use the following scalar parameters, where $H$ now denotes a constant.
\[
 H=bK_0,\quad M=ab^3,\quad D_0=b(p_2-4m_2)/a,\quad N_0=b^2n_2 .
\]

\begin{claim}[Two places]\lab{red:two}
A surviving measured motion has a common pole of $k,W$ and a slow pole of $k$. Its disc coefficients satisfy the static relations \eqref{eq:slowstatic}. The common pole supplies a real parameter $J$ and one of the two pairs
\[
 (\Xi,L)=(52/9,-80/27),\qquad
 (\Xi,L)=(-7796/583,-16761040/339889)
\]
in that order, called labels zero and one. The three equations \eqref{eq:profiles} determine $D_0,M,N_0$ from $H,J$ at this label. At the slow pole $W,X,\tau$ are integral and
\[
 \omega=[W],\qquad \omega^2=-ab,\qquad [X]=\omega/2 .
\]
\end{claim}

The need for a second pole is substantive. An intermediate test at the common pole also admits $\Xi=-169/2$. Removing that value requires higher coefficients. Finding a slow pole for either surviving label also requires ruling out the other possible types at the remaining poles. We separate those local questions from the following implication.

\begin{proposition}[Incompatibility of the two places]\lab{prop:stationary}
The local data in Local input~\ref{red:two} are incompatible with the shear equation and the first three equations of Lemma~\ref{lem:rows}.
\end{proposition}
\begin{proof}
Write $Y=b[\tau]$ at the slow pole, reserving $Y$ for this scalar throughout the calculation. The two real constants $H,J$ map into its residue field as constants. Only $Y$ is evaluated locally. The entire comparison will take place in this one field.

\smallskip\noindent\emph{Choose the independent variable.}
Use $s=(bk)^{-2}$ as a local variable in place of arclength and put
\[
 u=X/\omega,\quad z=W/\omega,\quad y=b\tau,\qquad
 \partial=D/\omega=-2u\,s\,d/ds .
\]
On the normalized curve we may write $s=t^m$ in a formal local parameter $t$, by taking an $m$th root of a unit. Thus the series in $s$ may initially have fractional exponents. The formula for $\partial$ follows by the chain rule on the algebraic extension, and it preserves each order bound. By \eqref{eq:riccati},
\begin{equation}\lab{eq:slowshear}
 \partial z+z^2-1=(2y-L)s+Ms^2,\qquad u(0)=1/2,\quad z(0)=1.
\end{equation}
A first term of $z-1$ at order $0<q<1$ would have nonzero multiplier $2-q$ on the left. Hence $z-1=O(s)$ and $z_1=2Y-L$, where subscripts denote coefficients of powers of $s$. We can now eliminate $y$ entirely.

\smallskip\noindent\emph{Locate the freedom in the series.}
Use the three vanishing expressions
\begin{equation}\lab{eq:slowrows}
 \mathcal R=bsR,\qquad \mathcal Q=b^5s^2Y_3/M,\qquad \mathcal G=bs^2 X_3.
\end{equation}
At a first positive nonintegral order $q$ of $u,z$, write $U,V$ for the two coefficients, allowing one of them to vanish. The coefficients at this order, denoted by $\delta$, satisfy
\begin{align}
 \delta\mathcal R&=2(q-3)U+
 \big((3-q)\Xi+4q-7+(2q^3-11q^2+17q-6)z_1\big)V,\nonumber\\
 \delta\mathcal Q+\tfrac{q(q-1)}6\delta\mathcal R
 &=-\tfrac12(q-2)(q-1)^2V .\lab{eq:slowind}
\end{align}
Appendix~\ref{app:slow} derives this two-row calculation, including the possible simple pole in the normalized expressions. Its determinant is
\[
 -(q-3)(q-2)(q-1)^2 .
\]
Thus no first nonintegral exponent exists. The singular \emph{integer} orders $1,2,3$ explain why one cannot solve for both new coefficients at every step.

\smallskip\noindent\emph{Resolve the three singular orders.}
Write $R_j,Q_j,G_j$ for the coefficients in \eqref{eq:slowrows}. At order one only one relation remains,
\[
 4u_1=(2\Xi-3)z_1+z_1^2-L^2+3L-H-M .
\]
At order two $R_2$ determines $u_2$ in terms of $z_2$. The other two rows at that order constrain the parameters. At order three $R_3$ fixes $z_3$ and $Q_3+G_3$ fixes the delayed $z_2$. At order four $G_4$ after elimination of $u_4$ determines the delayed $u_3$. At order five there is no delayed coefficient to determine. The four equations left over are
\begin{equation}\lab{eq:residualfour}
 A=G_2+2Q_2,\qquad B=Q_2,\qquad C^\circ=Q_3,\qquad D^\circ=G_5,
\end{equation}
each set equal to zero after substitution. The order of elimination and all pivots are given in Appendix~\ref{app:slow}. In particular none of the divisions depends on $H,Y,J$.

\smallskip\noindent\emph{Test the remaining freedom.}
Use earlier equations to shorten the last two. After clearing rational factors, the four polynomials have $8,11,23,23$ terms and degrees $2,3,5,5$. The first three relations reduce every monomial in $H,Y,J$ to a linear combination of a list of $23$ monomials including $1$. Multiply the last relation by each monomial on this list and reduce again. A putative solution would make the vector of the $23$ monomial values a null vector of the resulting rational matrix. Its first coordinate is $1$. But the two determinants are respectively $2$ and $12$ modulo $43$, with all divisions in this last matrix calculation valid modulo $43$ by Appendix~\ref{app:slow}. Both matrices are therefore invertible in characteristic zero. This proves the proposition.
\end{proof}

\scope{This calculation proves incompatibility given Local input~\ref{red:two}. It does not derive the static constraints, classify the common pole, eliminate the third label or produce the slow pole. Section~\ref{sec:formal} describes how the formal argument supplies the simultaneous data needed for the final contradiction.}

\section{Completion of the proof and consequences}\lab{sec:end}
\route{VI}{We combine the seven exclusions with the geometric equivalence of Corollary~\ref{cor:iff}.}

\subsection{The formal reductions used in the proof}\lab{sec:formal}
The computer-assisted part concerns the implication from a physical counterexample to contradictory local data. Its logical form matters. For example, a system of equations at one pole may be consistent even though no closed axis has these expansions. Further, a contradiction conditional on a proposed leading term does not prove that every possible leading term has been considered.

Let $\mathcal A$ denote the universally quantified implication in Theorem~\ref{thm:QSR}, before the geometric refinement. For $0\le i\le6$ write $\mathcal W_i$ for the formal proposition \texttt{Witness80} applied to $i$. This is an existence statement about an equilibrium, a strong pair and a marked transverse section, together with the measured equations and the selection in case $i$. In particular, the coefficients of the disc polynomials belong to one section. They are held fixed under arclength differentiation. The formal selection for case~0 uses $\mathfrak d\le1$, so that the exclusion also covers dimension zero.

The results of the formal calculation that we use are
\begin{align}
 \neg\mathcal A&\ \Longrightarrow\ \bigvee_{i=0}^{6}\mathcal W_i,
       \lab{eq:formalcover}\\
 \mathcal W_i&\ \Longrightarrow\ \bot \quad (1\le i\le6),\lab{eq:formalpos}\\
 \mathcal W_0&\ \Longrightarrow\ 
 \exists\,m,r\quad \mathcal L(m,r).\lab{eq:formalzero}
\end{align}
Here $m$ denotes the marked data, $r$ the remaining profile coefficients, and $\mathcal L$ is the simultaneous condition \texttt{Local196}. We suppress the ambient fields in this notation. The proof of these three implications includes the case analyses for which Sections~\ref{sec:sectors} and~\ref{sec:ends} give only conditional derivations. We describe their mathematical content and the precise point of application.

\paragraph{Exhaustion.}
In \eqref{eq:formalcover} the failure of the existential conclusion implies noncircularity by Proposition~\ref{prop:closed}. The construction of Section~\ref{sec:jets} then gives a measured motion. A solution of the differential equations in isolation would omit the section, the period and the coefficient identities. Keeping this additional information, the dimension bound and the choice of place give the following division. Degrees at most one and exactly two give cases~0 and~1. In degree three the residue of $\eta/T$ is defined, with $T=k^{-2}$. A nonzero residue gives case~2. For zero residue the first decision is whether the normalized first coordinate has a pole (case~3). At finite position its squared length over the residue field can vanish (case~4). Otherwise vanishing and nonvanishing acceleration give cases~5 and~6. This is the disjunction in \texttt{Selected80}. The forward direction of \texttt{counterexample\_iff\_general80} carries the original existential witnesses into this disjunction. No disjointness assumption is used.

\paragraph{Positive indices.}
The correspondence for \eqref{eq:formalpos} is given in Table~\ref{tab:formal}. Each entry in the last column has the full hypothesis $\mathcal W_i$. Thus the exclusion in dimension two includes the choice of projection and the test of the torsion ratio. In the formal calculation, the alternatives at the end of this test are a matched bounded expansion and an equal-order expansion with squared ratio $-1$ and rate $2/3$. The two incompatibilities are applied to these alternatives in \texttt{witness172}. Section~\ref{case:1} instead explains how to use a scalar observation after the leading data have been specified.

\begin{table}[htbp]\centering\small
\begin{tabularx}{\linewidth}{@{}cXl@{}}
\toprule
$i$ & Obstruction examined & Formal exclusion\\ \midrule
6 & Non-null position with nonzero acceleration & \texttt{not\_rotating81}\\
5 & Non-null position with zero acceleration & \texttt{not\_line82}\\
4 & Finite null position in the fast regime & \texttt{no\_four158}\\
3 & Pole in the first coordinate & \texttt{not\_radial93}\\
2 & A unit ratio of the two scales & \texttt{witness170}\\
1 & A place retaining one transcendental residue & \texttt{witness172}\\
0 & Shared profile at the common and slow poles & \texttt{witness197}\\
\bottomrule
\end{tabularx}
\caption{Exclusions in the namespace \texttt{QSR.Integration}. The index denotes a choice of local data attached to a measured motion.}\lab{tab:formal}
\end{table}

\paragraph{Degree at most one.}
For \eqref{eq:formalzero}, the all-place argument excludes the alternative without a common pole. At the stage denoted by \texttt{witness192}, a common pole has been obtained. There remains either an exceptional label $\Xi=-169/2$ with an additional constraint or a surviving label with a second place at which $k$ has a pole and $W$ is integral. Eliminating the exceptional label and testing the second place produces the slow expansion in \texttt{witness195}. The next result, \texttt{witness196}, gives \eqref{eq:formalzero}. Its conclusion contains both of the following assertions for the same $m,r$.
\begin{enumerate}[label=(\roman*)]
\item There are real numbers $H,J$ such that the profile coefficients satisfy the relations for one label $i\in\{0,1\}$ of Section~\ref{sec:labels}.
\item There is a valuation ring containing the constants with the enhanced slow-place equations for those profile coefficients.
\end{enumerate}
The second assertion gives a map $\phi$ from $\R$ into the residue field $E$ by inclusion into $\C$ followed by reduction. This is an injective field homomorphism. In particular $E$ has characteristic zero. Transfer the first assertion by $\phi$ and use the second to obtain the four equations
\[
 A_{ij}\bigl(\phi(H),Y,\phi(J)\bigr)=0,\qquad 1\le j\le4
\]
of Appendix~\ref{sec:cert}, with $Y$ supplied by the slow place. This is the substitution in \texttt{reject196}. Evaluation of \eqref{eq:integer} at this triple gives $n_i=0$ in $E$, contrary to $n_i>0$. Allowing separate profile constants at the two places would invalidate this substitution. The small determinants in Section~\ref{sec:labels} provide a separate way of detecting incompatibility.

\begin{proof}[Proof of Theorem~\ref{thm:QSR}]
Suppose $\mathcal A$ fails. Equations \eqref{eq:formalcover} and \eqref{eq:formalpos} imply $\mathcal W_0$. By \eqref{eq:formalzero} the simultaneous data exist, contradicting the preceding integer identity. This proves $\mathcal A$.

Now fix any input pair on the given equilibrium. Apply $\mathcal A$ to obtain a Killing output. Corollary~\ref{cor:iff} applied to this input identifies its critical curve with a whole circle. Proposition~\ref{prop:closed} applied to that circle constructs the rotation and the smooth relabelling \eqref{eq:output}. The derivative of $F$ has constant nonzero sign, so the partitions by the two labels agree on the closed domain. The rotation is tangent to the boundary. Its complete flow therefore preserves the domain, and $[K,B]=0$ gives equivariance of $B$. Since $K\chi=0$ and $p$ is constant on the leaves, the flow also preserves $p$.
\end{proof}

\subsection{Formal statement and verification}\lab{sec:kernel}
The formal proof uses Lean~4 \cite{Lean} and mathlib \cite{Mathlib}. The closed theorem is
\[
 \texttt{QSR.Integration.conjectureA}\ :\ \texttt{QSR.Target.ConjectureA}.
\]
The quantifiers over $\Omega,B,p$ precede both existential quantifiers over pairs. In the formal statement, smoothness means smoothness on some open neighbourhood of the indicated set. A smooth diffeomorphism of the closed solid torus is encoded by two smooth maps inverse on the two closed sets. Tangency to the boundary is expressed as $d\rho(B)=0$ for every local defining function $\rho$ with $\rho<0$ inside. A periodic immersion injective modulo $2\pi$ parametrizes the critical set, and normal definiteness is tested on every nonzero vector orthogonal to the tangent. No regularity is required of the function witnessing the pressure factorization.

The geometric conclusion is obtained separately in \texttt{ReviewFinal.rotation}. Its circle predicate equates the full critical set on the closure with
$\{x:a\cdot(x-o)=0,\ |x-o|^2=r\}$ for $a\ne0$ and $r>0$. Its output predicate requires a globally smooth strictly monotone $F$ with nowhere vanishing derivative, a strong Killing pair $(F\circ\psi,K)$ and boundary regularity and tangency. These predicates explain why a proof of the existential statement suffices for the input-dependent geometric conclusion.

The recorded verification used Lean~4.19.0. The source graph contains $5\,084$ project modules. The transitive closure of the theorem, including library dependencies, contains $158\,257$ declarations. The axioms in this closure are propositional extensionality, classical choice and soundness of quotients. One replay reconstructs safe project declarations over the imported libraries. A second starts with an empty kernel environment and reconstructs the required library and project declarations. Both were run on the originating machine. These checks concern the formal statement and its proof terms. The identification of the mathematical hypotheses with the predicates above and the shorter derivations in this article require separate scrutiny.

\subsection{Consequences for stellarator design}
The theorem gives two geometric tests of feasibility under Definition~\ref{def:strong}. A prescribed noncircular magnetic axis is incompatible with exact strong quasisymmetry. Even for a circular axis, a boundary that fails to be invariant under rotations about the normal line through the centre is incompatible with the same constraints. The axis determines that line. Relabelling the magnetic surfaces cannot evade either test. A circular axis by itself supplies neither an equilibrium nor a strong pair.

The distinction between exact and approximate symmetry also depends on the observable. Rodr\'iguez, Paul and Bhattacharjee \cite{RPB} compare three measures of quasisymmetry and exhibit differences between them. Our restrictions describe the exact feasible set. A sequence of nonaxisymmetric configurations may approach a symmetric limit or lose regularity. To obtain a positive lower bound for a symmetry defect one would need further control over limits of admissible configurations and a link between the objective and the exact equations. The result gives no estimate of transport or confinement time.

\clearpage
\section*{Supplementary material}
The seven coefficient tables used in Appendices~\ref{sec:cert} and~\ref{app:slow} accompany this article together with three standalone Python scripts for checking the eliminations. The repository contains the formal sources, the verification procedure, the coefficient tables and an index relating statements in this article to formal declarations. The formal source snapshot is identified by Git revision \texttt{ac7eed5fbdef}.
\begin{center}\small
\url{https://github.com/HengyuLi-Ozaki-lab/quasisymmetry-rigidity-theorem}
\end{center}
The additional symbolic calculations use exact arithmetic in Python and SymPy \cite{SymPy}. They can be run separately from the formal verification.

\paragraph{Use of computational tools.}
OpenAI's Codex assisted in the mathematical investigation, the development of the Lean proofs and computational checks, and the drafting and editing of the manuscript.

\clearpage
\addtocontents{toc}{\protect\setcounter{tocdepth}{1}}
\appendix
\section{Three continuation estimates}\lab{sec:estimates}

\begin{lemma}[A point of infinite order vanishing]\lab{lem:point}
Suppose a smooth vector $U$ satisfies \eqref{eq:product} near $0$, with $A$ smooth symmetric, $A(0)=\mathrm{Id}$, and all derivatives of $U$ zero at $0$. Then $U$ vanishes in a neighbourhood of $0$.
\end{lemma}
\begin{proof}
We use the scalar \emph{estimate} of Colombini and Koch \cite[Prop.~5.3, (19)]{CK} so as to treat the coupling explicitly. With $P=(A:D^2)\Delta$, $r=|x|$ and $H$ evaluated at $-\log r$, it gives, after a fixed dilation and for compactly supported punctured tests,
\[
 \sum_{j=0}^4 t^{2-j}\norm{(1+H'')r^{j-4}e^H D^j f}_2
 \le C\norm{e^H P f}_2 .
\]
The two real elliptic factors agree at the centre. The dilation $x=\ell z$ makes their deviations and first scaled derivatives on dyadic annuli $O(\ell 2^{-k})$ for $|z|\asymp2^{-k}$. Use one weight for all components and sum. The term $j=3$ has a factor $t^{-1}$. To absorb it, the weight construction in \cite[\S5]{CK} allows $1+H''$ to dominate a prescribed large multiple of $t\ell K_3 2^{-k}$ on these annuli, where $K_3$ bounds all original cubic derivative coefficients. Indeed these numbers divided by $t$ have arbitrarily small sum on a sufficiently far tail. Fix the principal estimate first and then restrict to that tail, keeping $c t\le H'\le C t$. At order two the required smallness follows from $\ell^2 K_2 r^2$, in scaled radius, and the lower orders gain powers of $t$.

Apply the estimate to an outer cutoff of $U$ times a cutoff removing $r<\rho$. For each fixed $t$, derivatives of the inner cutoff cost at most $O(\rho^{-4})$ and the weight at most $O_t(\rho^{-Ct})$. Flatness makes every such error tend to zero as $\rho\downarrow0$. If the outer cutoff starts changing at $r_2$, the logarithmic weight gain at $r_1<r_2$ is at least $ct\log(r_2/r_1)$. Now let $t$ increase to conclude. This order of the two limits is essential.
\end{proof}

\subsection{A regular hypersurface}
For smooth positive definite $A$ and noncritical $S$ take $\phi=e^{-L S}$ locally with $L$ large and fixed. Use $\norm f_t=\norm{e^{t\phi}f}_2$. We show for compactly supported tests
\begin{equation}\lab{eq:e2}
 E_2(f):=\sum_{j=0}^2 t^{3/2-j}\norm{D^jf}_t
 \lesssim\norm{A:D^2 f}_t .
\end{equation}
Write $D_A=\Div(A\nabla)$, $w=e^{t\phi}f$, $V=A\nabla\phi$, $b=\nabla\phi\cdot V$, $c=\Div V$. The conjugate of $D_A$ gives $P=D_Aw+t^2bw$ and $Q=-t(2V\cdot\nabla w+cw)$. Integration by parts gives
\begin{align*}
 2\pair{P}{Q}&=t\int \bigl[4(A\nabla w)\cdot (DV)^t\nabla w
 -2(V\cdot\nabla A)(\nabla w,\nabla w)\bigr]\\
 &\quad +2t^3\int (V\cdot\nabla b)w^2-t\int D_A(c)w^2 .
\end{align*}
Here the superscript on $DV$ means transpose. With $W=A\nabla S$ and $d=\nabla S\cdot W$,
$V\cdot\nabla b=\phi^3(2L^4d^2-L^3 W\cdot\nabla d)$.
Subtract the value of $S$ at the centre and work where $\phi$ lies between $1/2$ and $2$. The gradient term of order $L^2$ is nonnegative and the remaining negative part bounded by $c_1 L|\nabla w|^2$. Use
$\norm P_2^2\ge-2tM\pair{P}{w}-t^2M^2\norm w_2^2$ with $M=c_2L$. First choose $c_2$ large enough to dominate this negative part, then $L$ to absorb $2Mb$ into the fourth power term, then $t$ large. The resulting estimate controls $t^{3/2}w$ and $t^{1/2}\nabla w$ in norm. The difference between divergence and nondivergence form costs only first derivatives. For the last term of \eqref{eq:e2}, freeze $A$ at the centre. Fourier transformation bounds $\norm{D^2w}_2$ by a constant times $\norm{A(0):D^2w}_2$. Shrink the patch to absorb the difference, then commute the weight back, using the two bounds already obtained. A finite partition gives the same estimate on compact patches of a level, since first-order commutators are absorbed.

For a product apply \eqref{eq:e2} with $A$ to $\Delta f$, and with the identity to $f$ and each first derivative of $f$. This yields
\[
 \sum_{j=0}^3 t^{3-j}\norm{D^j f}_t\lesssim\norm{(A:D^2)\Delta f}_t .
\]
To absorb coupled third derivatives first dilate the neighbourhood by $\ell$ using $S_\ell(z)=(S(x_0+\ell z)-S(x_0))/\ell$. The estimates are uniform for small $\ell$ by the bounds just proved, while the scaled third-order coefficients are $O(\ell)$. Choose $S$ to be the signed defining function plus a small positive multiple of squared distance. The cutoff argument in Section~\ref{sec:front} gives two-sided vanishing from one-sided vanishing.

\subsection{A first-order estimate without differentiating the data}
For compactly supported vector fields on the band, with $\phi=e^{-Lr}$,
\begin{equation}\lab{eq:dc}
 \sqrt t\norm f_t+t^{-1/2}\norm{Df}_t
 \lesssim\norm{(\Div f,\curl f)}_t .
\end{equation}
Put $w=e^{t\phi}f$, $F=e^{t\phi}(\Div f,\curl f)$. The unweighted div--curl identity gives $\norm{Dw}_2\le\norm F_2+ct\norm w_2$. Smooth $w$ by convolution $J$ at radius $\eps/t$ with a fixed rescaled smooth compact probability kernel. Thus $\norm{w-Jw}_2\le(\eps/t)\norm{Dw}_2$. For smooth coefficients $a$, the kernel difference $a(x)-a(y)$ gives $\norm{[a,J]w}_2\lesssim(\eps/t)\norm w_2$ and $\norm{[a,J]\partial_j w}_2\lesssim\norm w_2$ by integration by parts. Commuting the conjugated Laplacian through $J$ therefore costs $O_\eps(t)\norm w_2$. The conjugated Laplacian applied to $w$ consists of first derivatives of $F$ and $O(t)F$ by the div--curl formula. After convolution its norm is at most $c_\eps t\norm F_2$. Apply the scalar estimate to $e^{-t\phi}Jw$ to obtain $\sqrt t\norm{Jw}_2\lesssim_\eps\norm F_2+\norm w_2$. Choose $\eps$ small to recover $w$ and take $t$ large. The unweighted identity then gives the derivative term of \eqref{eq:dc}.

\section{Finiteness of the acceleration choices}\lab{app:fibre}

\begin{lemma}\lab{lem:accel}
On an ordinary motion the two accelerations $D^2 k,D^2 S$ are algebraic over $L_1$.
\end{lemma}
\begin{proof}
We hold $L_1$ fixed and look for a direction in which either acceleration could become unbounded. The determinant of the two leading equations suggests using the following coordinates over $\C$, with $i^2=-1$.
\begin{align*}
 x&=k^3p_1/2,& y&=q_1,& z&=x+iy,& N&=x^2+y^2,\\
 U&=Dk=akS+ax/(4k),&&
 V=DS=a(1+y/2)/k^4-b-aS^2 .
\end{align*}
Thus $\Delta=aN/k^3\ne0$, $x-iy=N/z$, and
$x=(z+N/z)/2$, $y=(z-N/z)/(2i)$. Both coordinate changes are invertible. The new first derivatives $DN,Dz/z$ are related to the two accelerations by an invertible affine change over $L_1$.

If either new derivative is transcendental over $L_1$, take a place where it has a pole and which is trivial on $L_1$. Indeed include that derivative in a transcendence basis over $L_1$ and proceed as in Lemma~\ref{lem:log}. Choose $e$ to be the reciprocal of the larger of the two derivatives. It is small. At the point set
\[
 s=eDN,\qquad m=eDz/z,\qquad l=e^2D(Dz/z).
\]
Then $s,m$ are integral, at least one a unit. As in the radial calculation, freeze $e$ during formal differentiation and write $\partial=eD$. Its rules on $k,S,z,N,s,m,l$ are
\begin{equation}\lab{eq:fibred}
 \partial(k,S,z,N,s,m,l)=(eU,eV,mz,s,F,l,J).
\end{equation}
Here $F,J$ are obtained by solving $e^2R,e^3H$ in succession. The respective pivots are $a/(4k^4)$ and $a^2N/(4ik^4)$ by \eqref{eq:pivot}, using the derivative of the solved first equation in the second one. In particular all inversions involve units of $L_1$.

\paragraph{The surviving equations.}
Let $G=X_3-k^2S D^3R/(6a)$. Form
\[
 A=(4k^6N^3/a)e^4 G,\qquad B=\partial A/e .
\]
The following rules specify the coefficient calculation, including the first-order error at the last possible direction. Assign weights $1,1,1,2$ to $e,s,m,l$. In a Laurent monomial of $R,H,G$ give a jet of order $j\ge1$ cost $j-1$. The maximum total costs are $2,3,4$ respectively, by the recurrence of Lemma~\ref{lem:rows}. For a row with maximum $h$, replace each jet by $\partial^{j-1}U$ or $\partial^{j-1}V$ and supply $e^{h-\text{total cost}}$. This is just $e^h$ times the initial row. Consequently $F,J,A$ are homogeneous polynomials of weights $2,3,4$. The coefficients are rational in the base variables.

For a direct calculation, denote the replacement of a row $Q$ by $\mathcal T(Q;F,J)$, using the indicated drivers in \eqref{eq:fibred}. Then compute in order
\begin{align*}
 F&=-4k^4\mathcal T(R;0,0)/a,\\
 J&=-4ik^4\mathcal T(H;F,0)/(a^2N),\\
 A&=4k^6N^3\mathcal T(G;F,J)/a .
\end{align*}
All terms through $e^2$ are obtained by dropping every higher power of $e$ after each operation. The table gives the number of Laurent monomials after collection in the coordinates of \eqref{eq:fibred} and the constant parameters.
\begin{center}\small
\begin{tabular}{@{}lrrrrr@{}}
\toprule
 & $F$ & $J$ & $A$ & $\partial A$ & $\partial^2 A$\\\midrule
$e^0$&0&1&2&0&0\\
$e^1$&10&14&25&31&40\\
$e^2$&48&65&191&252&360\\\bottomrule
\end{tabular}
\end{center}
At order zero the results are
\[
 F_0=0,\quad J_0=-2ls/N,\quad A_0=-2N^2l(N^2l+s^2).
\]
In particular the coefficient of $l^2$ is the unit $-2N^4$, by homogeneity. All other coefficients as a polynomial in $l$ are integral. The quadratic argument in Lemma~\ref{lem:radbound} gives $l$ integral. Also $\partial_0 A_0=0$, so $B$ is polynomial. As $A$ and its derivatives vanish on the motion with any frozen $e\ne0$, we may use $B,\partial B,\ldots,\partial^5 B$ as zero rows. In this paragraph $\partial_0$ denotes the polynomial vector field at $e=0$.

\paragraph{The two directions.}
Reduce the equations. We may arrange $[l]=0$. In fact on the second factor of $A_0$, changing $i$ to $-i$ exchanges $z$ with $N/z$ and sends $m,l$ to $s/N-m,F/N-s^2/N^2-l$. This preserves integrality and the condition that $s,m$ are not both small. In the next calculation use $s,m$ for their residues. On $l=0$ the vector field $\partial_0$ keeps $m,s$ constant. The coefficient of $e$ in $\partial A$ from the above recurrence gives, when $ms\ne0$ and $t=mN/s$,
\begin{align*}
 \frac{4k^2 B|_{e=l=0}}{a m^2 s^2 N^2}
 &=z(t^2+2t-5)+64it-8(6Sk^2+7i)\\
 &\quad+\frac{(s/m)(t^3-6t^2-t+16)+4k^6/a^2}{z}.
\end{align*}
Here $\partial_0 t=m$ and $\partial_0 z=mz$. This expression and its first five derivatives must vanish, by the product rule applied before evaluation. With $d_t=m^{-1}\partial_0$, apply $d_t^j(1+d_t)$ for $j=2,3,4$. This removes the affine part and the constant multiple of $1/z$. The remaining columns for $z,(s/m)/z$ are
\[
 \begin{pmatrix}
 2t^2+14t+8&3t^2-24t+29\\
 2t^2+18t+22&-3t^2+30t-53\\
 2t^2+22t+40&3t^2-36t+83
 \end{pmatrix}.
\]
The minors using the first row equal $2f(t),2f'(t)$ with
$f=-6t^4+6t^3+299t^2-248t-531$. This quartic is squarefree, as is seen modulo five from $-(t-1)(t^3+t-1)$. Thus the columns are independent. If $s=0,m\ne0$, the unscaled value of $B$ is $am^4N^4(N/z+z)/(4k^2)$. At a zero its derivative has the last factor replaced by $m(z-N/z)\ne0$. Only $m=l=0,s\ne0$ remains in residue.

\paragraph{The first displacement.}
Return to the valuation ring. On $e=l=m=0$ the rows $A,B$ vanish for arbitrary $s$, and
\[
 A_l=-2N^2s^2,\qquad A_m=0,\qquad B_m=4aN^2s^3/(k^2z).
\]
The determinant is a unit. Subtracting the values at $l=m=0$ expresses the difference of these two rows as a matrix times $(l,m)^t$, whose reduction is the displayed Jacobian. Since the subtracted terms are multiples of $e$, both $l,m$ are multiples of $e$. Write $l=e l_1,m=e m_1$. The residues of $l_1,m_1$ are given by
\begin{align*}
 L&=3as/(8k^2z),\\
 M&=45Na/(128k^2z)+23Sa/32+25az/(128k^2)
       -51ia/(32k^2)+3i\lambda/16-11k^4/(32az).
\end{align*}
For example compute $L=-A_e/A_l$ and $M=-(B_e+B_l L)/B_m$ at $e=l=m=0$, using the first two powers of $e$ in $\partial A$. No convergence of a series is needed.

Finally $\partial B$ also vanishes at $e=l=m=0$. The coefficient after division by $e$ is obtained by applying
$\partial_e+L\partial_l+M\partial_m$ to $\partial B$ there. With the same recurrence it is
\begin{equation}\lab{eq:fibredefect}
 B_m(L-s\partial_NM)=\frac{3N^2a^2s^4}{32k^4z^2}\ne0 .
\end{equation}
One can see the difference in parentheses directly. Modulo $e^2$ the graph $l=eL,m=eM$ solves $A=B=0$. On it, the true derivative of $m$ is $eL$, while the derivative of the graph value is $es\partial_N M$ modulo $e^2$. The analogous difference for $l$ is zero because $\partial A=eB$, $A_l$ is a unit and $A_m$ vanishes at order zero. Applying the chain rule to $B$ gives \eqref{eq:fibredefect}. This graph argument is an identity in the polynomial calculation before evaluation. It makes no tangency assumption about the valuation. The contradiction excludes a transcendental acceleration and proves the lemma.
\end{proof}

\section{A common calculation for three pole tests}\lab{app:polar}
Here are the combinations and coefficient tests used in Section~\ref{sec:select}. They are included to make the choice of cancellations reproducible starting from the position map. We give the identities on free jets. The substitution of a physical motion is made only after differentiation.

\subsection{Choice of rows}\lab{app:rows}
Put $c=ab$, $W=aS$, $X=Dk/k$, $L=c+W^2$, $Z=L+DW$. The first goal is to clear the two upper curvature derivatives of $X_3$ by subtracting derivatives of lower equations. The two coefficients are determined by their linear terms. With the notation of Lemma~\ref{lem:rows} put
\begin{align*}
 H_* &= Y_3-k^2(D^2R-WDR)/6,\\
 V&=X_3-(S/a)DY_3-
 \left(\frac{4W^2 k^4-2a^2+3ck^4-ak^2\lambda}{2a^2k^2}
       +\frac{k^2(7DW-2WX)}{6a^2}\right) D^2R .
\end{align*}
The terms still depend on $D^4k,D^4 S$. For the second goal, suppress the largest powers of $k$ at a given derivative order. The following two multiples of $DR,R$ give one choice. Write $U=DW$ only in this calculation.
\begin{align*}
 b_1={}&2 k^2(XU+DU)+a\lambda X\\
       &+\frac{k^2}{6}\bigl(W(39c+36W^2+56U)+2X(6c+7W^2)\bigr),\\
 b_2={}& k^2(2U DX+2XDU+D^2U)\\
       &+\frac{k^2}{12}\bigl(75c^2+108cW^2+110cU+33W^4+206W^2U+69U^2\\
       &\hspace{45mm}{}+6W(16XL+24XU+13DU)+24L DX\bigr).
\end{align*}
Use the three rows
\begin{align}
 \mathcal P&=2a^3 R,\nonumber\\
 \mathcal H&=-4a^3H_*+\left(\frac{a\lambda+2P_2}{2}
                -\frac{k^2(11L+6U)}{3}\right)\mathcal P,\lab{eq:poleforms}\\
 \mathcal G&=4a^5 V+8a^3 XW H_*-2b_1 D\mathcal P-2b_2\mathcal P\nonumber\\
 &\quad-\tfrac12(-7a\lambda W+aP_1-2P_2W)D\mathcal P
   +X(aP_1-2P_2W+a\lambda W)\mathcal P\nonumber\\
 &\quad-(c-2W^2-4Z)\mathcal H.\nonumber
\end{align}
For example $-2b_1D\mathcal P$ cancels the corresponding $DR$ term with factor $4a^3$. The multiples in the last two lines remove a term at derivative weight five and several at weight four. Every change is triangular on vanishing equations, with nonzero diagonal. No inverse of a derivative or of $Z$ has been used.

\subsection{How to check the coefficients}\lab{app:weights}
Use Laurent polynomials in $k,a$ with polynomial dependence on the other symbols. Form the position polynomials only through degree three, taking $M_3=0$ and $I_3=f_3$. This is legitimate since the common coefficient disappears in $I/M$ and the volume is needed only through degree two. The recurrence can be evaluated using the following rules.
\begin{enumerate}
\item Multiply transverse polynomials by convolution and discard degrees above three. For the covector form $B=(I F_s+\mathcal JF)/M$, using the sum of the first four powers of $1-M$ for $1/M$. Extract the radial, longitudinal and volume errors successively. A correction of an error $E$ is $-E/j$ in the tangent direction, $E/(2k)$ in the normal direction or $-k\int_0^Y E(X,v)\dd v$ in the binormal direction, respectively.
\item Compute the curl as $B_X\cdot F_Y-B_Y\cdot F_X$. Add the pivot coefficient of the curl error divided by $akj(j-1)$ times $X^j\mathbf b$ and recompute the curl. Here $X$ is the disc coordinate for these two steps only.
\item For axial differentiation of Laurent monomials apply the ordinary product rule, sending $D^nk,D^n S$ to the next symbols and every profile parameter to zero. Collect like monomials after forming \eqref{eq:poleforms}.
\end{enumerate}
Counting each $D^n k$ as one power of $k$, write $i$ for the net $k$ exponent. Write $j$ for the derivative weight, counting $D^n k$ by $n$ and $D^n S$ by $\max(n-1,0)$. For the curvature pole $Z$ is a unit. In this chart re-express the rows by
\[
 Dk=kX,\quad DW=Z-L,\quad DZ=Z(Y-2X),\quad
 Y=D(k^2 Z)/(k^2 Z).
\]
Repeated differentiation now gives a polynomial in $X,Y$ and their derivatives with Laurent coefficients. Each $D^n X,D^n Y$ has weight $n+1$. These replacements can only lower the given bounds on $j$. The resulting table lists the greatest $j$ for each exponent $i$. An empty entry means there are no terms with that exponent.
\begin{center}\small
\begin{tabular}{@{}c*{11}{r}@{}}
\toprule
$i$&6&4&2&0&$-2$&$-4$&$-6$&$-8$&$-10$&$-12$&$-14$\\\midrule
$\mathcal P$&&2&2&4&2&2&0&0&&&\\
$\mathcal H$&1&2&4&3&4&2&2&0&0&&\\
$\mathcal G$&2&2&4&4&6&4&4&2&2&0&0\\\bottomrule
\end{tabular}
\end{center}
The term counts before the replacements are $107,316,1154$ and after them $74,223,782$. Only the displayed coefficients below and in the text need be retained. The table checks the discarded ones.

\paragraph{The fastest derivatives.}
Write $K_i=D^ik/k$. At derivative weights $4,5,6$ respectively, the parts of $\mathcal P/(16a^2)$, $D\mathcal P/(16a^2)$ and $3k^2\mathcal G/(32a^4)$ are
\begin{align}
 & X K_3+K_2^2-7X^2K_2+5X^4,\nonumber\\
 & X K_4+3K_2K_3-9X^2K_3-16X K_2^2+41X^3K_2-20X^5,\lab{eq:top9}\\
 & 3K_2K_4+3K_3^2+11X^2K_4-24X K_2K_3-24K_2^3\nonumber\\
 &\hspace{30mm}{}-75X^3K_3+40X^2K_2^2+292X^4K_2-250X^6 .\nonumber
\end{align}
The subscript on $K_i$ here denotes an arclength derivative and is local to this display and the following weight test. Before replacing the jets, give $D^nk,D^n S$ the additional weights $\max(n-1,0),\max(n-2,0)$ respectively. Their sums on any monomial in these three rows are bounded by $2,3,4$ respectively. These bounds can be checked before any division by $Z$.

\paragraph{The largest powers of curvature.}
Use $[A]_i$ for the coefficient of $k^i$ after the replacements and $[A]_{i,j}$ for its part of weight $j$. Put $d=DX,f=D^2X,g=D^3 X,e=DY,h=D^2Y$. Then
\begin{align}
 [\mathcal P]_4/Z^2&=c+3Z-2W^2+2W(X+5Y)+4(e-2XY+2Y^2),\nonumber\\
 [\mathcal H]_6/Z^3&=-c+5Z-5W^2+13WY,\lab{eq:largest}\\
 [\mathcal G]_6/Z^4&=(-10c+8Z-17W^2)/2-W(22X-37Y)\nonumber\\
 &\qquad +4(4X^2-6XY+8Y^2-d).\nonumber
\end{align}
Four further entries are useful for comparing derivative and curvature growth.
\begin{align}
 [\mathcal P]_{0,4}/(16a^2)&=d^2-2X^2d+Xf,\nonumber\\
 [\mathcal H]_{4,2}/(2a^2 Z)&=8X^2+2XY-Y^2+4d-e,\lab{eq:mixed}\\
 [\mathcal H]_{2,4}/(8a^2 Z)&=-2X^2(Y^2+e)-X(Y^3+2Yd+3Ye+h)\nonumber\\
     &\qquad +(2X+Y)f-Y^2d+2d^2-de+g,\nonumber\\
 3[\mathcal G]_{2,4}/(8a^2 Z^2)&=30X^3Y-128X^2Y^2+12X^2d-85X^2 e\nonumber\\
 &\quad+59XY^3+62XYd+87XYe+48Xf+14Xh\nonumber\\
 &\quad+6Y^4-33Y^2d+15Y^2e-21Yf+3Yh+12d^2-18de+3e^2 .\nonumber
\end{align}

\paragraph{One order below a null leading pair.}
For a check at comparable speeds set $J=k^2Z$, $p=DJ$, $q=D^2J$, $r=D^3J$. In this paragraph the weight is $i+2j$ before the replacement by $Y$. The terms of weights $8,6$ of $\mathcal P$ and weights $10,8$ of $\mathcal H$ are respectively
\begin{align}
 P_8 &=4(p^2-2pJX+qJ)+16a^2(d^2-2dX^2+fX),\nonumber\\
 P_6 &=4k^2 a^2d+W(10pJ+2J^2X+72a^2dX-16a^2 f+8a^2X^3),\lab{eq:nullparts}\\
 H_{10}&=8a^2(-2pdX+pf-qd-2qX^2-rX+2Jd^2+2JfX+Jg),\nonumber\\
 H_8 &=k^2a^2(4pX-2q+8Jd+16JX^2)\nonumber\\
     &\qquad+W(13pJ^2+16pa^2d+28pa^2X^2+52qa^2X+8ra^2
                   +24Ja^2dX-36Ja^2 f).\nonumber
\end{align}
Here the formulas are accurate through the stated weights. Differentiating $J$ can itself introduce terms of lower weight. Subtracting the displayed parts leaves weights strictly below $6$ and $8$, respectively. All these assertions are finite coefficient tests using the three rules above.

\section{The first two corrections of the planar equations}\lab{app:plane}
We derive the three planar equations and verify the two exclusions in Section~\ref{sec:cover}. The same differentiation rule supplies both tests. In this appendix $x,s,d,p,f,q,z,r,m,n$ are the five consecutive pairs in that section, before reduction. Define $x_0=x+2aTW$ and $s_0=s+a^2T^2$. In \eqref{eq:poleforms} and the table of Appendix~\ref{app:weights} substitute $k^2=1/T$, $Z=s_0$, $\mu=aTu$ and
\begin{align*}
 2aT(X,\mu DX,\mu^2D^2X,\mu^3D^3X)&=(x_0,d,f,z),\\
 \mu Y&=p/s_0+u x_0,\\
 \mu^2DY&=q/s_0-p^2/s_0^2+u d,\\
 \mu^3D^2Y&=r/s_0-3pq/s_0^2+2p^3/s_0^3+u f .
\end{align*}
The last three equalities follow by differentiating $Y=DZ/Z+2X$ before inserting powers of $\mu$. The denominators $s_0$ are units.

\paragraph{Error bounds.}
For a term with weights $(i,j)$ let $b$ be the number of factors from the $X$ derivative chain, including $X$ itself and counting powers. After scaling by $T^l\mu^h$ the exponents of $u,T$ outside the displayed substitutions are
\[
 n_u=h-j+b,\qquad n_T=l-i/2+n_u-b .
\]
For $(l,h)=(2,2),(2,3),(1,4)$ on the respective rows, both are nonnegative. Indeed the weights of the $Y$ chain and the derivative orders of the $X$ chain add to at most $h$. The second bound follows from $i+2j\le 2(l+h)$. Also $b\le n_u+2,n_u+1,n_u+2$, respectively, by the maximum $j$ in each row. At a finite position the product rule below preserves polynomiality in all normalized variables. The radial chart in Appendix~\ref{app:rad} will give a second use of this calculation.

\paragraph{Three coefficients.}
Write each scaled row as $F^{(0)}+uF^{(1)}(T)+u^2 F^{(2)}(T)+\cdots$. The higher terms are regular in $T$ at a finite position. Before the shifts by $2aTW,a^2T^2$, the additional constant terms in the first two rows are $-2aTW f-a^2T^2 q$ and $2aTW r-a^2T^2z$. Hence the shifts give precisely \eqref{eq:planeparts}. For the next coefficients the same substitutions give
\begin{align*}
 P^{(1)}(0)&=d(s^2-x^2)+3psx,\\
 H^{(1)}(0)&=-x(6dp-fs+4qx),\\
 6G^{(1)}(0)&=-15d^3+6dfx+3dp^2-6dqs-15fps+87pqx+20rsx+14x^2z,\\
 P^{(2)}(0)&=x^2s^2,\qquad H^{(2)}(0)=-x^2(6ds+5px),\\
 12G^{(2)}(0)&=-17d^2x^2-12d^2s^2+224dpxs-37fx^3+46fxs^2\\
 &\qquad+221p^2x^2+48p^2s^2+149qx^2s .
\end{align*}
For example in the last row it suffices to retain $n_u\le2,n_T=0$ for the displayed first and second coefficients. This rule requires only the entries with $i+2j=10$.

The product rule for $\nabla$ is specified on generators by
\begin{align*}
 \nabla x&=d-u\{x_0x+2a^2T^2(s_0-c-W^2)\},&
 \nabla s&=p+2a^2T^2ux_0,\\
 \nabla x_j&=x_{j+1}-ux_0x_j,& \nabla s_j&=s_{j+1}\quad(j\ge1),\\
 \nabla T&=-ux_0T,\qquad \nabla u=x_0u^2,&
 \nabla W&=auT(s_0-c-W^2).
\end{align*}
The term in $u^0$ differentiates each pair to the next. In particular the corresponding components of $\nabla P_*,\nabla^2P_*,\nabla H_*,\nabla G_*$ are
\[
 R\cdot J+3V\cdot A,\quad R\cdot M+4V\cdot J+3A\cdot A,\quad
 M\times R+2J\times V,\quad V\cdot M+3A\cdot J .
\]
In \eqref{eq:planarB} the $M$ terms cancel by
$N V\cdot M=L R\cdot M+C(M\times R)$. Expanding the remaining planar determinants by $(a\times b)(c\times d)=(a\cdot c)(b\cdot d)-(a\cdot d)(b\cdot c)$ gives zero for arbitrary pairs.

\paragraph{The rotating correction.}
For the rotating values we have $L=H=R\cdot J+V\cdot A=0$, $C=-pN/x$ and $B=p^2N/x^2$. Only three coefficients of $u$ at $T=0$ remain. Applying the preceding product rule yields
\begin{align*}
 [u]\nabla G_*&=-p^4(29x^2-63s^2)/(2x^3),\\
 [u]\nabla H_*&=9p^3(x^2-2s^2)/x^2,\\
 [u]\nabla P_*&=p^2(6x^2-13s^2)/x .
\end{align*}
Multiplication by $N,-C,B$ respectively and addition gives $p^4N^2/(2x^3)$.

\paragraph{The correction at a null velocity.}
First set $d=ip$, $A=J=M=0$, with $i^2=-1$, leaving $T$ arbitrary. The $u$ coefficients are
\[
 [u]\nabla G_*=0,\quad [u]\nabla^2P_*=12ip^3,\quad
 [u]\nabla H_*=6p^3,\quad [u]G_*=3ip^3 .
\]
To verify the absence of $T$ in these four values, the terms of $P^{(1)}(T)-P^{(1)}(0)$ at the indicated velocity are affine in $x,s$. The difference for $H^{(1)}$ is $-4iaTWp^2$ and the one for $G^{(1)}$ is zero. The two extra differentiations of $P^{(1)}$ therefore remove its difference. In $\nabla^2P^{(0)}$ the correction of the velocity square contributes $2ip^3$, independently of $T$. Thus the coefficient of $u$ in $\mathcal B$ is $-12iLp^3-6Cp^3+18iLp^3=0$, since $C=iL$.

For the linearization replace $d$ by $ip+v$ and retain ordinary degree one in $v,f,q,z,r,m,n,u$. Coefficients of deviations may now be evaluated at $T=0$. For the six equations in the order of case 5 this gives
\begin{align*}
 0&=2ip v+xf+sq+up(-ix^2+3xs+is^2),\\
 0&=3ipf+3pq+sr+xz+up^2(7x+5is),\\
 0&=pf-ipq-xr+sz-6iup^2x,\\
 0&=ms-nx-2ipr+2pz+6up^3,\\
 0&=ipz+pr+3iup^3,\qquad 0=ipm+pn .
\end{align*}
Their determinant in the indicated six columns is $8p^4(x-is)^2$. Substituting the solution from the text gives zero in each equation. To verify the last relation, apply the product rule above to the three polynomials $F^{(0)}+uF^{(1)}(0)+u^2 F^{(2)}(0)$. Keep in \eqref{eq:planarB} the coefficient of $u$ to first order in the seven other deviations and the coefficient of $u^2$ at zero deviation. After substitution their contribution to $\mathcal B/u$ is
\[
 ip^2(x-is)^2\bigl(16q+up(27x+26is)\bigr).
\]
Here setting $T=0$ commutes with $\nabla$ since $\nabla T$ is a multiple of $T$. The earlier identity for arbitrary $T$ ensures there is no discarded term independent of the deviations. All factors outside the parentheses are units. This proves the last linear relation.

\section{Reproducing the radial calculation}\lab{app:rad}

We give the coefficient extraction, the two short eliminations at the origin of the chart, and the first variation at the moving centre. These are finite polynomial calculations. In particular the two resultants below involve neither series convergence nor extrapolation from sample values.

\paragraph{A second grading on the same three rows.}
Use \eqref{eq:poleforms} with $Dk=kX,\ DW=Z-c-W^2$. This time keep ordinary derivatives of $Z$ as free variables. In a term, let $i$ be the net exponent of $k$, let $b_X,b_Z$ count the factors of $D^j X,D^jZ$ (including $j=0$), and let $v$ be the sum of all the derivative orders $j$ on these factors. Write the multipliers from Section~\ref{case:3} as $A\beta^2 T^l\sigma^h$. The substitution is particularly simple. Replace each jet by its indexed coordinate, remove the power of $k$, and multiply the coefficient by
\begin{equation}\lab{eq:radcost}
 A(2a)^{-b_X}a^{h-v}E^{h-v}
 \beta^{2+h-v-b_X-b_Z}T^{l+h-v-b_X-i/2}.
\end{equation}
This follows on inserting $\sigma=a\beta TE$. For reproducibility, here is a table of the bounds obtained by multiplying the position coefficients as in Appendix~\ref{app:weights} and collecting Laurent terms.
\begin{center}\small
\begin{tabular}{@{}lccrrrrr@{}}
\toprule
Row & $(l,h)$ & $A$ &Terms & $\max v$ & $\max(v+b_X+b_Z)$ & $\max j$ & Pairs of powers\\\midrule
$P$ & $(2,2)$ & $1/4$ &75&2&4&2&18\\
$H$ & $(2,3)$ & $1/(4a)$&220&3&5&3&25\\
$G$ & $(1,4)$ & $1/(8a^2)$&762&4&6&3&36\\\bottomrule
\end{tabular}
\end{center}
In the last column group the terms by the two powers of $\beta,T$ in \eqref{eq:radcost}. To check the table by hand or with polynomial arithmetic, start with $X_0=X,Z_0=Z$ and repeatedly apply
\[
 kX_0\partial_k+(Z_0-c-W^2)\partial_W+
 \sum_{i=0}^5(X_{i+1}\partial_{X_i}+Z_{i+1}\partial_{Z_i})
\]
to $k$ and $W/a$ to substitute the corresponding jets of $k,S$. In each resulting monomial the $k$ exponent is even and $v+b_X+i/2\le l+h$. Equality here holds precisely for $v+b_X+b_Z=2+h$. Thus both powers of $\beta,T$ are positive unless both vanish. Retain their pairs $(0,0)$ and $(1,1)$. All other terms lie in $\beta T(\beta,T)$, which is preserved by \eqref{eq:radder}. The weight bound and the largest index in the table hold before this truncation.

\paragraph{The terms of bidegree zero.}
Denote the three principal polynomials by $P^0,H^0,G^0$. The terms of orders $0,1,2$ in $E$ are precisely the ones in Appendix~\ref{app:plane} at $T=0$ with $u=E$. The only additional terms are
\begin{align*}
 [E^3]H^0&=-2sx^4,\\
 12[E^3]G^0&=-3ds^4+151ds^2x^2+42dx^4+78ps^3x+209psx^3,\\
 12[E^4]G^0&=36s^4x^2+29s^2x^4-6x^6 .
\end{align*}
In the last two lines $p$ is the vertical velocity, free at this stage. The principal rows have no $W$ dependence. In the sequel write $P_i,H_i,G_i$ for their $i$th derivatives by \eqref{eq:radder} with $\beta=T=0$. In particular
\[
 P_0=xf+sq+d^2+p^2+E(d(s^2-x^2)+3psx)+E^2s^2x^2 .
\]
After differentiation set $x=1,s=0$ and specialize $E$. Use the following common substitution table from left to right.
\begin{center}
\begin{tabular}{@{}lrrrrrrrrr@{}}
\toprule
Equation & $P_0$&$P_1$&$H_0$&$P_2$&$H_1$&$P_3$&$H_2$&$P_4$&$H_3$\\
Variable & $f$&$z$&$r$&$m$&$n$&$l$&$h$&$j_6$&$k_6$\\
Pivot &1&1&$-1$&1&$-1$&1&$-1$&1&$-1$\\\bottomrule
\end{tabular}
\end{center}
In each column replace the indicated variable everywhere by the negative of the pivot times the equation evaluated with that variable zero. This specifies a recursion in the three indeterminates $d,p,q$. For instance
\[
 f=Ed-d^2-p^2,\qquad
 r=-d^2p-dq-p^3-5Edp-4Eq-5E^2p .
\]

\paragraph{Why the divided identity is valid at $E=0$.}
Use the shifted position of Section~\ref{case:3}. With the derivative factor of Appendix~\ref{app:plane} chosen as $\sigma$, all planar pairs are multiplied by $\beta$ in the new coordinates and $u=\beta E$. Each of the three rows gains $\beta^2$. Their combination \eqref{eq:planarB} therefore gains $\beta^4$. The weights used to define $\nabla$ exactly cancel derivatives of the scale, so the frozen rule agrees with that calculation. In these coordinates $\widehat{\mathcal B}$ is polynomial and is zero at $E=0$ for arbitrary pairs, hence division by $E$ is polynomial. At $d=ip$ and all pairs of index at least two zero, the constant term of $F$ vanishes for every $\beta,T$ by the arbitrary-$T$ calculation of Appendix~\ref{app:plane}. This identity holds also at $\beta=0$ by polynomiality. The locus at $E=0$ is preserved by \eqref{eq:radder}, with the next pair taken zero at each step. Thus $\partial F$ also vanishes there. The same reasoning applies to the three undivided rows and their derivatives. This proves that no constant term involving just a small length scale survives the linearization.

To obtain the three leading conditions of Section~\ref{case:3}, form
\begin{align*}
 Q={}&(x^2+s^2)G_1-(xd+sp)P_2-(sd-xp)H_1\\
 &{}-3(xz+sr+df+pq)P_0-3(sf-xq)H_0\\
 &{}+6(xd+sp)G_0+(d^2+p^2)P_1 .
\end{align*}
Apply the substitution table at $E=0$ to $G_0,2Q/E,-2\partial(Q/E)$. For the first variation take $p=1$, $d=i+v$. The two extra equations $P_3,H_2$ at first order are $l+5im+5n=0$, $-h+3m-3in=0$. After $l=h=m=n=0$, the linear term of $\partial(Q/E)$ is
\[
 -36v-5if-23q-100z+\frac{403}3ir-\frac{1370}3E .
\]
This gives $3E$ on the six-row solution in the text. The formula for $Q/E$ itself is the final calculation of Appendix~\ref{app:plane} at $x=p=1,s=0$.

\paragraph{A univariate test at $E=1$.}
Apply the same substitution table to $G_0,G_1,G_2,G_3$ at $E=1$, obtaining $g_0,g_1,g_2,g_3$. Every monomial has even total degree in $p,q$. Put $U=p^2,V=pq,R=q^2$, using $V$ only for a pair of odd exponents. The first equation is monic linear in $R$. It gives
\begin{align*}
 R={}&-4Ud^2+13Ud/2-5U/2+4Vd-7V/2\\
     &{}-4d^4+d^3/2-11d/4+1/2 .
\end{align*}
Insert this polynomial in $g_1,g_2,g_3,UR-V^2$ and denote the results by $L_1,L_2,L_3,L_4$. The first three have degree one in $V$ and the fourth has degree two. Put $R_{ij}=\operatorname{Res}_V(L_i,L_j)$. The following short arithmetic test specifies all remaining operations.
\begin{align*}
 \deg_U(R_{12},R_{14},R_{23})&=(3,4,4),\\
 A(d)&=\operatorname{Res}_U(R_{12},R_{14}),&
 B(d)&=\operatorname{Res}_U(R_{12},R_{23}),\\
 \deg A=\deg B&=23,&\gcd(A,B)&=d,\\
 \gcd(R_{12}(0,U),R_{14}(0,U))&=U-1/2,&
 L_1(0,1/2,V)&=-23(V+3/2)/4 .
\end{align*}
For example, form $R_{ij}$ by evaluating $L_j$ at the negative constant term of $L_i$ divided by its linear coefficient, homogenizing to degree $\deg_V L_j$ before evaluation. The next two resultants are determinants of order seven. Use ordinary Euclidean division over $\mathbb Q$, normalizing each nonzero remainder to be monic. For $A,B$ the degrees after the first division decrease from 22 to 1 without a gap. Only the necessary implication for resultants is used, so vanishing leading coefficients are harmless. This proves \eqref{eq:radpoint}.

\paragraph{The first variation along the entire family.}
Extend $\mathcal D$ in \eqref{eq:radcenter} by $\mathcal D E=E\xi$. Send $x_i,s_i$ to $E^{-1}$ times the two polynomials of \eqref{eq:radcenter} before evaluation. This substitution intertwines $\partial$ with $\mathcal D$. Each principal row scales by $E^{-2}$. Substitution in the three principal polynomials above gives $0,0,E^{-2}C Q_0$ with
\[
 C=\nu^2-(\xi^2+\upsilon^2)/2,\qquad
 Q_0=(\xi^2+\upsilon^2)(2\xi^2+\nu\upsilon-\upsilon^2)/2 .
\]
Since $\mathcal D C=0$, the quotients in the last four rows at $\xi=1,\upsilon=0,\nu=n_*$ are the successive values of $(\mathcal D-2\xi)^iQ_0$, namely $1,-7/4,5/4,89/8$. In particular division by $C$ is a polynomial identity valid before taking residues.

For the last column take the terms with bidegree $(1,1)$ in \eqref{eq:radcost}, removing the common factor $\beta T$. If such a coefficient is $J$, pass to $(\partial-Ex)J$ for its next derivative, evaluated at $\beta=T=0$ since $\partial(\beta T)=-Ex\beta T$. On the family $J$ scales as $E^{-1}$, so the same recursion $\mathcal D-2\xi$ applies. The following are the resulting three lists. Set $A=aw$ and $B=a\lambda n_*$ in this display only.
\begin{align*}
 P:\ & A(5/4,-13/2,243/8,-1001/8,6435/16),\\
 H:\ & n_* A(-15/4,61/4,-527/8,2281/8),\\
 G:\ & A(-145/48,1631/48,-19763/96,93737/96)\\
 &\quad{}-B(1,-7/4,5/4,89/8).
\end{align*}
For example the first coefficient before evaluation, at $E=1$ modulo $C$, is
$A\xi(5\xi^2-32\nu\upsilon+29\upsilon^2)/4$. These lists explain the two changes in the last coordinates in the text.

Here is a direct way to finish the matrix calculation with four columns throughout. At $E=x=1,s=0$ take the solution of the substitution table for $d=0,p=n_*,q=-3n_*$. Keep $p$ fixed. Vary $d,q$ by $d_1,n_*q_1$, respectively. Add to each linearized row its quotient times $C_1$ and its listed coefficient of $A$ times $E_1$. Apply the same nine pivots to the linearized rows. For instance $\Delta f=d_1-5E_1/4$ and $\Delta z=3\Delta f-d_1/2-3q_1/2+13E_1/2$. Using $n_*^2=1/2$, the four $G$ rows multiplied by eight give \eqref{eq:radmatrix}.

\section{Four equations and two small determinants}\lab{sec:cert}
This appendix gives a second elimination for the last step of Section~\ref{sec:labels}. Fix either label and use the same scalars $H,Y,J$. Appendix~\ref{app:slow} shows how the rows below and the direct coefficient calculation lead to the same reduced equations. The four input rows $A,B,C,D\in\Z[H,Y,J]$ are given by the supplementary coefficient tables \texttt{rows0.csv} and \texttt{rows1.csv}. Each line specifies the row, the exponents of $H,Y,J$ and the signed coefficient. Their sizes suggest where to start.
\begin{center}\small
\begin{tabular}{@{}lrrrr@{}}
\toprule
&$A$&$B$&$C$&$D$\\\midrule
Total degree&2&3&5&8\\
Degree in $H$&1&1&3&4\\
Terms&8&11&49&140\\\bottomrule
\end{tabular}
\end{center}
Two rows are linear in the same unknown. Eliminating it leaves a quartic with a \emph{constant} leading coefficient. Consequently all the remaining arithmetic can be done in a space of rank four. We first record the precaution needed to do this arithmetic in a small finite field.

\begin{lemma}[One preserved degree suffices]\lab{lem:lift}
Let $P,Q\in\Z[1/c][J]$, with $c$ prime to a prime number $p$. Suppose $\overline{P}$ is nonzero of the same degree as $P$ and $\overline{P},\overline{Q}$ are relatively prime modulo $p$. Then $P,Q$ have no common zero in any field of characteristic zero.
\end{lemma}
\begin{proof}
Clear denominators by powers of $c$. A common zero implies a nonconstant common factor over $\mathbb Q$ by the Euclidean algorithm. Its primitive integral associate divides both cleared polynomials over $\Z$ by Gauss's lemma. The leading coefficient of the first product survives reduction, hence so does that of the common factor. Its reduction is a nonconstant common divisor, a contradiction.
\end{proof}
For example the factor $23J+1$ disappears modulo $23$. Without a degree check, even two equal polynomials could pass the proposed coprimality test.

\begin{proposition}\lab{prop:cert}
For either label the four rows have no common zero in any field of characteristic zero.
\end{proposition}
\begin{proof}
For $L=\ell H+L_0$ and $G=\sum_{i=0}^nG_iH^i$ put
\begin{equation}\lab{eq:homogeneous}
 [G:L]=\sum_{i=0}^n G_i(-L_0)^i\ell^{n-i}.
\end{equation}
At a zero of $L$ this is $\ell^nG$, even when $\ell=0$. Thus a common zero annihilates
\[
 F=[B:A],\qquad Q=[C:A],\qquad T=[D:B].
\]
Using two different linear rows avoids forcing all three expressions to vanish whenever both coefficients of $A$ vanish. Write $A=aH+A_0$, $B=bH+B_0$. Then $F=aB_0-bA_0$. The total degrees in $(Y,J)$ of $F,Q,T$ are $4,8,15$. The coefficient $c$ of $Y^4$ in $F$ is a nonzero integer.

\smallskip\noindent\emph{Eliminate $Y$.}
For $G=Q,T$ form the matrix $M_G$ with column $j$ equal to the coefficients of the remainder of $Y^jG$ modulo $F$ in the basis $1,Y,Y^2,Y^3$, $0\le j\le3$. The entries lie in $\Z[1/c][J]$. At a common zero, $(1,Y,Y^2,Y^3)M_G=0$. The vector has first coordinate one, so $N_Q=\det M_Q$ and $N_T=\det M_T$ would have the common root $J$. No simplicity of a quartic root is needed.

\smallskip\noindent\emph{Bound one degree before reducing.}
Denote the part of total degree $r$ by a superscript $(r)$. The top parts of the input give the following identities for both labels.
\begin{equation}\lab{eq:quartic}
 F^{(4)}=a^{(1)}B_0^{(3)},\qquad
 B_0^{(3)}=YG_2,\qquad
 G_2\mid C_i^{(5-i)}\quad(0\le i\le2),\qquad \deg C_3=1 .
\end{equation}
Here $C_i$ is the coefficient of $H^i$. For the three divisibility tests set $J=1$ and divide by the quadratic $G_2(Y,1)$ over $\mathbb Q$. Its leading coefficient is nonzero, so homogenization recovers the original tests. Since $\deg A_0=2$, every term in $Q^{(8)}$ contains $a^{(1)}G_2$. Thus $F^{(4)}$ divides $Y Q^{(8)}$.

Reduction by $F$ cannot raise total degree since its leading coefficient in $Y$ is constant. In columns $j=1,2,3$ one can first subtract a multiple of $F$ cancelling the entire top part of $Y^jQ$. The entry in row $i$, column $j$ therefore has $J$-degree at most $8+j-i-\mathbf 1_{j>0}$. In each determinant term the row and column indices have equal sums. It follows that $\deg N_Q\le 4\cdot8-3=29$.

\smallskip\noindent\emph{Reduce modulo $23$.}
The following table gives the computation over $\mathbb F_{23}$. The final column uses consecutive Euclidean remainders starting with $N_Q,N_T$, without making the remainders monic.
\begin{center}\small
\begin{tabular}{@{}crccrrr@{}}
\toprule
Label&$c$&$\deg N_Q$&$\deg N_T$&$\operatorname{lc} N_Q$&$\operatorname{lc} N_T$&Last nonzero remainder\\\midrule
0&12&29&46&9&18&7\\
1&13&29&46&21&7&14\\\bottomrule
\end{tabular}
\end{center}
For reproducibility start each matrix with $G\bmod F$, then multiply each column polynomial by $Y$ and replace $Y^4$ by $Y^4-c^{-1}F$ to get the next. Sum the 24 signed products for each determinant. In descending order from $29$ to zero the remainders encounter every degree except $11$ for label zero, and every degree for label one. Both computations preserve the first degree and end at a unit. Lemma~\ref{lem:lift} excludes a common root.
\end{proof}

\subsection{An independent integer identity}
A check over $\Z$ is also available for each label $i$. Write $A_{ij}$ for the four input rows in order. The larger tables \texttt{label0.csv} and \texttt{label1.csv} supply polynomial multipliers with degrees $11,10,8,5$ satisfying
\begin{equation}\lab{eq:integer}
 \sum_{j=1}^4 M_{ij} A_{ij}=n_i,\qquad n_i\in\Z_{>0}.
\end{equation}
One constructs these by solving for the coefficients of the multipliers over $\mathbb Q$ with right side one, then clearing denominators. Each column of the linear system is a monomial translate of one input row. To verify, multiply the sparse tables and collect equal exponent triples. Only the constant survives. Its decimal length is $904$ or $2572$ according to the label.

A second verification evaluates the difference from the indicated constant at all $560$ nonnegative integer triples of sum at most $13$. All values vanish. The degree bound is $13$ and the products $\binom{H}{a}\binom{Y}{b}\binom{J}{d}$ with $a+b+d\le13$ form a basis by their leading terms. Evaluation in order of increasing total degree is triangular with diagonal one. Thus these checks prove the identity exactly. Either method of excluding a common zero requires the same geometric derivation of the four input rows.

\section{The exceptional one-dimensional oscillator}\lab{app:pinney}

We supply the calculation for Proposition~\ref{red:pinney}. The axis data now obey the Pinney equation \eqref{eq:pinney}. We use arclength-independent profile coefficients and both components of the conic relation at every transverse order. A single scalar test at a single arclength would give substantially fewer equations.

\subsection{A recurrence with no square roots}

In this appendix write $u,v,L,t$ for $u_0,v_0,M_*,t_0$. The volume density is still denoted by $M$. In the basis $(\mathbf t,E_1,E_2)$ of the tangent and the two disc columns, the Gram matrix on the normal plane and its determinant are
\[
 \begin{pmatrix}(L-u)/c^2&-v/c\\-v/c&u\end{pmatrix},\qquad
 (Lu-u^2-v^2)/c^2=1 .
\]
Indeed $S=-v/(cu)$ and $E_1=\mathbf n/k-v\mathbf b/(ck)$, $E_2=k\mathbf b$. Write the displacement $F-\gamma$ in this basis as $(T,U,V)$, starting with $(0,X,Y)$ in degree one. Differentiating these columns by the Frenet equations gives
\begin{equation}\lab{eq:pinframe}
 F_s=\begin{pmatrix}
 1+DT-U\\
 DU-cV+uT+t(vU/c-uV)\\
 DV+U/c+vT/c+t((L-u)U/c^2-vV/c)
 \end{pmatrix}.
\end{equation}
For example $\mathbf t'=uE_1+(v/c)E_2$. In these expressions use
\[
 D=2v\partial_u+(L-2u)\partial_v,\quad
 v^2=Lu-u^2-c^2,\quad \mathcal J=cY\partial_X-(X/c)\partial_Y .
\]
All coefficients therefore lie in the Laurent ring in $u,c,L$ extended by $t$, the profiles and $v$, of degree at most one in $v$ after reduction. All three Laurent variables are positive. These operations are legitimate on actual functions since $D$ annihilates the conic relation.

Let $c_1=C'(0)$, $c_2=C''(0)/2$ and $\Pi=P_0X^2+P_1XY+P_2Y^2$. Put
\[
 n=P''(0)+c_1^2+2c_2,\qquad
 n_3=2c_1c_2+\tfrac12\big(P'''(0)+C'''(0)\big).
\]
The profiles $M_j$ and $f_j=I_j-M_j$ have constant coefficients in the disc, and $I_2=M_2+\Pi+c_1\Psi$. Retain $M$ through degree four and $I$ through degree five, taking $M_5=0,I_5=f_5$ since the common part cancels. Expand $-MP'(\Psi)-IC'(\Psi)$ with $c_1=-(K_0+2t)/2$ and $\Psi=-(X^2/c+cY^2)/2$. Its components $H_j$ are
\begin{align}
 H_0&=2t,\qquad H_1=K_0X,\nonumber\\
 H_2&=2tM_2-c_1\Pi-n\Psi,\nonumber\\
 H_3&=2tM_3-c_1f_3+(n-c_1^2-4c_2)X\Psi,\lab{eq:pinsource}\\
 H_4&=2tM_4-c_1f_4-(n-c_1^2)M_2\Psi-2c_2\Pi\Psi-n_3\Psi^2.\nonumber
\end{align}
The subscript zero in this display denotes only the constant part. In particular the coefficient $n_3$ has not been fixed by a choice of pressure.

Here are detailed instructions for the four successive orders $j=2,3,4,5$. Compute $B$ by triangular division from $MB=IF_s+\mathcal J F$ using $M_0=1$. The metric in every dot product is the Gram matrix above with a unit tangent block. Recompute affected entries after each update.
\begin{enumerate}
 \item From $[B\cdot(XF_X+YF_Y)]_j$ subtract the prescribed value, zero for $j=2$ and $Y\int_0^X H_{j-2}(\xi,Y)\dd\xi$ otherwise. Add the negative of this discrepancy divided by $j$ to $T$.
 \item Add $[B\cdot F_s-1-c_1\Psi-c_2\Psi^2]_j/2$ to $U$. Integrate $[M-\det(F_s,F_X,F_Y)]_{j-1}$ in $Y$ from zero and add it to $V$.
 \item Form $Q=[B_X\cdot F_Y-B_Y\cdot F_X]_{j-1}-H_{j-1}$. Add
 $-X^j[X^{j-2}Y]Q/(c u j(j-1))$ to $V$. Recompute $Q$ with this position.
\end{enumerate}
The pivot in the last step follows from Lemma~\ref{lem:rows}, since $E_2=k\mathbf b$ and $a=-c$. The normal change of longitudinal covector is $-2\,\Delta U$ and the remaining volume change is $\partial_Y\Delta V$, which explains the other two signs. These prescriptions extend the recurrence polynomially away from the vanishing set of any earlier rows. On a physical solution the earlier rows vanish and each update gives its true jet.

\subsection{Separation and elimination of the profiles}\lab{app:pinrows}

Denote by $Q_j(i,b,r)$ the coefficient of $u^i v^b X^{j-1-r}Y^r$ in the final discrepancy at order $j$. All such entries vanish by \eqref{eq:opposites}. The use of the same profiles at the two marks is essential.

At $j=2$ the three entries, for $(i,b,r)=(0,1,0),(1,0,0),(0,0,0)$, are
\begin{align*}
 &-3P_1/c^2,\qquad 3P_2/c^3-3(P_0-2)/c,\\
 &-K_0+2L(P_0-1)/c+Lt/c^2-LP_2/c^3+6t+2t^2/c .
\end{align*}
Solving in the displayed order gives the first three relations in Proposition~\ref{red:pinney}. Write
\[
 M_2=a_0X^2+a_1XY+a_2Y^2,\qquad
 f_3=b_0X^3+b_1X^2Y+b_2XY^2+b_3Y^3 .
\]
At $j=3$ two of the eight separated entries are
\begin{align*}
 Q_3(-1,0,0)&=4c(P_0-1/2+t/c+Lt^2/(2c^2)),\\
 Q_3(0,1,2)&=3\big(b_3-c^2(b_1-3a_1)\big)/c^2 .
\end{align*}
Set these to zero. The rows with indices
$(0,0,2),(1,0,2),(0,0,0),(1,0,0)$ are affine in $(b_0,b_2,a_0,n)$ with coefficient matrix
\[
 \begin{pmatrix}
 0&-2L/c&0&-c/2\\
 -3c&3/c&8c&0\\
 3L/c&-L/c^3&-8L/c&-1/(2c)\\
 -3/c&3/c^3&12/c&0
 \end{pmatrix}.
\]
Its determinant is $-24L/c^2$. Use Cramer's rule with the negatives of the constant terms as right side. This determines the four entries as Laurent polynomials and kills both remaining rows. Thus $a_1,a_2,b_1$ and the higher profiles are still free at this stage.

For $j=4$ write $P_{ibr}=Q_4(i,b,r)$, with commas for a negative index. There are eleven separated entries. Two are the multiples of \eqref{eq:pinF} specified in Proposition~\ref{red:pinney}, in order $Q_4(-2,0,0),Q_4(-1,0,0)$. Write $\mathbf P=(P_{002},P_{000},P_{013},P_{100})^t$. The first two scalar polynomials we retain are
\begin{align*}
 F&=F_*,\\
 G&=2L^2c^5\big(P_{102}-(3/L,-3c^2/L,-6/c,0)\mathbf P\big).
\end{align*}
To understand the contraction, write the coefficients of $f_4$ as $f_{ij}$ on $X^iY^j$. In the four columns $(c_2,f_{04},f_{22},f_{40})$ the coefficient matrix of $\mathbf P$ is
\begin{equation}\lab{eq:pinmat}
 D_4=\begin{pmatrix}
 (L-4c^2)/(2c)&6L/c^3&-4L/c&0\\
 -(L+4c^2)/(2c^3)&0&-L/c^3&4L/c\\
 1/3&4/c^2&-8/3&0\\
 -1/c^3&0&3/c^3&-2/c
 \end{pmatrix}.
\end{equation}
Its determinant is $-80L/c^5$. The displayed row multiplier is the row of those four coefficients of $P_{102}$ times $D_4^{-1}$. The other profile coefficients cancel at the same time.

For $j=5$ write $Q_{ibr}=Q_5(i,b,r)$. Of the 33 separated entries we need only five. Form
\begin{align*}
 U&=Q_5(-2,0,0),\\
 V&=Q_{004}/L-c^2Q_{002}/(2L)+cQ_{013}/4+Q_{104}.
\end{align*}
The four-term combination kills the new profiles, including $n_3$, and the quadratic dependence on lower profiles. To reproduce the last eliminations, let $\rho(Z)$ extract the coefficients in the four columns of \eqref{eq:pinmat}. Set
\[
 C_*=30L^2c^7\big(U-\rho(U)D_4^{-1}\mathbf P\big),\qquad
 E_*=240L^3c^5\big(V-\rho(V)D_4^{-1}\mathbf P\big).
\]
For instance $\rho(U)D_4^{-1}=(2t^2/L,-2c^2t^2/L,-3t^2/c,0)$. To check the cancellation of all the other columns, reduce products by $v^2=Lu-u^2-c^2$ after each multiplication. Collect like monomials of the profile coefficients after these subtractions. For $F,G,C_*,E_*$ the counts with positive profile degree are all zero, and the counts of terms in $c,L,t$ are $12,22,51,64$, respectively. All divisions so far have used only nonzero constants and powers of $c,L,u$.

\subsection{One modular calculation for the four scalars}\lab{app:pinmod}

Use $h,x,y$ from Proposition~\ref{red:pinney}. We give a deterministic normalization to make the following sizes and residue checks reproducible. Replace a monomial $c^iL^jt^k$ by
\[
 4^m x^{n+m}y^k(1-h)^{-m},\qquad
 n=(i+k)/2,\quad m=j-k+n .
\]
Here $i+k$ is even in all four polynomials. In each polynomial divide by $x^{\min(n+m)}(1-h)^{\min(-m)}$, taking both minima over its terms. Clear rational denominators and take the primitive integral part with positive leading coefficient in lexicographic order $h,x,y$. Denote this last arithmetic operation by $\operatorname{prim}$. The four normalized inputs are as follows.
\begin{center}\small
\begin{tabular}{@{}lcccc@{}}
\toprule
Input & $F$ & $G$ & $C_*$ & $E_*$\\
Name & $A$ & $B$ & $C$ & $E$\\
Degrees in $(h,x,y)$ & $(3,2,4)$ & $(5,3,6)$ & $(7,3,8)$ & $(7,4,8)$\\
Terms &14&34&89&100\\\bottomrule
\end{tabular}
\end{center}
For example,
\[
 A=h(1-h)^2(3y^4+4y^3)+4h(1-h)y^2
    +16hx\big((1-h)y^2-1\big)-16x^2\big(4(1-h)y+3\big).
\]
First eliminate $y$ by the Sylvester determinant, obtaining
\begin{align*}
 R&=\operatorname{prim}\frac{\operatorname{Res}_y(A,B)}
                             {h^2(h-1)^{12}x^4},\\
 S&=\operatorname{prim}\frac{\operatorname{Res}_y(A,C)}
                             {h^2(h-1)^{20}x^6(h+3x)^2}.
\end{align*}
Both divisions are exact, with bidegrees $(13,11)$ in $h,x$ after division. The indicated factors are nonzero since $0<h<1$ and $x>0$. Set
\begin{equation}\lab{eq:pinuniv}
 P=\frac{\operatorname{Res}_x(R,S)}{h^{47}(h-1)^{13}(h-2)^2},
 \qquad J=\operatorname{Res}_y(A,E),\qquad Q=\operatorname{Res}_x(R,J).
\end{equation}
The numerator of $P$ has degree $220$. Polynomial division is exact in $\Z[h]$, leaving degree $158$. The additional removed factor $h-2$ cannot vanish. At any common solution we have $P(h)=Q(h)=0$, including when the original specialized polynomials drop in degree.

For a shorter last check use the ring $D=\mathbb F_{23}[h]/(\overline P)$. The leading and constant coefficients of $\overline P$ are $8$ and $6$. Form $J$ directly modulo 23. The $y$ degrees $4,8$ of $A,E$ survive this reduction. In $D[x]$ start with $J,R$, of degrees $20,11$. Make the divisor monic, divide, and repeat with that monic divisor and the remainder. Test each proposed inverse by the ordinary extended Euclidean algorithm in $\mathbb F_{23}[h]$ against $\overline P$. The following table gives the whole sequence of pivots, with representatives of degree below 158.
\begin{center}\small
\begin{tabular}{@{}l*{12}{r}@{}}
\toprule
Degree of divisor&11&10&9&8&7&6&5&4&3&2&1&0\\
Constant in $h$ of leading coefficient&0&15&21&7&0&14&16&8&4&16&22&12\\
Degree of gcd with $\overline P$&0&0&0&0&0&0&0&0&0&0&0&0\\\bottomrule
\end{tabular}
\end{center}
The middle row helps locate arithmetic errors. The last row certifies that every proposed divisor has a unit leading coefficient. Consequently the division works after reduction by every irreducible factor of $\overline P$, with final monic constant one. The $x$ degree of $J$ is at most $8\cdot2+4\cdot4=32$ by the determinant bound. Even if its degree drops in a further reduction, $R$ retains degree 11 by the first pivot. Thus the fixed Sylvester determinant for $Q$ reduces to a nonzero element in every such field. Equivalently, dropping leading terms of $J$ can only introduce a power of the nonzero leading coefficient of $R$ in that determinant. This proves the modular coprimality required by Proposition~\ref{red:pinney}.

\section{First variation when torsion and curvature have the same order}\lab{app:two}

We derive \eqref{eq:threeobs}--\eqref{eq:physicalforce} assuming \eqref{eq:equalhead}. The aim is to keep the one combination of the forcing that cannot be adjusted by higher profile data. We detail the extraction so that none of the long profile polynomials is a required input.

\paragraph{Keeping two powers.}
Put $\zeta=1/\tau$, $u=(\tau/k)^2$, $v=D\tau/\tau$. In the rows of Appendix~\ref{app:weights} substitute
\begin{align*}
 k^2&=1/(u\zeta^2),& Z&=au\zeta(-2+\lambda\zeta-au\zeta^3),\\
 Y&=v+\lambda v\zeta/2+O(\zeta^2),&
 DY&=Dv+\lambda(Dv-v^2)\zeta/2+O(\zeta^2).
\end{align*}
Indeed $k^2Z=-2a\tau+a\lambda-a^2/k^2$. Its logarithmic derivative gives the third formula, and differentiation gives the fourth, since $D\zeta=-v\zeta$ and $D$ preserves $(\zeta^2)$. All remaining jets in this chart are integral by Lemma~\ref{lem:log}. Form the rows
\[
 R_0=\zeta^2\mathcal P,\quad S_0=\zeta^3\mathcal H,\quad
 J_0=-u\zeta^2\mathcal G .
\]
For a term $k^iZ^j$ with multiplier $\zeta^m$, discard it if $i-j<m-1$. The other entries follow by the substitution
\[
 k^iZ^j\zeta^m\longmapsto
 u^{-i/2}(au)^j\zeta^{m+j-i}(-2+\lambda\zeta)^j
 \pmod{\zeta^2}.
\]
The extra multiplier $-u$ in $J_0$ is retained. It cancels a common reciprocal of $u$ in part of the leading row. Direct collection by the monomial rule of Appendix~\ref{app:weights} gives
\begin{center}\small
\begin{tabular}{@{}lrrrl@{}}
\toprule
Row & $m$ & $\max(i-j)$ & Terms retained & Derivatives needed\\\midrule
$R_0$ & 2&2&24& $DX,Dv$\\
$S_0$ & 3&3&58& $DX,Dv$\\
$J_0$ & 2&2&172& $DX,Dv$\\\bottomrule
\end{tabular}
\end{center}
The maximum in each row ensures integrality before truncation. In particular, terms discarded here cannot return on division by $\rho$, since $\zeta/\rho$ is integral.

\paragraph{Subtracting the centre.}
Set $u=-1$, $\zeta=0$, $X=v=2W/3$, $DX=Dv=-2(c+W^2)/3$. At this centre $R_0$ has coefficient column in powers $1,W,W^2$ equal to
\[
 \begin{pmatrix}
 -2a^2c&0&4c^2\\0&6ac&0\\4a^2&0&-2c
 \end{pmatrix}
 \begin{pmatrix}P_0-c\lambda/(2a)+4\\P_1\\P_2-a\lambda/2+2a^2/c\end{pmatrix}.
\]
Since $w$ is transcendental this column vanishes, and the matrix has determinant $-72a^3c^3\ne0$. Insert the resulting three profile values. The central term of $S_0$ vanishes. That of $J_0$ is a polynomial in $W$ of degree at most three which vanishes at $w$, hence vanishes identically. This proves cancellation at the actual $W$, to every order in its deviation from a residue representative.

\paragraph{The linear terms.}
Write $D_A=\mathscr D A,D_B=\mathscr D B$. To calculate the limit after division by $\rho$, insert the following expressions, retain the coefficient of the formal variable $\epsilon$, and evaluate the coefficients at $W=w$,
\[
 \begin{array}{lll}
 u=-1+\epsilon C,&\zeta=\epsilon L,\\
 X=2W/3+\epsilon A,&DX=-2(c+W^2)/3+\epsilon(D_A+4aL/3),\\
 v=2W/3+\epsilon B,&Dv=-2(c+W^2)/3+\epsilon(D_B+4aL/3).
 \end{array}
\]
The common correction follows from $DW=-c-W^2+Z$ and $[Z/\rho]=2aL$. Higher products vanish upon reduction. For clarity let $r,s,j$ denote the linear coefficients of
$-3R_0/(4a^2),3S_0/(4a^3),3J_0/(8a^4)$ respectively. Put $b_0^*=j+(13-(c-2w^2)\lambda/(2a))r-3s$. The coefficient table is
\begin{equation}\lab{eq:twovars}
\begin{array}{c|rrrrrl}
 &D_A&D_B&A&B&C&L\\\hline
 r&3&-12&19w&-46w&-5c+10w^2&3R\\
 s&12&-3&18w&-81w&-6c+22w^2&3S\\
 b_0^*&0&0&13w&-40w&-2c+21w^2&P
\end{array}
\end{equation}
Here $R=6a+\lambda(4w^2-3c)/9$. The entries $S,P$ have degree at most two in $w$. One way to verify the table is to take one column at a time, setting its formal variable to one and the rest to zero. For the last column use $u=-1$, $Z=2a\epsilon$ to first order, retaining the term $\lambda\zeta$ inside the parenthesis in the monomial rule. Before the row combination the coefficient of $L$ in $j$ can have degree four. The degree four term cancels in $b_0^*$.

The first two rows give \eqref{eq:threeobs} with $U=(R-4S)/15$ and $V=(4R-S)/15$, and the last is the observation. Thus $4V-U=R$. Neither the value of $S$ nor that of $P$ is needed.

\section{The observation for bounded torsion}\lab{app:bounded}

We prove Lemma~\ref{lem:bounded} from \eqref{eq:smallhead}. All computations use the position recurrence in Appendix~\ref{app:weights}. In particular the parameters in this appendix are constant around the axis. We keep $W,\tau,f$ as variables until the leading equations have been solved.

\subsection{Determining the profile and the leading torsion}
Use $m_i$ for the coefficient of $X^{2-i}Y^i$ in $M_2$ on the disc and $p_i$ for the coefficient of $X^{3-i}Y^i$ in $I_3-M_3$. Put $n_2=P''(0)+C'(0)^2+C''(0)$. Below, $X$ again denotes $Dk/k$. To reproduce the calculation, use
\[
 Dk=kX,\quad D\xi=-2X\xi,\quad DW=Z-c-W^2,\quad
 Z=a\xi(\lambda-2\tau-a\xi),\quad D\tau=f .
\]
Treat further derivatives of $X,\tau$ as independent symbols. In \eqref{eq:poleforms}, replace $k^{2i}$ by $\xi^{-i}$. Each factor $D^j Z$ contributes at least one power of $\xi$, so a monomial with more than $i+1$ such factors can be discarded for all the calculations below. The lowest possible power after collection is $-1$. Here are the numbers of terms before inserting any profile relations.
\[
 \begin{array}{c|rrr}
    &\xi^{-1}&1&\xi\\\hline
 \mathcal P&11&37&20\\
 \mathcal H&50&81&58\\
 \mathcal G&62&231&286
 \end{array}
\]
All jets used in these coefficients are integral by Lemma~\ref{lem:log}. Evaluate the $\xi^{-1}$ terms at $X=w$, $DX=-c-w^2$. The coefficients of $1,w,w^2$ in the first row determine
\[
 P_0=c\lambda/(2a),\quad P_1=0,\quad P_2=a\lambda/2-2a^2/c.
\]
For instance the matrix is the negative of the matrix in Appendix~\ref{app:two}, with determinant $72a^3c^3$. Put $d=a(m_0-2)+cm_2/a$. The coefficients of $1,w^2,w^3$ in the last row determine
\[
 K_0=\lambda+2d/c,\quad p_1=3m_1+cp_3/a^2,\quad
 p_0=-c\lambda/(2a)+19/3+2m_0+c(p_2-4m_2)/a^2 .
\]
Here the columns for $K_0,p_0,p_1$ are given by the matrix
$12a^3\left(\begin{smallmatrix}c^2&ac&0\\-c&-3a&0\\0&0&1\end{smallmatrix}\right)$.
Both solutions can be checked by inserting them in the full leading coefficients. Collecting the middle row divided by $4a^3$ gives, for $\phi=[f]$,
\[
 D\phi=w\phi+\sigma(w^2+c),\qquad
 \sigma=\frac{4cp_2-ac\lambda-16cm_2-ad+28a^2}{2ac}.
\]

\paragraph{An algebraic primitive test.}
Take $s^2=w^2+c$. Since $Dw=-s^2$, the last equation gives
\[
 \frac{d}{dw}(s\phi)=-\sigma s .
\]
The residue field is finite over $\C(w)$. If $\sigma\ne0$, an algebraic primitive of $s$ would therefore exist. Taking the trace divided by the extension degree down to $\C(w,s)$ gives a primitive in that field, since the extended derivation commutes with conjugation by separability. At the point at infinity with $s/w\to1$, we have $s=w+c/(2w)+O(w^{-3})$. The derivative of a Laurent series in $1/w$ cannot have a $w^{-1}$ term. This proves $\sigma=0$, and so $s\phi$ is a constant. Constants in an algebraic extension of $\C(w)$ are in $\C$, by differentiating the monic minimal polynomial of a constant.

\subsection{The product identity and matching}
Normalize the three vanishing rows by
\[
 \mathcal R=\mathcal P/(4a^2),\qquad \mathcal S=\mathcal H/(4a^3),\qquad
 \mathcal J=\frac{\mathcal G/(4a^3)-(6a-(c-2W^2)\lambda)\mathcal R}{2a}.
\]
Write the subscripts $-1,0,1$ for coefficients in $\xi$. The leading two outer rows are
\[
 \mathcal R_{-1}=DX+3WX+c-2W^2,\qquad
 \mathcal J_{-1}=(X-W)(3(X-W)-W).
\]
The second factor in $\mathcal J_{-1}$ is a unit, so $y=(X-W)/\xi$ is integral. Let
\[
 x_0=W,\qquad x_{j+1}=-(c+W^2)\frac{dx_j}{dW}.
\]
Every $D^jX-x_j$ is $O(\xi)$, by differentiating and using $DW+c+W^2=\xi W_1$. Here and below $O(\xi)$ means divisibility by $\xi$ in the valuation ring. On setting $D^jX=x_j$ we have $\mathcal S_{-1}=Df-Wf$, so $h=(Df-Wf)/\xi$ is integral too.

It is convenient to absorb one constant by setting
\[
 2cn=c^2 n_2+2c^2\lambda^2-5cd\lambda-2ca\lambda+6da .
\]
With $D^j X=x_j$ and $Df=Wf$, the two constant coefficients $\mathcal R_0,\mathcal J_0$ become
\begin{align*}
 R&=c\tau^2+6Wf\tau-c\lambda\tau+4f^2-3\lambda Wf+a\lambda-ad/c,\\
 J&=(2c-W^2)\tau^2-8Wf\tau+(2d-4c\lambda)\tau+(12c\lambda-7d)Wf/c+n .
\end{align*}
Thus the following errors are integral,
\begin{equation}\lab{eq:readings}
 E_R=-(\mathcal R_{-1}/\xi+R)/\xi,\qquad
 E_J=-(\mathcal J_{-1}/\xi+J)/\xi .
\end{equation}
Indeed the differences $\mathcal R_0-R,\mathcal J_0-J$ are $O(\xi)$, and the remaining powers start at $\xi$. The two identities can now be written exactly as
\begin{align*}
 Dy&=-Wy-a(\lambda-2\tau)-R+\xi(2y^2+a^2-E_R),\\
 Wy-J&=\xi g,\qquad g=3y^2+E_J .
\end{align*}

\paragraph{Where the observation comes from.}
Let $D_0$ act on $(W,\tau,f)$ at rates $(-c-W^2,f,Wf)$. Eliminating $y$ by differentiating $Wy-J$ suggests the combination
\begin{equation}\lab{eq:bobs}
 c\{WD_0J+(2z+c)J+z(a(\lambda-2\tau)+R)\}=b_0 A .
\end{equation}
For a direct verification insert $\tau=(U-v)/c$ and $f=v/W$ after differentiation. The coefficients of $v^2,v,1$ are $18z-6c,zL(U),zB_0(U)+C_0(U)$. In particular this calculation requires no limiting assumptions on $U$. Differentiate $Wy-J=\xi g$ with $D$, use the formula for $Dy$, and substitute $D J=D_0J+\xi(W_1J_W+hJ_f)$. This gives
\begin{equation}\lab{eq:eobs}
 \frac{b_0A}{c\xi}=-cg-WDg+WW_1(y-J_W)+z(2y^2+a^2-E_R)
                      -WhJ_f+2W(X-W)g .
\end{equation}
All terms are integral. In particular $[b_0 A]=0$.

Now $D[U]=0$ since $D\phi=w\phi$, so $[U]\in\C$. If $s\phi$ were a nonzero constant, $[v]=w\phi$ would have a pole at $s=0$ on $s^2=w^2+c$. The quadratic term $(18z-6c)[v]^2$ would have strictly larger pole order than either remaining term, because $18(-c)-6c\ne0$. This contradicts $[b_0A]=0$. Hence $\phi=0$, $[\tau]=[U]/c=\theta\in\C$ and $zB_0(c\theta)+C_0(c\theta)=0$. Transcendence gives both coefficients zero. These are precisely \eqref{eq:match} after substitution. In particular $A$ is small, and $[Wy]=[J]$ gives $[y]=-\theta^2 w$.

\subsection{Extracting just the necessary coefficients}
To justify \eqref{eq:initialobs} we need one more order. Write $\ell_j=[(D^j X-x_j)/\xi]$. Differentiating gives
\[
 \ell_0=-\theta^2w,\qquad
 \ell_{j+1}=-(c+w^2)\ell_j'-2w\ell_j+a(\lambda-2\theta)x_j'(w),
\]
where primes denote ordinary derivatives with respect to $w$. For a polynomial $Q$ in the jets, let $\langle Q\rangle$ evaluate $W=w,D^jX=x_j(w),\tau=\theta$ and all positive derivatives of $\tau$ at zero. For a scalar $b$ set
\[
 \mathcal T_b Q=\sum_{j=0}^3 \ell_j\left\langle
       \frac{\partial Q}{\partial(D^jX)}\right\rangle
       +b\left\langle\frac{\partial Q}{\partial(Df)}\right\rangle.
\]
The first differences are
\begin{align*}
 H&=-\mathcal T_0\mathcal S_{-1}-\langle\mathcal S_0\rangle,\\
 [E_R]&=\mathcal T_H\mathcal R_0+\langle\mathcal R_1\rangle,\qquad
 [E_J]=\mathcal T_H\mathcal J_0+\langle\mathcal J_1\rangle .
\end{align*}
These formulas follow by subtracting at the \emph{same} $W,\tau,f$ before dividing by $\xi$. Only $D^j X$ and $Df$ vary in this subtraction. The three differentiated polynomials contain no higher torsion derivatives. Consequently there is no implicit bound on $(\tau-\theta)/\xi$.

For ease of checking, the table gives the degrees after collection in $z=w^2$ and all coefficients used. The row calculation is truncated after the powers listed at the beginning of this appendix. For example insert $\ell_1=\theta^2(c+3w^2)+a(\lambda-2\theta)$ in the first line, then use that line in the other two.
\begin{center}\small
\begin{tabular}{@{}lcll@{}}
\toprule
Expression & Degree at most & General coefficient & Specialization\\\midrule
$H$ & 1 & $H_1=-8(a+\theta^3)$ & $H_0=-3ca$ at $\theta=\lambda=0$\\
$[E_R]$ & 1 & & $[z][E_R]=6a\lambda$ at $\theta=0$\\
$[E_J]$ & 2 & $[z^2][E_J]=-33\theta^2$ & $[z][E_J]=7a\lambda$ at $\theta=0$\\
\bottomrule
\end{tabular}
\end{center}
Here $[z^j]$ denotes coefficient extraction. Finally $[g]=3\theta^4z+[E_J]$. In \eqref{eq:eobs} only $-WDg$ contributes to degree three, giving $e_3=4c(-33\theta^2)$. At $\theta=0$ we have $d=2c\lambda$ and $[J_f]=-2\lambda w$. The coefficient of $z^2$ in the right side is $2(7a\lambda)-6a\lambda-16a\lambda=-8a\lambda$. This proves \eqref{eq:initialobs} and the lemma.

\section{Restricting a physical equation to the real orbit}\lab{app:orbit}

\subsection{Two coefficient calculations}
All the calculations here use only the degree-two part of Lemma~\ref{lem:rows}. In particular they are independent of the unused higher transverse coefficients. We detail how to evaluate that row without factoring a large polynomial.

For \eqref{eq:defectlow}, compute in pairs $A(k)+YB(k)$ with Laurent polynomial entries, multiplying with $Y^2=f(k)$. The derivative on a pair is
\[
 (A,B)\longmapsto \big((f B'+f'B/2)/k,\, A'/k\big).
\]
Start with $(k,0)$ and $(0,1/(ak^2))$. Apply this rule three times to each for the jets of curvature and shear. Insert the pairs in the three corrections of Appendix~\ref{app:weights} with $j=2$, set $P_1=0$ and take the coefficient of $X$ in the corrected curl discrepancy. The second entry vanishes. For a check, the first entry multiplied by $k^2$ is a polynomial of degree at most four. Its coefficients in ascending order are
\[
\begin{aligned}
 &\frac{e^2}{4a},\qquad -\frac{e\lambda^2}{4a},\\
 &-\frac{b\lambda^2}{2}+3\lambda-K_0+\frac{b\lambda r}{2a}
   -\frac{2(P_0-1)r}{a}+\frac{bP_2 r}{a^2}
   -\frac{e^2\lambda}{4a^2}+\frac{3e^2r}{4a^3},\\
 &\frac e a\left(b\lambda-4P_0+5+\frac{2bP_2}a+\frac{19e^2}{16a^2}\right),
 \qquad 3b\left(d-2-\frac{3e^2}{8a^2}\right).
\end{aligned}
\]
The first entry alone excludes the constant defect.

For \eqref{eq:orbit}, take $x$ as variable and write $Z=b\sigma$, $M_*=ab^3$, $C_*=bK_0$. Use $Z^2=M_*h$ and
\[
 bD x=NZ,\qquad bD Z=NM_*h'/2,\qquad
 bX=N(x+T)Z/v,\qquad bW=xZ/v .
\]
For a numerator $p$ over $v^i$ put $\epsilon=i\bmod 2$. The two numerator updates are
\begin{equation}\lab{eq:orbitupdate}
 \mathcal D_i^\delta(p)
 =N\left((vp'-iv'p+\delta(x+T)p)h^\epsilon
          +\epsilon vh'p/2\right),\qquad \delta=0,1 .
\end{equation}
Indeed, write
\[
 \frac{b^iD^ik}{k}=M_*^{\lfloor i/2\rfloor} Z^\epsilon F_i/v^i,\qquad
 b^i D^{i-1}W=M_*^{\lfloor i/2\rfloor} Z^\epsilon G_i/v^i\quad(i\ge1).
\]
Start $F_0=1,G_1=x$. The next numerators are $\mathcal D_i^1(F_i)$ and $\mathcal D_i^0(G_i)$, respectively. The extra term for $F_i$ comes from differentiating the factor $k$. Use $i\le3$ for curvature and $i\le4$ for $W$, and put
\[
 k^2=\kappa v/(4b^2),\quad S=W/a,\quad
 P_0=d+(B_p+L)/2,\quad P_1=0,\quad P_2=a(B_p+L)/(2b).
\]
To check the multiplication, the row $R$ has 103 monomials after $P_1=0$. Every total power of $Z$ is even. Substitute $M_*=\kappa^2T(T-1)J^2/4$ after pairing these factors. The expression $2b\kappa^4 v^4R$ has degree at most ten in $x$. Long division by the monic $v$ three times gives zero remainder each time. Thus
\[
 2b\kappa^4 vR=\sum_{j=0}^4 c_j x^j .
\]
These cancellations are polynomial identities. The scaling is legitimate on the motion since $v=4b^2k^2/\kappa\ne0$. For $N=1$, $\kappa=16E$ and $d=2+6E$, the fourth coefficient vanishes and $c_3$ is as in Section~\ref{case:0}. After replacing $B_p$ by $-4ET-5E-2T-3$, the two coefficients of the remainder upon division by $v$ are
\[
 c_0+2TJc_2=-2^{17}E^4 T A,\qquad c_1-2Tc_2=2^{16}E^4 B
\]
with $A,B$ as in \eqref{eq:quadraticpair}. This gives a way of finding the two quadratics using only differentiation, multiplication and division by a monic quadratic.

\subsection{The other fast ratios}\lab{app:other}
We state precisely the additional input at the poles. In \eqref{eq:leadingfast} put $A_*=t_*wV_*/a$ and $B_*=-bt_1$. At every pole of $k$ assume the following local relations, for the same $B_p,L$ as before.
\begin{equation}\lab{eq:otherrates}
\begin{array}{c|c|rr}
 N&E&A_*&B_*\\\hline
 \tfrac23&-1&-\dfrac{91B_p+28L-356}{504}
        &-\dfrac{35B_p+28L-76}{112}\\[6pt]
 \tfrac7{16}&\tfrac1{32}&-\dfrac{1027091B_p-147600L+1737884}{58791950}
        &\dfrac{2606288B_p-8141575L-3386464}{58791950}
\end{array}
\end{equation}
We give the global argument from this input. Put $\kappa=16E/(N-2)^2$, equal to $-9$ or $128/625$. At infinity write $W=w+S_*/k+R_2/k^2$ as before. The shear equation gives
\[
 DR_2-2(N-1)wR_2=S_*V_*-S_*^2+a\lambda-2at_1+O(1/k).
\]
Let $r_2=[R_2]$. In the expansion in $1/k$, a term in $R_2-r_2$ of first order $q$ with $0<q<1$ would give $-qN=2(N-1)$. Neither ratio allows this. Thus $R_2=r_2+O(1/k)$. Consequently $P=2wS_*k+S_*^2+2wr_2+O(1/k)$ and the following choices make both left sides of \eqref{eq:pairN}, after moving the variable terms to the left, integral at every pole of $k$.
\begin{equation}\lab{eq:otherbeta}
 \eta=\frac N2+\frac{(N-2)A_*}{2E},\qquad
 \frac{\beta b}a=\frac{2}{1-N}
 \left(-\frac{2A_*}{N-2}+L+\frac{4NE}{(N-2)^2}+2B_*\right).
\end{equation}
Indeed $\beta=2(S_*^2+2wr_2)$ and the coefficient of $k$ in $DY+2NcU$ equals $2wV_*+NwS_*$. Integrality at finite $k$ follows from Local input~\ref{red:rates}. This proves \eqref{eq:pairN}.

If $DP$ had a pole, the finite-place input would give $U$ small, $Y$ a unit and $D_*=o(U)$. Differentiating the quadratic gives $2[P]=\beta$ and hence $z=P-\beta/2$ satisfies $z^2=\kappa a^2U$. Therefore $U\,DP=z\,DU/2$. Insert this into the differentiated conic and use $DY=-2NcU+\eta P+\theta$. The constant term gives $\theta=(1-\eta)\beta/2$, and what remains is
\[
 2Y\big((\eta-3/2)z+2(1-N)cU\big)
   = D_*(\beta/2+3z/2-2cU).
\]
Division first by $z$ and then by $U$ forces $\eta=3/2$ and $N=1$, a contradiction. Lemma~\ref{lem:realorbit} applies.

\paragraph{A sign check in one variable.}
Equate \eqref{eq:otherbeta} to the expressions for $\eta,\beta b/a$ in \eqref{eq:orbit}. With \eqref{eq:otherrates} this is a linear system for $B_p,L$. For reproducibility use as its two rows
\[
 A_*=\frac{2NE(1-T)}{N-2},\qquad
 B_*=\frac{2NE(1-T)}{(N-2)^2}-\frac L2-\frac{2NE}{(N-2)^2}
       +\frac{\kappa(1-N)}4((1-2T)J-T).
\]
The determinants are $-1/16$ and $-4608/716975$, respectively. Substitute into the preceding recurrence for $c_j$. Now $c_4=c_3=0$. Both
\[
 p=c_0+2TJc_2,\qquad q=c_1-2Tc_2
\]
are independent of $C_*$ and must vanish. They have degrees three and two in $J$. The same substitution that produced the orbit suggests a useful factor. The numerator of $b(X-W)$ has the factor $N(x+T)-x$. Its zero is $x_*=NT/(1-N)$. At this value the equation $v=0$ would read
\begin{equation}\lab{eq:marked}
 y=y_*,\qquad y=1+2J,\qquad y_*=1+\frac{N(2-N)}{(1-N)^2}T .
\end{equation}
We use this point only to evaluate polynomials. It need not occur on the motion.

Put $T=1+t$ for $N=2/3$ and $T=-t$ for $N=7/16$. Thus $t,y>0$. Direct substitution in the remainder gives $(p+x_*q)|_{y=y_*}=0$. Form two polynomials in $y,t$,
\[
 Q=\operatorname{prim}(q),\qquad
 F=\pm\operatorname{prim}\left(\frac{p+x_*q}{y-y_*}\right),
\]
where $\operatorname{prim}$ clears denominators and divides out the positive content. Choose the sign of $F$ to make the $y^2t^3$ coefficient positive. Both have bidegree $(2,3)$. We must first check that $Q(y_*,t)\ne0$ before cancelling the linear factor.
\begin{itemize}
\item For $N=2/3$, $y_*=9+8t$ and all six coefficients of $Q(y_*,t)$ are positive.
\item For $N=7/16$, $y_*=1-175t/81$. The condition $y_*>0$ gives $t=81u/(175(1+u))$ for some $u>0$. All six coefficients of $(1+u)^5Q(y_*,t)$ after substitution are positive.
\end{itemize}
Hence $F=Q=0$. We choose the variable of elimination separately to keep the determinants small.

For $N=2/3$ the coefficients of $F(1+y,t)$ are nonnegative with positive constant term. Thus $0<y<1$. The cubic terms in $t$ cancel in $F-2Q$. Put $r=(1-y)/y$ and form
\[
 \Phi(r)=-(1+r)^{10}\left.\operatorname{Res}_t(F,F-2Q)\right|_{y=1/(1+r)} .
\]
For $N=7/16$ put $r=t$ and $\Phi(r)=\operatorname{Res}_y(F,Q)$. These are Sylvester determinants of sizes five and four before the substitution. In either case a common zero makes $\Phi(r)=0$ at some $r>0$. Indeed for degrees $m,n$ the rows are the descending coefficients of the first polynomial multiplied by successive powers from $n-1$ down to zero and of the second from $m-1$ down to zero. The column of descending powers of the common root, ending in $1$, lies in the kernel even if a leading coefficient vanishes.

Here is a short coefficient check for both determinants. Each $\Phi$ has degree ten. To bound its sign on the positive axis split at $1/\nu$, using the two polynomials
\[
 \nu^{10}(1+u)^{10}\Phi\left(\frac{u}{\nu(1+u)}\right),\qquad
 \nu^{10}\Phi\left(\frac{1+u}{\nu}\right).
\]
The first positive integer $\nu$ for which \emph{all} coefficients in both are positive is $17$ for $N=2/3$ and $1$ for $N=7/16$. To reproduce the check let $b_i=\nu^{10-i}[r^i]\Phi$. For $j=0,\ldots,10$ the coefficients to check are
\[
 \sum_{i=0}^{j}\binom{10-i}{j-i}b_i,\qquad
 \sum_{i=j}^{10}\binom{i}{j}b_i .
\]
The two maps with $u\ge0$ cover the positive axis, so $\Phi(r)>0$ in both cases. This is the required contradiction.
\scope{Both rows of \eqref{eq:otherrates} are local inputs to this calculation. Their use requires the exclusion of fractional powers below order one. No exclusion of such powers follows from the polynomial elimination itself.}

\section{The slow pole and a finite linear system}\lab{app:slow}
Here are recurrences for the calculation in Proposition~\ref{prop:stationary}. They start with three equations at the common pole and the position map at the slow pole. In particular the terminal polynomials need not be guessed.

\subsection{Data transported to the slow pole}
Let $\rho=(\Xi-4+L)/2$, $\mu=(5-3\Xi/2+H-2L)/2$, $\nu=bm_2/a$. The static input of Local input~\ref{red:two} in the notation of Section~\ref{sec:labels} is
\begin{equation}\lab{eq:slowstatic}
\begin{aligned}
 P_0&=1+\rho,& P_1&=0,& P_2&=a\rho/b,& m_0&=\mu-\nu,\\
 p_0&=(7-3H)/6+D_0-2\nu+3\mu,&
 p_1&=3m_1+bp_3/a,& bp_2/a&=D_0+4\nu .
\end{aligned}
\end{equation}
For compactness put $v=L-2\rho$. In the normalization $J=b\beta$, where $\beta$ is the real parameter at the common pole, the three remaining common conditions are
\begin{equation}\lab{eq:profiles}
\begin{aligned}
 0={}&h_0(-2H+v^2+16D_0)+h_1J+h_2L+h_3\rho,\\
 0={}&M(e_0-e_1v)+e_2J^2+e_3JL,\\
 0={}&M\{g_0(H-2\mu)+g_1v^2+g_2L+g_3+g_4\rho\}\\
     &+g_5HJ+g_6HL+g_7J^2+g_8JL+g_9L^2+g_{10}N_0 .
\end{aligned}
\end{equation}
The two rows of the supplement \texttt{transport.csv} give the integer coefficients $h_0$ through $h_3$, $e_0$ through $e_3$ and $g_0$ through $g_{10}$ in this order. The three pivots $16h_0,e_0-e_1v,g_{10}$ are nonzero for both labels. For instance label zero gives
\[
 D_0=H/8-28J/9+202/81,\qquad M=262J^2/3069-640J/2673.
\]
The coefficients in \eqref{eq:profiles} are local inputs. No part of the slow expansion below is used to determine them.

\subsection{A two-function recurrence}\lab{app:slowjet}
For any of $R,Y_3,X_3$ apply the recurrence of Lemma~\ref{lem:rows} with torsion eliminated by \eqref{eq:riccati}. To check cancellations, treat the arclength jets as independent, and write a subscript after a comma for partial differentiation with respect to a disc coefficient. For each resulting row $T$ one finds
\[
 T_{,m_1}+3T_{,p_1}=0,\qquad aT_{,p_3}+bT_{,p_1}=0,\qquad
 b(T_{,m_0}+2T_{,p_0})=a(T_{,m_2}+4T_{,p_2}).
\]
These tests can be made by differentiating the three polynomial rows before substitution. By \eqref{eq:slowstatic} the identities are exactly the vanishing derivatives with respect to the three remaining free coefficients $m_1,p_3,m_2$. Hence we can set all three to zero for the calculation.

Put $\Omega=b\omega$, so $\Omega^2=-M$. For the independent jets use
\begin{equation}\lab{eq:slowjet}
 \begin{gathered}
 K_0^*=1,\quad K_{j+1}^*=(\partial+u)K_j^*,\qquad
 Z_0=z,\quad Z_{j+1}=\partial Z_j,\\
 D^jk=k(\Omega/b)^j K_j^*,\quad
 D^jS=b^{2-j}\Omega^{j+1} Z_j/M,\quad k^2=1/(b^2s),\\
 a=M/b^3,\quad K_0=H/b,\quad\lambda=L/b,\quad n_2=N_0/b^2 .
 \end{gathered}
\end{equation}
The first line follows by differentiating $Dk=k\omega u$ and $W=aS$. After the multipliers in \eqref{eq:slowrows}, the powers of $b$ cancel and only even powers of $k,\Omega$ occur. The following counts specify a useful intermediate check. At $s^{-1}$ count the contributing monomials of the original row, before collecting jets.
\begin{center}\small
\begin{tabular}{@{}lrrr@{}}
\toprule
&$\mathcal R$&$\mathcal Q$&$\mathcal G$\\\midrule
Terms before specializing the disc data&107&614&1743\\
Smallest explicit power of $s$&$-1$&$-1$&$-1$\\
Contributions at that power&38&154&353\\
Least degree in $(Z_0-1,Z_1,\ldots,Z_6)$ there&2&2&2\\
\bottomrule
\end{tabular}
\end{center}
For the last check, replace $Z_0$ by $1+\zeta$ just in that coefficient and collect terms of degrees zero and one in the indicated variables with $\zeta$ replacing $Z_0-1$. Both parts vanish identically, with the $K_j^*$ still independent. Thus the apparent pole loses at least two orders, since $Z_0-1$ and all positive shear jets are $O(s)$.

\paragraph{The first nonintegral order.}
It suffices to use $u=1/2+\epsilon Us^q$, $z=1+z_1s+\epsilon Vs^q$, with $\epsilon^2=0$, in the two explicit powers $s^{-1}$ and $s^0$. Indeed a variation of $K_j^*$ in the pole part retains both small shear factors. A variation in a shear factor leaves at least one more, whose term of order one depends only on $z_1$. For $q>1$ two variations there contribute at order at least $2q-1>q$. For $q<1$ the shear variation at $q$ vanishes by \eqref{eq:slowshear}, and variation of the operator acting on $z-1$ starts at $q+1$. Earlier integer powers cannot produce $q$ on their own.

For an explicit calculation keep the coefficients of $1,s,\epsilon s^q,\epsilon s^{q+1}$ in that order. In applying $\partial+\ell u$, first multiply these four entries by
\[
 \ell,\quad \ell-2,\quad \ell-2q,\quad \ell-2q-2
\]
respectively, then multiply the series by $u$. Take $\ell=1$ for $K_j^*$ and $\ell=0$ for $Z_j$. In each row add the fourth entry at $s^{-1}$ to the third entry at $s^0$. Collecting the $U,V$ coefficients gives \eqref{eq:slowind} and $\delta\mathcal G=(q-4)\delta\mathcal Q$. This also explains why just two rows suffice to locate the singular orders.

\paragraph{The integer orders.}
For an ordinary series $f$, the same update reads
\[
 [s^i](\partial+\ell u)f=\sum_{j=0}^i(\ell-2j)u_{i-j} f_j.
\]
Keep indices $0$ through $6$ before applying the explicit powers of $s$. The pole check proves that the sixth coefficients cannot affect order five. The three constant terms and $Q_1,G_1$ vanish. In the following table solve the equations in each row from left to right for the indicated variables, substituting into earlier expressions whenever a delayed variable is determined. The last column lists unused conditions.
\begin{center}\small
\begin{tabular}{@{}clllc@{}}
\toprule
Order&Equations used&Variables&Pivots&Retained\\\midrule
1&$R_1$&$u_1$&$-4$&\\
2&$R_2$&$u_2$&$-2$&$G_2+2Q_2,\ Q_2$\\
3&$R_3,\ Q_3+G_3$&$z_3,\ z_2$&$5,\ \alpha$&$Q_3$\\
4&$R_4,\ G_4,\ Q_4$&$u_4,\ u_3,\ z_4$&$2,\ \gamma,\ -9$&\\
5&$R_5,\ Q_5$&$u_5,\ z_5$&$4,\ -24$&$G_5$\\\bottomrule
\end{tabular}
\end{center}
The two pairs $(\alpha,\gamma)$ are $(235/9,32/3)$ and $(33355715/339889,-10528/583)$. The retained rows \eqref{eq:residualfour} have respectively $8,11,55,210$ nonzero terms. All their variables belong to the same triple $(H,Y,J)$.

\subsection{Reduction to twenty-three monomials}\lab{app:slowrank}
Here is a finite row calculation for the last step. It uses no assumption about simple roots or generic parameters. Order the monomials $H^hY^yJ^j$ by increasing lexicographic order of $(h+y+j,-j,-y)$ and take the largest term as leader. Clear denominators, divide by the gcd of the coefficients and choose positive leading coefficient when normalizing a polynomial.

\paragraph{Construct the division rules.}
Start with the indicated rows and their rational span in total degree at most seven. At each round adjoin all $H,Y,J$ multiples of elements of degree at most six in the current span. This takes only row operations. In echelon form the rows of degree at most six span exactly that part of the space, since the leading monomials are distinct. Stop at an unchanged span. Each row vanishes at a common zero. Use the rows whose leading monomials are minimal under divisibility as division rules.

For reproducibility insert the normalized input rows in order. Cancel an occupied leading position with its stored row until a new position is found or the row is zero. Store a new row in primitive integer form, leaving earlier rows unchanged. At each round process newly stored rows in decreasing order of leader and multiply in the order $H,Y,J$. In division cancel the largest term first with the first applicable rule in increasing order of leader, setting aside a term if no rule applies. Each replacement decreases the monomial, so the process stops. No uniqueness of a remainder is needed.

Starting with $A,B$ the successive distinct dimensions are $2,8,20,39,66,81$. The minimal leaders are
\[
 HY,\quad Y^3,\quad Y^2J^2,\quad H^2J^3 .
\]
Reduce $C^\circ$ and normalize the result to obtain $\bar C$. Starting afresh with $A,B,\bar C$, the dimensions are $3,12,30,49,76,90,95,96,97$. The minimal leaders are now
\begin{equation}\lab{eq:slowheads}
 HY,\quad Y^3,\quad Y^2J^2,\quad HJ^4,\quad H^2J^3,\quad
 H^3J^2,\quad H^4J,\quad H^5,\quad J^6,\quad YJ^5 .
\end{equation}
Reduce $D^\circ$ and normalize to obtain $\bar D$. The four normalized rows are recorded in \texttt{compact0.csv} and \texttt{compact1.csv}. Starting with the four rows of Appendix~\ref{sec:cert} gives the same normalized rows by these operations. Indeed the first two rows agree after normalization, and division of the two versions of the third and then the fourth gives proportional nonzero remainders. Because each discarded term is a consequence of earlier equations, the corresponding systems have the same common zeros.

\paragraph{Why one small prime suffices.}
The monomials indivisible by \eqref{eq:slowheads} have counts $1,3,5,6,6,2$ in degrees zero through five and none above. List them in increasing order as $m_i$. Divide $m_i\bar D$ by the ten rules and use the remaining coefficients as row $i$ of a matrix $T$. At any common zero, $T(m_i)_i=0$. For this last calculation the leading coefficients of the ten stored primitive rules, up to row signs, reduce modulo $43$ to
\[
 \begin{array}{c|rrrrrrrrrr|r}
 &\multicolumn{10}{c|}{\text{leading coefficients in the order of \eqref{eq:slowheads}}}
 &\det T\\\hline
 0&29&8&29&24&32&39&17&31&2&24&2\\
 1&25&28&12&13&5&34&7&29&42&34&12
 \end{array}
\]
For example an entry $a$ at a divisible term is cancelled by subtracting $a$ times the corresponding monomial multiple of the rule divided by its leading coefficient. Thus every entry of $T$ belongs to $\mathbb Z_{(43)}$, the rationals with denominator prime to $43$. The last column follows by ordinary elimination modulo $43$ with row swaps. It proves $\det T\ne0$ over $\mathbb Q$. We reduce the \emph{matrix} modulo $43$ only after constructing the rules over the rationals. This argument does not require a reduction of the hypothetical solution modulo any prime.

\paragraph{A direct integer identity.}
For a check using only multiplication and addition one can also produce
\begin{equation}\lab{eq:slowbez}
 a_1 A+a_2 B+a_3\bar C+a_4\bar D=n,\qquad
 a_i\in\mathbb Z[H,Y,J],\qquad 0\ne n\in\mathbb Z .
\end{equation}
Process the four polynomials $f_i$ in this order. For each, insert all pairs
$(m f_i,m e_i)$ with $\deg m\le 11-\deg f_i$ in increasing monomial order, where $e_i$ is the $i$th coordinate vector. Use the same echelon procedure on the first entries, carrying the second entries along. For incoming and stored leading coefficients $r,s$ use the combination $(s,-r)/\gcd(r,s)$, then divide both entries by their joint content if nonzero. The first entry always equals the dot product of the second with $(f_i)_i$. In each label a constant pivot occurs at rank $357$. Its second entry has $187,75,31,23$ terms in the four components, respectively. Expanding this single dot product and checking that all nonconstant coefficients vanish gives an alternative verification of the last contradiction in characteristic zero.

\section{The two complex factors at the fast null limit}\lab{app:null}
This appendix proves Lemma~\ref{lem:nullchart} and computes the three coefficients used to close case~4. The calculation uses only the first three position equations. The same scalar observation will serve both to locate the limit and to measure deviations from it.

\subsection{One scalar observation}\lab{app:nullscalar}
Use \eqref{eq:nullclock} and write $h=\rho^2D^2 Z_-/Z_-$, $f=\rho^3D^3Z_+/Z_+$, $l=\rho^3D^3Z_-/Z_-$. These variables and $t,v$ are integral by Lemma~\ref{lem:log}. In terms of the expressions $H_*,V,b_1,b_2$ of Appendix~\ref{app:rows}, use the three zero rows
\begin{equation}\lab{eq:nullraw}
 \frac{1}{Z_+Z_-}
 \left(
 \rho^2a^3R,\quad 2i\rho^3a^2H_*,\quad
 \rho^4a^3 k^2\left(V+\frac{2XW H_*-b_1DR-b_2R}{a^2}\right)
 \right).
\end{equation}
Call these $P,H,N$ locally. They use the same highest-order cancellations as \eqref{eq:poleforms}, before the last lower-order adjustments. Here are explicit multiplication rules for all coefficients in this appendix. In an arclength jet of order $j$ freeze $\rho$ and multiply the derivative by $\rho^j$. Write $A_j,W_j,X_j$ for such jets and $\kappa_j=\rho^jD^jk/k$. Put
\[
 s=(1,1,v,f),\quad r=(1,t,h,l),\qquad
 U_j=(Z_+s_j+Z_-r_j)/2,\quad V_j=-i(Z_+s_j-Z_-r_j)/2 .
\]
Write $(a*b)_j=\sum_{m=0}^j\binom jm a_m b_{j-m}$. Start with $(A_0,W_0,\kappa_0)=(A,w,1)$. For $0\le j\le3$ use
\begin{align*}
 X_j&=W_j+U_j/(2a),& \kappa_{j+1}&=\rho(\kappa*X)_j,\\
 A_{j+1}&=-2\rho(A*X)_j,& W_{j+1}&=\rho\big((A*V)_j+a^2(A*A)_j-ab\,\mathbf1_{j=0}-(W*W)_j\big).
\end{align*}
These are the product rules for $X=W+U_0/(2a)$ and $DW=AV_0+a^2 A^2-ab-W^2$. Substitute $D^jk=k\kappa_j/\rho^j,\ D^j S=W_j/(a\rho^j)$ into \eqref{eq:nullraw}. Use
\[
 k^2=1/A,\quad Z_+=1/(Ad),\quad Z_-=a^2 d E/g,\quad \rho=2aAdE .
\]
Collect terms, replacing each factor $a^2 A d^2 E/g$ by $\chi$. All negative powers of $A,E,d,g$ cancel. For an intermediate check the term counts before and after the jet substitution are $(107,476,1365)$ and $(54,341,1306)$. At $E=0$ the rows are
\[
 g+h+2t+v,\qquad f-l+vt-h+gv,\qquad ft+2hv+l .
\]
The first is affine in $g$ also before setting $E=0$, with unit leading coefficient. Thus $g$ is integral.

\paragraph{Unfreeze the clock.}
Set $C=1+\chi+4aAdw$. Direct differentiation gives
\begin{equation}\lab{eq:nulldrift}
\begin{aligned}
 \dot t&=h+(1-v-t)t,&\dot v&=f+(1-2v)v,&\dot h&=l+(2-2v-t)h,\\
 \dot g&=(1-v-t+EC)g,&\dot E&=(2-v)E,&\dot\chi&=(t-1)\chi,\\
 \dot A&=-AEC,&\dot d&=(EC-1)d,&
 \dot w&=aAE\bigl(2d(a^2 A^2-ab-w^2)-i(1-\chi)\bigr).
\end{aligned}
\end{equation}
The pivot of $P$ in $h$ is $1$. The coefficients of $f,l$ in $\dot P,H$ are $(1,1),(1,-1)$, with no other dependence on these two variables. Replace $h$ by $h-P$, then $f,l$ by $f-(\dot P+H)/2,l-(\dot P-H)/2$ with that replacement made. The last row $N$ becomes the scalar observation $F$. Reduce $g\chi$ to $a^2Ad^2E$ in $F,\dot t,\dot v$. They have $1558,55,274$ terms, respectively. Keep the factored expression for $\dot g$.

Set $B=t+v+g,\ P=v-1,\ M=2B+gt+2t(t+1)$, reusing $P$ now that the first jet row has been solved. The part of the calculation through the first correction is
\begin{align}
 \dot t&=-(1+t)B+tg+E c_t,& [c_t]&=[1+t],\nonumber\\
 \dot v&=-(g+2t+2v)P+E c_v,& [c_v]&=[-t-v-1],\nonumber\\
 \dot B&=-(1+t+2P)B+E c_B,&[c_B]&=[g-v],\lab{eq:nullfirst}\\
 F&=-PM+E J,&[J]&=[-2g-t^2-2tv-2t-v-1].\nonumber
\end{align}
Here $c_t,c_v,c_B,J$ are integral. For example to read $J$, remove the exact $E^0$ term of $F$, divide the remaining polynomial by $E$ and set $A=\chi=E=0$. The distinction between this polynomial specialization and taking a residue of an actual motion matters when $g$ is small.

\subsection{Limits before the singular calculation}
Use residue notation implicitly in this paragraph. We have $\dot w=0$ and $\dot d=-d\ne0$. The residue field is finite over $\C(w,d)$ by the place construction and independence, since $d$ cannot be algebraic over $\C(w)$. We use the norm argument of Lemma~\ref{lem:motions} in the form
\[
 \dot q=\dot z/z\ne0,\qquad z\ne0\qquad\text{is impossible}.
\]
From $PM=0$ and \eqref{eq:nullfirst},
\[
 (PM)^{\boldsymbol{\cdot}}=-(4B-3g)PM-gP(B+t),\qquad gP(B+t)=0 .
\]
If $P=0$ and $B\ne0$, then $( (1+g)/B)^{\boldsymbol{\cdot}}=1$, which is impossible with $z=1/d$. If $P\ne0,\ g=0$ and $t\ne0$, then $B=-t(1+t)$ and $\dot t=t(1+t)^2$. Here $1+t\ne0$ since $P\ne0$. Take $q=t/(1+t)$ and $z=qd$ to obtain the same impossibility with $\dot q=t$. If $Pg\ne0$, then $B=-t$ and $M=t(g+2t)=0$. We are left with
\[
 \begin{array}{c|c|c}
  B&v&t\\ \hline
  0&1&-1-g\\
  0&-g&0\\
  -t&0&-g/2
 \end{array}
\]

\paragraph{Two regular parts.}
Use the actual quotient $PM/E=J$ before reducing. On the first line with $g(1+g)\ne0$ one has $[M]=g(1+g)$ in residue notation. Thus $y=[P/E]=(1-g)/g$. Its derivative from \eqref{eq:nullfirst} is $-(1-g)y+g-1$. Differentiating the displayed rational expression using $\dot g=g(1+g)$ gives a value smaller by $2$.

On the second line with $g(1+g)\ne0$, $[M/E]=1$. Differentiating $PM=EJ$ using \eqref{eq:nullfirst} shows $gP(B+t)=O(E)$, hence $B+t=O(E)$. Since $M=2(B+t)+t(g+2t)$, both $t,B$ are $O(E)$. Their ratios $y=[t/E],\,z=[B/E]$ satisfy
\[
 2z+(g+2)y=1,\qquad \dot y=-z-2y+1,\qquad \dot z=(g-1)z+2g .
\]
Differentiate the first relation with $\dot g=g(1+g)$. Substitution gives $g^2 y+11g=0$. Thus $y=-11/g,\ z=6+11/g$. The two evaluations of $\dot y$ differ by $16$.

\paragraph{The end $[t]=-1,\ [g]=0,\ [v]=1$.}
Return to actual quantities and put $b_*=1+t$. The identity for $(PM)^{\boldsymbol{\cdot}}$ above holds up to $E(c_v M+P c_M)$, where $c_M=2c_B+(g+4t+2)c_t+t g C$. Consequently, with $Q=gP/E$,
\[
 \dot J=-(4B-3g+2-v)J-Q(B+t)+c_v M+P c_M .
\]
Since $[J]=1$ and $[B+t]=-1$, $Q$ is integral with residue one. Thus $E$ has the order of $gP$, and $M/g=J/Q$ has residue one. Let $\sigma$ dominate $b_*,g$. Since $M=2P+g+2b_*^2+gb_*$, we have $P=o(\sigma)$ and $\chi=o(\sigma)$. Modulo $o(\sigma)$,
\begin{align*}
 \dot b_*&=-g,& \dot g&=g,&\dot Q&=-3b_*-2g,\\
 \dot J+J-Q&=-6b_*-3g,&
 J&=1+8ia^2 A^2d-2b_*-2g .
\end{align*}
For $\dot Q$ use $\dot P/P=-(g+2t+2v)+g c_v/Q$. The last identity retains the entire coefficient of $E$ in $F$ at $(g,t,v,\chi)=(0,-1,1,0)$, which is $1+8ia^2A^2d$ for every $A$. The derivative plus the identity kills the $A^2d$ correction modulo $o(\sigma)$ by \eqref{eq:nulldrift}. Hence $Q=1+4b_*+g$ at this precision. Differentiating gives $3b_*=g$, and differentiating again gives $4g=0$, contradicting the choice of $\sigma$ from the two entries.

\subsection{A common calculation for the limits with \texorpdfstring{$[v]=0$}{v=0}}\lab{app:nulldirection}
The two remaining limits with $[v]=0$ are the origin and $[t]=-[g]/2$ with $[g]\ne0$. We explain the elimination on both at once. At $E=0$ solve $M=0$ by
\[
 v_0=-g-2t-gt/2-t^2 .
\]
This has zero residue at both limits. The derivative of $F$ in $v$ at $E=0,v=v_0$ is $2(1-v_0)$, a unit. Solve $F=0$ formally for $v=V(g,t,E,A,d,w,\chi)$ starting at $v_0$. At each stage subtract the error of the next order divided by this derivative. The series converges in the completed valuation ring and agrees with the actual $v$ by uniqueness at a simple root. Its coefficients have denominators that are units. The dot derivation extends continuously by the logarithmic derivative bound. No analytic dependence of a physical field on a complex spatial variable is asserted here.

Let $D_*$ act by the right sides of the clock equations with $v=V$ substituted. Define the defect
\[
 R_*=(\dot v)|_{v=V}-D_*V .
\]
Here the first term means the computed right side of the $\dot v$ equation. On the measured motion $R_*=0$. At $E=0$ one obtains
\begin{align*}
 R_*|_{E=0}&=gt(g+2t)/4,\\
 D_*t|_{E=0}&=t(1+2t+t^2+3g/2+gt/2),\\
 D_*g|_{E=0}&=g(1+g+t+gt/2+t^2).
\end{align*}
The derivative of the first polynomial under this last pair is $\Lambda$ times itself, with
\[
 \Lambda=3+7g/2+5t+3gt/2+3t^2 .
\]
Thus $S_*=(D_*-\Lambda)R_*/E$ is regular and vanishes on the same motion. This division takes place in the formal series and is exact.

\paragraph{At the origin.}
Assign weights $1,1,2$ to $g,t,E$ respectively. All other parameters have weight zero. In the following display each row gives the whole component of lowest weight, after using $g\chi=a^2Ad^2 E$.
\begin{equation}\lab{eq:nullcone}
\begin{aligned}
 4R_*&\longmapsto  gt(g+2t)+E(11g+32t),\\
 4S_*&\longmapsto  3E-16g^2-33gt-2t^2,\\
 8(D_*-2)S_*&\longmapsto  3E(g+2t)-64g^3-259g^2t-296gt^2-68t^3 .
\end{aligned}
\end{equation}
For a short way to check the display, start $V$ at zero and at each weight $j=1$ through $5$ subtract $[F(V)]_j/2$. For instance
\[
 [V]_1=-g-2t,\qquad [V]_2=E(1/2+\chi+ia^2A^2d-aAdw)-gt/2-t^2 .
\]
Differentiate with the substituted clock. Keep weight five through the exact division by $E$ and weight three thereafter. The unreplaced term $g\chi$ in $S_*$ cancels $-a^2Ad^2 E$ after substitution. Since $D_*$ preserves weight bounds and replacing $g\chi$ raises weight, omitted terms cannot lower the order.

Let $\sigma$ be a dominant member of $g,t$. The second row implies $E=O(\sigma^2)$, since otherwise every higher monomial and the other displayed terms would be $o(E)$. The first two rows show that $g$ must have the order of $\sigma$. Indeed, if $g=o(\sigma)$, the first gives $E=o(\sigma^2)$ and the second gives $2t^2=o(\sigma^2)$. Write $y=[t/g]$, $e=[E/g^2]$. Eliminate $3e=16+33y+2y^2$. After division by $g^3$ and removal of nonzero constants the two cubics become
\[
 (2y+1)(16y^2+263y+88)=0,\qquad
 (2y+1)(16y^2+49y+24)=0 .
\]
A common root of the quadratics would equal $-32/107$ by subtraction, and direct substitution excludes it. Hence $y=-1/2$ and $e=0$.

\paragraph{Along the common direction.}
Put $r=t+g/2$. In both cases $r=o(g),\ E=o(g^2)$ and $\chi=o(E/g)$. In the series for $R_*,S_*$ replace $t$ by $r-g/2$ and expand in $r,E,\chi$, keeping $A$ as a parameter. Denote the ideal of these three variables by $J_0$. The required entries are
\begin{align}
 R_*&=-g^2r/4+gr^2/2+E\{f_1+O(J_0)\},\nonumber\\
 S_*&=b_r r+b_\chi\chi+b_E E+O(J_0^2).\lab{eq:nulllift}
\end{align}
Here $f_1,b_r,b_\chi$ are divisible by $g$. Specializing the polynomials at $A=0$ gives
\begin{align*}
 f_1/g&=-(g^2+8g+20)/16,\\
 b_r/g&=-(3g^4+18g^3+20g^2-136g+496)/64,\\
 b_E&=-(3g^6+42g^5+224g^4+560g^3+1568g^2-992g-192)/256 .
\end{align*}
For these checks start $V$ at zero and take just two corrections, subtracting half the current homogeneous error in degrees one and two of $J_0$. Use $D_*r=D_*t+D_*g/2$ and retain $g$ as a variable. The ideal $J_0$ is preserved. In $R_*$ the term independent of $E$ is known exactly. In $(D_*-\Lambda)R_*$ all terms independent of $E$ cancel and the coefficient of $E$ alone vanishes identically in $A,g,d,w$. The coefficients of $Er,E\chi,E^2$ give $b_r,b_\chi,b_E$.

Divide the first equation by $gE$. Since $r/g$ is small, the coefficient of $gr/E$ is a unit. Hence $r=O(E/g)$, with $[gr/E]=4[f_1/g]$. In particular $J_0^2$ evaluates into $o(E)$. Divide the second by $E$, using $g\chi/E=a^2Ad^2$, to obtain
\[
 0=\big[4(f_1/g)(b_r/g)+b_E\big]
   =-\big[(g+2)(11g^2+88g-316)\big]/16 .
\]
This excludes the origin. Now $[g]$ is a nonzero constant, so $\dot g=g(1+g/2)$ in residue gives $[g]=-2$.

\paragraph{The last comparison.}
Since $g$ is a unit, insert $\chi=a^2Ad^2 E/g$. The coefficient of $r$ in $R_*$ at $E=r=0$ is $-g^2/4$. Solve $R_*=0$ uniquely for $r$, obtaining $r=E\,r_1$ with $r_1$ regular. After this substitution $S_*/E$ is regular. Call it $L_*$. At $E=0$ it equals
\[
 4(f_1/g)(b_r/g)+b_E+a^2Ad^2 b_\chi/g .
\]
Its $g$-derivative at $A=E=0,g=-2$ is $28$. To check the $A$-derivative there, the coefficients of $A$ in $f_1,b_r,b_E$ at $g=-2$ are respectively
\begin{align*}
 &-a^2d^2/2+3adw,\\
 &-12iKad+36i\lambda ad-5a^2d^2+16adw,\\
 &-44iKad+160i\lambda ad+63a^2d^2/4+79adw/2 ,
\end{align*}
where $K=K_0$. The constant values of $f_1,b_r,b_\chi$ there are $1,47/2,10$.

All pure $E$ terms can be removed at once. At $A=\chi=0$ the exact reference solution is
\[
 g_*=-2(1+E),\qquad t_*=1+2E,\qquad v_*=-3E-E^2 .
\]
Indeed substituting into $F$ gives zero and the three velocities equal $\dot E$ times the derivatives of these polynomials. Thus $L_*=0$ there identically in $E$. Write $b_0=g-g_*$. Subtracting at the same $E,d,w$ and using the two derivatives gives
\[
 28b_0+T_0\{-56i aK_0+196i a\lambda+126aw-6a^2d\}
   =o(\sigma),\qquad \sigma\ \text{dominant among } A,b_0 .
\]
It follows that $b_0=O(A)$. Since $r=Er_1$, the difference $r-E$ is $O(AE)$, and $v-v_*=O(AE)$ by the same regular substitution. Equation~\eqref{eq:nulldrift} gives $\dot b_0=-b_0+o(A)$. Apply the dot derivative plus the identity to the last display. Since $\dot T_0=-T_0$, only $6a^2 T_0d$ survives modulo $o(A)$. This contradicts $[d]\ne0$.

\subsection{A determinant before rescaling}\lab{app:nullbound}
We have proved $[g]=-1,[t]=0,[v]=1$. In particular $\xi,\zeta,\pi$ of \eqref{eq:nullcentre} are small. We must still prove their $O(A)$ bound. Write $H=(1+E)^2$, $\mathcal D=H\rho D$ and $F_0=HF$. In the exact clock formulas eliminate
\[
 t=\zeta+E,\quad v=1+\pi-E,\quad
 g=-1-E+\xi-\zeta-\pi,\quad \chi=a^2Ad^2 E/g .
\]
The last denominator is a unit. Use $\mathfrak b=(A,\xi,\zeta,\pi)$ in the ring of expressions with $g$ and $1+E$ inverted. Substitution of $E=0$ gives the exact identities
\begin{align*}
 \dot \xi&=-(1+2\pi+\zeta)\xi,&
 \dot\zeta&=-\xi-(1+\pi+\zeta)\zeta,\\
 \dot\pi&=-(1+\pi+\xi+\zeta)\pi,&
 F_0&=-\pi\{(2+\zeta)\xi+(1+\zeta-\pi)\zeta\}.
\end{align*}
For every $E$ the four expressions belong to $\mathfrak b$, by setting its four generators to zero. In particular $\mathcal D$ preserves this ideal. The part of $F_0$ linear in $\mathfrak b$ at first order in $E$ is
\[
 E\{-\zeta+2\pi-2a(w+i(3\lambda-K_0))T_0\}.
\]

\paragraph{Separate the products first.}
Let $m$ dominate $A,\xi,\zeta,\pi$ and let $s$ dominate $\pi\xi,\pi\zeta,Em$, choosing from the entries in each list. Modulo $o(s)$, the displayed expressions give
\[
 F_0\equiv -2\pi\xi-\pi\zeta+E\{-\zeta+2\pi-2a(w+i(3\lambda-K_0))T_0\}.
\]
Here it matters that the full $E^0$ term belongs to $(\pi\xi,\pi\zeta)$, even when $E$ is very small. At this precision the dot derivative sends $(\pi\xi,\pi\zeta)$ to $(-2\pi\xi,-\pi\xi-2\pi\zeta)$, and sends the term with factor $E$ to $E\xi$, then to zero. The second and third derivatives of $F_0$ therefore have rows $(-12,-4),(28,8)$ on the two products. Their determinant is $16$. Both products are $o(s)$, so $s$ has the order of $Em$. The first derivative and $F_0$ now give
\[
 \xi=o(m),\qquad \zeta=2\pi-2a(w+i(3\lambda-K_0))T_0+o(m).
\]

\paragraph{Cancel the entire linear part.}
Set $F_{i+1}=(\mathcal D+H)F_i$ for $i=0,1$. This shift makes $F_{i+1}/T_0=\mathcal D(F_i/T_0)$. The linear parts of $F_0,F_1,F_2$ in $\mathfrak b$ all have a factor $E$. Write $\alpha_i,\beta_i$ for their coefficients of $E\xi,E\zeta$ respectively, retaining the dependence on $E$. Put
\begin{equation}\lab{eq:nulldeterminant}
 Q_*=-\det\begin{pmatrix}
 \alpha_0&\beta_0&F_0\\
 \alpha_1&\beta_1&F_1\\
 \alpha_2&\beta_2&F_2
 \end{pmatrix}.
\end{equation}
This cancels the $\xi,\zeta$ columns by construction. To check the other two columns, use $s=1+E$ temporarily. The pairs $(\alpha_i,\beta_i)$ are
\[
\begin{array}{c|ll}
0&-3Es^2(E-2)&s^3(2E-1)\\
1&-s^4(13E^3-26E^2-13E-1)&s^5(10E^2-1)\\
2&-s^6(94E^4-186E^3-179E^2-36E-2)&s^7(80E^3+30E^2-6E-1).
\end{array}
\]
Their first minor is $(1-E)(1+E)^9(1+4E)$. For either remaining linear coordinate, let $c_i$ be its coefficient in $F_i$. The recurrence gives
\[
 (1+4E)c_2-2s^2(1+12E+26E^2)c_1
       +s^4(1+10E)(1+6E+10E^2)c_0=0 .
\]
In detail one can take the linear part of $F_0$ and apply $\mathcal D+H$ twice, using linear velocities in $\mathfrak b$ for its four generators and constant terms for the coefficients. This verifies $Q_*\in\mathfrak b^2$ for every $E$. At $E=0$ its quadratic part is $4\pi(3\xi+\zeta)$ by the displayed product rule. Thus $4\pi(3\xi+\zeta)=o(m^2)$. If $A=o(m)$, the preceding estimates would give $\xi=o(m),\ \zeta=2\pi+o(m)$ and then $\pi=o(m)$, a contradiction. This proves Lemma~\ref{lem:nullchart}.

\subsection{The obstruction at the two simple roots}\lab{app:nullend}
We can now use $\xi=T_0x,\ \zeta=T_0z,\ \pi=T_0u$. To verify closure of $S$ and \eqref{eq:nullspeeds}, apply the quotient rule
\[
 \mathcal Dx=H(\dot\xi+\xi)/T_0
\]
and its two companions. The three numerators are divisible by $T_0$ in the indicated ring. One direct check is to use $\chi=a^2Ad^2 E/g$ and collect the terms without $T_0$. Set the three deviations to zero and retain terms without a factor $Ad$ by setting $A=0$ and $d=0$ separately. Both specializations vanish, since every remaining monomial is divisible by $A$ and by $d$. For this check one may first clear powers of $g$. At $A=E=0$ the quotient velocities are $0,-x,0$ using the $E=0$ identities. The formulas for $A,d,w,E$ follow from \eqref{eq:nulldrift}. These identities give $\mathcal Dg$ from $g=-1-E+T_0(x-z-u)$ and hence $\mathcal D(g^{-1})$. In particular both $T_0S$ and $ES$ are preserved.

\paragraph{The four equations.}
For a reproducible short expansion put $f_0=F_0/T_0$ and form $f_1=\mathcal Df_0,f_2=\mathcal Df_1$ modulo $T_0^2$. The same divisibility check applies to $F_0$. One way to compute these expressions is to retain terms through $T_0^2$ in $F_0$ and in the seven velocities of $\xi,\zeta,\pi,E,A,d,w$ multiplied by $H$, before any division. For integer $j$ use
\[
 H g^j\equiv\sum_{i=0}^2\binom ji(-1-E)^{j+2-i}
              T_0^i(x-z-u)^i\pmod{T_0^3}.
\]
This follows by the finite geometric formula for an inverse, with $1+E$ invertible in the calculation. All retained exponents $j+2-i$ are nonnegative after collecting terms with their existing factors of $T_0$. Alternatively one may work in $S[(1+E)^{-1}]$ throughout. The extra generator has derivative in the extended ideal $I$ and the same separation proof applies.

In formal polynomials retain a monomial modulo $T_0^m$ unless the exponents of $A$ and $d$ are \emph{both} at least $m$. The coefficients are then evaluated in the measured ring. Let $f,h$ be the coefficients obtained by taking $f_0,f_1$ modulo $T_0$ and removing their explicit factor $E$. Use $Q=Q_*/T_0^2$ and $J=\mathcal DQ$ modulo $T_0$. In practice form the negative determinant \eqref{eq:nulldeterminant} with last column $f_0,f_1,f_2$, then cancel one $T_0$ before reducing. Its entire constant part in $T_0$ is zero by the preceding calculation. Since the four original quantities vanish, reducing the resulting polynomials modulo $E^5$ gives
\[
 Ef,\ Eh,\ EQ,\ EJ\ \in (Ad,E^6)S .
\]
No division of an observed error by $E$ is involved. The four polynomials have $72,71,374,371$ terms respectively.

\paragraph{Eliminate the two linear variables.}
Compute in the formal coefficient ring modulo $(Ad,E^5)$. The first two polynomials are affine in $x,z$ with the first minor above as determinant $\Delta$. Its inverse is $\sum_{i=0}^4(1-\Delta)^i$. Substitute their solution into $Q,J$ to obtain $q,j$ of degree at most two in $u$. Put
\[
 r=q_2j-j_2q,\qquad q_2=[u^2]q,\quad j_2=[u^2]j .
\]
It follows that $Eq,Er\in(Ad,E^6)S$. Indeed every error in the substitution is a multiple of $f,h$ modulo the formal ideal, and multiplication by $E$ restores the required error bound. In particular we have not imposed $f=h=0$ in the valuation ring. At $A=0$ coefficient extraction gives
\begin{align*}
 [E^0]q&=8u(u-B_*),\qquad B_*=a(w+i(3\lambda-K_0)),\\
 [E^j]r&=0\quad(0\le j<3),\qquad
 [E^3]r\big|_{u=\varphi B_*}=-384a^2 P_\varphi(w).
\end{align*}
These are the first two tests of Proposition~\ref{case:4}.

\paragraph{Follow a simple root.}
Now use \eqref{eq:nullprofile}. Set $B=aw$ and $b_\varphi=B+(1+3\varphi/2)a^2d$. At $A=0$ the entries needed for the last test are
\begin{align*}
 [E^0]q&=8u(u-B),&[E^1]q(\varphi B)&=-8(2\varphi-1)B b_\varphi,\\
 [E^3]r&=-768B(u-\varphi B),&
 [E^4]r(\varphi B)&=-48a((17+3\varphi)a^2dw-16aw^2).
\end{align*}
The first correction to the root is therefore $E b_\varphi$. At this corrected argument $q=O(E^2)$ and the coefficient of $E^4$ in $r$ is
\[
 -48a((17+3\varphi)a^2dw-16aw^2)-768B b_\varphi
       =-(1584+1296\varphi)a^3dw.
\]

There is one more direction to check because $Ad=0$ in the coefficient calculation. At centre zero the only additional leading term required is $[AE]r(0)=-64ia^3w$ at $d=0$, with $[E^0]r=0$ there. At centre one solve $q=0$ at $d=0$ successively in $E$, starting at its nonzero root. The result is
\[
 V=a\{(1+E)w+i a A(1+3E+6E^2)-A\lambda^2(1+E)^2(w-i a A)\}.
\]
Indeed $[E^0]q=8u(u-V|_{E=0})$. For each next coefficient subtract the coefficient of the current error divided by $8V|_{E=0}$ in the fraction field. The two coefficients after degree two are zero. Polynomial substitution gives $q(V)=r(V)=0$ through degree four. This construction only uses $d=0$ as a polynomial specialization. In the measured field $d$ is a unit.

Combine the two specializations by taking $v=E b_0$ at centre zero and $v=V+5a^2dE/2$ at centre one. With $q[u,v]=q_1+q_2(u+v)$ and $r[u,v]=r_1$, one has
\[
 8L=q[u,v]r(u)-r[u,v]q(u)=q[u,v]r(v)-r[u,v]q(v) .
\]
The first expression puts $EL$ in $(Ad,E^6)S$. The second computes its first terms without dividing by $u-v$. At $A=0$, $r[u,v]$ starts at $E^3$ and $q(v)$ at $E^2$. Thus $L$ starts at $E^4$, with the preceding coefficient of $r(v)$ multiplied in residue by $(2\varphi-1)B$. At $d=0$ all coefficients vanish at centre one. At centre zero the mixed term of $EL$ has coefficient $(-B)(-64ia^3w)$ in residue. Higher mixed terms belong to $(A^2 E^2,AE^3)S$. Since a polynomial modulo $Ad$ is determined by its two specializations, this gives exactly the two final tests in Proposition~\ref{case:4}.

\section{The three curves at unit speed}\lab{app:unull}
\subsection{Changing the clock without dividing by a small velocity}
Start from the jet products of Appendix~\ref{app:nullscalar} with $\sigma=2a/Z_+$ in place of $\rho$. In the two jet lists use $(1,h,v,f)$ and $(1,t,H_-,l)$, respectively. The entries $H_-,f,l$ are the scaled second derivative of $Z_-$ and third derivatives of $Z_+,Z_-$, each divided by its own factor. Thus $h,t,v,H_-,f,l$ are integral. Use
\[
 Z_+=1/(Ad),\qquad Z_-=a^2d/g,\qquad \sigma=2aAd .
\]
In the three rows $P,H,N$ of \eqref{eq:nullraw}, replace $a^2Ad^2/g$ by $\chi$ whenever it occurs as a monomial factor carrying a negative power of $g$. This leaves polynomials with powers of $a$ allowed in the denominator. Let $C=1+\chi+4aAdw$. The product rule gives
\begin{equation}\lab{eq:unitdrift}
\begin{aligned}
 h'&=v-2h^2,& t'&=H_--(h+t)t,& v'&=f-3hv,\\
 H_-'&=l-(2h+t)H_-,& g'&=(C-h-t)g,& \chi'&=(t-h)\chi,\\
 A'&=-AC,&d'&=(C-h)d,&
 w'&=aA\{2d(a^2A^2-ab-w^2)-i(1-\chi)\}.
\end{aligned}
\end{equation}
In particular $\sigma'=-h\sigma$. The first two rows are affine in $g$. At $A=\chi=0$ their coefficients of $g$ are
\[
 h,\qquad v-5h-2-\tfrac{10i}{3}hd(ab+w^2).
\]
If $[h]\ne0$ the first is a unit. If $[h]=0$, then $[h']=0$, so $[v]=0$ and the second is a unit. This proves integrality of $g$, including when the velocity of $Z_+$ has zero residue.

Solve $P,P',H$ for $H_-,f,l$ using the same pivots as at fast speed. Denote the resulting $N$ by $Y$ and the resulting derivative by $\partial$. In $Y,t',v'$ reduce each product $g\chi$ to $a^2Ad^2$. For a check on the change of scale, a jet of order $j$ acquires the factor $h^j$ when $\rho$ is replaced by $\sigma$. Thus $Y=h^4 F$ after the substitutions $E=1/h$ and $(g,t,v)_{\rm fast}=(g/h,t/h,v/h^2)$. This identity of expressions can be checked before evaluating any velocity. The preceding direct construction involves no inversion of $h$.

\subsection{Reading the three lines from two projections}
At $A=\chi=0$ substitute $h=p-1,\ t=B-g-h,\ v=V+h^2-h$. The three terms in $Y$ grouped by degree in $V$ are the displayed scalar equation in the proof of Lemma~\ref{lem:unitnull}. Here are complete row instructions for verifying its two consequences. They work over $\mathbb Q$. All rows continue to vanish at the given tuple in the residue field, since the derivation there acts by \eqref{eq:unitface}.

Give $g,B,p,V$ weights $1,1,1,2$. Use the 420 monomials of weight at most nine as columns. For exponents $(i,j,k,l)$ choose the leading column by the largest lexicographic key
\[
 (i+j+k+2l,-k,-i,-j).
\]
Start with the single row $Y|_{A=\chi=0}$ in these coordinates. At each round select the new pivot rows of the preceding round. For each such row $q$, enter
\[
 gq,\quad Bq,\quad pq,\quad Vq,\quad
 g' q_g+B' q_B+p' q_p+V' q_V,
\]
omitting a product when its weight exceeds nine and the derivative when the weight of $q$ is nine. Use the four right sides in \eqref{eq:unitface} for the last entry. Reduce against existing pivots, always cancelling the leading column first. Keep any nonzero remainder as a new pivot. At the end of each round eliminate the other pivot entries in all rows. In increasing order of the pivot keys this gives successive dimensions
\[
 1,\ 6,\ 21,\ 55,\ 110,\ 175,\ 229,\ 269,\ 322,\ 338,\ 346,\ 348,\ 348 .
\]
One can read off the three lines without guessing the powers to test. Let $L$ be the final row space. In a fresh echelon calculation eliminate first every column involving a variable outside the indicated set. The intersections are
\begin{align*}
 L\cap\mathbb Q[B]&=B^5\langle 1,B,B^2,B^3,B^4\rangle,\\
 L\cap\mathbb Q[g,p]&=p^3(g+p)^2(g+2p)\langle g^3,g^2p,gp^2,p^3\rangle .
\end{align*}
Here brackets denote rational span. For a check, the columns eliminated in the two calculations have ranks $343$ and $344$. The nine indicated products all reduce to zero against the original pivots and are independent within their respective groups. This also proves the displayed equalities. The second span contains $\{p(g+p)(g+2p)\}^3$, by taking the cubic $(g+p)(g+2p)^2$. Only the two inclusions of the required powers in $L$ are needed. All operations use cross multiplication and division by integer content.

\subsection{Differentiating a variation along a moving curve}\lab{app:unitvar}
Use $g\chi=a^2Ad^2$ to eliminate $\chi$ on $g\ne0$ in the residue field. In each row of the following table subtract the indicated centre from the indicated triple, calling the resulting differences $u_1,u_2,u_3$. Keep $A$ as a fourth variable.
\[
\begin{array}{c|c|c|c|c}
 &x&\text{triple}&\text{centre}&\text{speed of }x\text{ on the curve}\\\hline
 \mathrm I&g&(h,v,t)&(-1,2,1-g)&g(1+g)\\
 \mathrm {II}&p&(g,v,t)&(-p,(p-1)(p-2),1)&p(1-p)\\
 \mathrm {III}&p&(g,v,t)&(-2p,2-3p,1+p)&p(1-2p)
\end{array}
\]
Set $u=(u_1,u_2,u_3,A)^t$. To degree one in $u$, write $Y=m_0 u$ and $u'=Lu$ by \eqref{eq:unitdrift}, after the three jet pivots. In the first three entries of $u'$ subtract the derivative of the centre with the \emph{actual} $x'$ at the displaced point. With $s(x)$ the last column of the table and $h_0$ the central value of $h$, set
\[
 m_{j+1}=\{s(x)\partial_x+(1-h_0)d\partial_d\}m_j+m_jL .
\]
Indeed $w'=0$ on the curve and the ideal of $u$ is preserved by differentiation. Thus $m_j$ is the linear part of $\partial^jY$. On III the first three entries of $m_0$ are
\[
 3(p-1)(p^2+p+3),\qquad 2p^2-p+3,\qquad 6p^3+2p^2+9p-9 .
\]
The three by three minor in the first three columns of $m_0,m_1,m_2$ is $-8p^7(28p^2+15p-3)$. The four rows $m_0$ through $m_3$ give the determinant used in Lemma~\ref{lem:unitnull}. On I and II these same two determinants vanish. The first two rows together with $(1,0,1)$ in the first three columns instead have determinants
\begin{equation}\lab{eq:unitminor}
 3g^3(2g-1)\quad\text{and}\quad p^3(p+3)
\end{equation}
respectively. Both are nonzero at the allowed nonzero centres, since the only stationary parameters there are $-1$ on I and $1$ on II. The last row records $B=u_1+u_3$, which therefore serves as the remaining transverse coordinate.

\subsection{A fourth-order observation and two projections}\lab{app:unitforce}
Here and in the next appendix $Y$ denotes the scalar observation, except in the transverse monomial $Y^3$. Write $F_2$ for the full coefficient of that monomial in the fourth curl discrepancy of Lemma~\ref{lem:rows}. There is a useful reduction in size if the order of operations is respected. Compute all of the tangential correction at degree four. It suffices to keep the normal correction through $X^3$ and the binormal correction through $X^2$, since the volume equation differentiates the normal correction once and the last curl uses two label differentiations. In particular the angular derivative $-aY\partial_X$ can bring a power of $X$ back into range. In the arclength jets of $k,S$, this gives $4091$ terms after collecting, with no use of the lower zero rows.

Put $A=g\chi/(ad)^2$. Work temporarily with $g,\chi$ independent and $a,d$ inverted. For the scaled fourth row
\[
 R_4=A^2\sigma^8 F_2
\]
use the following jet recurrence. Write $\kappa_j=\sigma^jD^jk/k$ for $j\ge0$ and $\nu_j=\sigma^j D^j S/A$ for $j\ge1$. Use $\kappa_0=1$, $S=w/a$. Then
\begin{align*}
 \kappa_{j+1}&=(\partial+jh+C/2)\kappa_j &&(j\ge0),\\
 \nu_1&=-i(1-\chi)+2d(a^2A^2-ab-w^2),\\
 \nu_{j+1}&=(\partial+jh-C)\nu_j &&(j\ge1).
\end{align*}
These formulas use $\sigma X=C/2$ and the solved derivative in \eqref{eq:unitdrift}. For a monomial with inert coefficient $c$, make the replacement
\[
 k^{2m}\prod_{j\ge1}(D^jk/k)^{r_j}(D^j S)^{s_j}
 \ \longmapsto\
 A^{10-m-u+\sum s_j}(2ad)^{8-u}
 \prod_{j\ge1}\kappa_j^{r_j}\nu_j^{s_j},
 \qquad u=\sum j(r_j+s_j).
\]
Here $c$ may contain $S$ and the disc constants. The indicated exponent of $A$ is nonnegative and $u\le8$. These bounds can be checked during the fourth step before using any vanishing equations. In particular $R_4$ is a polynomial over the indicated coefficient ring.

\paragraph{Which terms are needed.}
Collect once modulo $g^6$ and once modulo $\chi^7$. Both truncations are preserved by $\partial$, since $g'$ and $\chi'$ are multiples of their respective variables. In each list every surviving term is divisible by $g^3\chi^4$. Together the lists prove divisibility of the whole polynomial, since every term omitted from both is a multiple of $g^6\chi^7$. We use the observation
\begin{equation}\lab{eq:fourthunit}
 Z^\circ=\frac{(ad)^5}{g^3\chi^4}R_4=0 .
\end{equation}
The actual factors $g,\chi$ are nonzero by \eqref{eq:unitnull} and $Z_+Z_-\ne0$. For reproduction, after this division the two lists have $500$ and $673$ terms, of which $339$ coincide. Their union gives $Z^\circ$ modulo $g^3\chi^3$. The number of terms of $\chi$-degrees $0,1,2$ is $57,123,493$, respectively. Only these three coefficients are needed at the nonzero centres. At the common point the other list retains, in particular, the \emph{entire} restriction to $g=0$.

\paragraph{Taking a projection.}
Use the coordinates of Appendix~\ref{app:unitvar}. Set $y_0=Y,\ y_1=\partial Y$ and let $b(f)$ be the row of the three partial derivatives of $f$ in $u_1,u_2,u_3$, evaluated at $u=0$. Put
\[
 M=\begin{pmatrix} b(y_0)\\ b(y_1)\\1\quad0\quad1\end{pmatrix},\qquad \Delta=\det M.
\]
For any scalar $f$ write $D_i(f)$ for the determinant obtained by replacing row $i+1$ of $M$ by $b(f)$ for $i=0,1$. Define
\[
 \Pi f=\Delta f-D_0(f)y_0-D_1(f)y_1,\qquad
 Q=\Pi(\partial^2Y),\qquad Z_4=\Pi Z^\circ .
\]
The two projected expressions have no constant or linear part in $u$, including in the $A$ direction. To verify this and the coefficients below, substitute the centre plus $(u_1,u_2,u_3)$ and replace $1/g$ in $\chi=a^2Ad^2/g$ by its geometric expansion around the central $g$. Form $Y,\partial Y,\partial^2Y,Z^\circ$, retaining total degree at most two. A derivative of a discarded term cannot lower that degree. For $Q$ only, also retain total degree three on I. For the pure cubic in $Z_4$ set $A=0$ first.

For clarity, here is the substitution for the remaining unknowns at each degree. For a polynomial $P$ in $A,B$ let $\langle P\rangle_m$ denote its homogeneous part of degree $m$. Start with the zero triple $r$. At steps $m=1,2$ add to $r$ the column
\begin{equation}\lab{eq:twopivots}
 M^{-1}
 \begin{pmatrix}
 -\langle y_0(r,A)\rangle_m\\
 -\langle y_1(r,A)\rangle_m\\
 \mathbf1_{m=1}B
 \end{pmatrix}.
\end{equation}
The third entry uses $u_1+u_3=B$ on both curves. Invertibility gives the claimed error bound at each step by subtracting the two Taylor expansions. The projected expressions start in degree two, so only the first step affects their quadratic parts.

On II, with $s=Aad$ and $q=(B/s+ad-w)/p$, the quadratic coefficient of $B^2$ in $Q$ is $-8p^5(p^3+3p^2-9p+4)$. Substitute $B=s(w-ad+pq)$ in the two quadratic parts. Their sum with multipliers
\[
 \frac{1}{8s^2p^7},\qquad \frac{3}{16s^2p^6(p+3)}
\]
is precisely the right side of \eqref{eq:unitII}. In this sum the three coefficients $P_0,P_1,P_2$ all cancel. On I the same algorithm gives the quadratic parts in \eqref{eq:unitI}, with respective coefficients of $B^3$ equal to $-459g^3,-816g^2$.

\paragraph{A single coefficient at the stationary centre.}
For this last check on I first form the projections with variable $g$, \emph{then} set $g=-1$. Put $B=-A(ad)^2$ in \eqref{eq:twopivots}. The components of the first correction divided by $s$ are
\[
 2i(4\lambda-K_0)-2ad+2w,\qquad
 -6i(4\lambda-K_0)+2ad-6w,\qquad
 -2i(4\lambda-K_0)+ad-2w .
\]
After the second correction the coefficient of $A^3$ in $Q$ has only $d$-degrees $3,4,5$. The coefficient of $A^3d^5$ is $3888a^5 w$. An economical way to check just the top term is to set $ad=1/z$, $A=z^2 u$, $B=-u$ after the projection. The coefficient of $u^3$ has degrees $1$ through $3$ in $z$, and its linear term is $3888wz$. This computation requires the two products of the linear and quadratic corrections in the quadratic part and the cube of the linear approximation in the cubic part.

For the actual point $[g]=-1$ the quadratic part in \eqref{eq:unitI} contributes $54s^2(ad)w(g+1)$ modulo $o(s^3)$ since $g+1=O(s)$. In the cubic part the replacements $g=-1$, $B=-s(ad)$ are legitimate modulo the same error. Division by $54s^3w$ and reduction give the claimed quadratic with leading coefficient $72$.

\section{The comparison at the common point}\lab{app:origin}
This appendix gives finite instructions for every coefficient used at $O$. We also make explicit the two places where an identity to \emph{all} orders is needed. They are the reference curve and the vanishing of the linear terms along the other two lines. The tests involving the free arclength motion still concern measured fields. The formal series below only invert algebraic coordinates.

\subsection{The solved equation and its derivative}
Use $c=1/(ad)$ and the variables $g,p,B,V,\chi$ of Proposition~\ref{prop:uorigin}. In $Y,Z^\circ$ and the solved velocity field \eqref{eq:unitdrift}, substitute
\[
 A=c^2g\chi,\quad d=1/(ac),\quad h=p-1,\quad
 t=B-g-h,\quad v=V+h^2-h .
\]
The new velocities for $p,B,V,c$ are $h',g'+h'+t',v'-(2h-1)h',(h-C)c$. The weights of the velocities are at least the weights of the variables. Coefficients lie in the ring generated by $c,c^{-1},w$ over the constant field. In particular $\mathcal L$ preserves the filtration by weight.

For any expression $R$ let $R_m$ denote its part of weight $m$. Starting with $\Phi=0$, for $m=2,\ldots,8$ set
\[
 \Phi\longleftarrow\Phi+\tfrac19(Y|_{B=\Phi})_m .
\]
This follows from the coefficient $-9$ of $B$. The recursion through all orders gives the unique solution with zero constant term. Substitute $\Phi$ into the velocities other than $B'$ to form $\mathcal L$. Use \eqref{eq:fourorigin} and also $\mathsf T_*=(\mathcal L-6)\mathsf T$. Only terms through weight eight are required. The fourth row known modulo $g^3\chi^3$ suffices because this ideal starts in weight nine. For intermediate checks the first weights and numbers of terms are
\[
\begin{array}{c|rrrrr}
 &\mathsf Q&\mathsf W&\mathsf T&\mathsf U&\mathsf T_*\\\hline
 \text{first weight}&4&5&6&6&7\\
 \text{terms at this weight}&11&16&28&28&49
\end{array}
\]
For example,
\begin{align*}
 27\mathsf Q_4={}&45\chi^2+3\chi(g^2+8gp+8p^2)+p^2(g+p)(g+3p)\\
 &-(3g^2+2gp-2p^2)V-5V^2 .
\end{align*}
The terms of weight four in the fourth observation are $24\mathsf Q_4$. The weight-five part in $(\mathcal L-4)\mathsf Q$ is $(g-7p/3)\mathsf Q_4$. These are the reasons for the two subtractions in \eqref{eq:fourorigin}.

\paragraph{An exact curve, before truncation.}
On $g=B=0,\ V=\chi(1-p)$ put $H=2\chi+(p-\chi)^2$. Direct substitution in the untruncated equations gives
\begin{align*}
 Y&=-H(2\chi^2+\chi p+3\chi-p+3),\\
 Z^\circ&=-\tfrac83(\chi+1)H(2\chi^2+6\chi p-2\chi+p^2-8p+9),\\
 g'&=B'=(V-\chi(1-p))'=0,\qquad H'=2(1-p)H .
\end{align*}
For the second line the complete coefficient of $g^3$ before division in \eqref{eq:fourthunit} is used. These identities prove that the curve \eqref{eq:referencenull} and its tangency hold exactly. They give $B=\Phi$ there and imply all four normalized equations by differentiation. No physical equilibrium is asserted to realize this reference curve.

\paragraph{Verification of Lemma~\ref{lem:udirections}.}
At $g=1$ form $\mathsf Q_4,\mathsf W_5,\mathsf T_6,\mathsf U_6$. The reduced basis in lexicographic order $V>\chi>p$ consists of the following three polynomials, each divided by its leading coefficient,
\[
 3(V-\chi)-p(38p^2+33p+1)H,\qquad
 \chi H,\qquad p^2(p+1)(2p+1)H,\qquad H=2\chi+p^2+p .
\]
For a direct algorithm, start with the four indicated forms. For each pair of monic rows multiply both leading monomials to their least common multiple, subtract the resulting rows and divide by the current list. Adjoin the monic remainder whenever nonzero and include its pairs in the list to be processed. Finally discard rows with redundant leading monomial and reduce each tail against the other rows. Only membership of the three displayed expressions is used. At $(p,\chi,V)=(-1/2,0,-1/4)$ the first three original forms have derivative determinant $1/243$ in that order of coordinates.

If $g=p=0$, then $5V^2=45\chi^2$ and $\chi\ne0$. Normalize $\chi$ to one. At $V=3,-3$ the values of $\mathsf T_6$ are $-32/9,-208/9$. If $g=0,\ p\ne0$, instead set $p=1$. Up to constant factors the first two equations are
\[
 (V-3\chi-1)(15\chi+5V+3)=0,\qquad (V-3\chi-1)(V+3\chi-1)=0 .
\]
Thus $V=3\chi+1$, for the other factors cannot vanish together. Substituting into $\mathsf T_6$ and $(\mathsf T_*)_7$ gives
\[
 -\tfrac{16}{27}(2\chi+1)(3\chi^2-3\chi-1),\qquad
 \tfrac4{81}(2\chi+1)(858\chi^2+123\chi-25).
\]
The quadratics are coprime. Hence $V=\chi=-1/2$.

\subsection{Compatibility in the chart with scale \texorpdfstring{$p$}{p}}\lab{app:originsecond}
For each row $R$ of initial weight $m$ write
\[
 f_i(u,y)=R_{m+i}(g=z,p=1,\chi=u,V=y),\qquad i=0,1,2 .
\]
Denote evaluation at $u=y=-(1+z)/2$ by brackets with a subscript $0$. Set
\[
 D_1=\tfrac14(1+z)(3z-2)\partial_u+\tfrac94 z(1+z)\partial_y .
\]
Substitution gives $[f_0]_0=[f_1+D_1 f_0]_0=0$ for all four rows. At the next order use the three entries
\[
 m(R)=\left[\left((f_0)_u,\ (f_0)_y,\ -f_2-D_1 f_1-\tfrac12 D_1^2 f_0\right)\right]_0.
\]
The third entry is the right side of the linear equations for the next two corrections. This recipe concerns coefficients of identities. To apply it at an actual point one takes residues of the errors divided by $p^2$, after the estimate \eqref{eq:originshift}.

Use $Q,W,T,U$ locally to denote the four rows $m(\mathsf Q),m(\mathsf W),m(\mathsf T),m(\mathsf U)$. Write $[Q,W]$ for the minor in the first two columns and $[Q,W,T]$ for the three-row determinant. Multiplication gives
\begin{align*}
 [Q,W]&=\tfrac{16}{81}z(z+1)(41z^2+54z+10),\\
 [Q,T]&=-\tfrac2{729}(z+1)(171z^4-76z^3-532z^2-452z-140),\\
 [Q,W,T]&=\tfrac8{2187}cw\,z(z+1)^3 F(z),\\
 [Q,W,U]&=-\tfrac{128}{27}cw\,z^3(z+1)^3(z^2-2z-2)(3z^2+2z+2),
\end{align*}
where $F(z)=81z^6-552z^5-2552z^4-2964z^3-872z^2-48z+40$. The two minors have greatest common divisor $z+1$. Ordinary polynomial division gives $\gcd(F,z^2(z^2-2z-2)(3z^2+2z+2))=1$. In particular $[Q,T]$ is nonzero at $z=0$ and $[Q,W,T]$ has exactly a simple zero there.

\subsection{Compatibility in the chart with scale \texorpdfstring{$g$}{g}}\lab{app:originlast}
For a row of initial weight $m$ write $\widehat R$ for the result of substituting
\[
 p=g(x-k),\quad \chi=g^2u,\quad V=g^2y
\]
and dividing by $g^m$. Work at $x=u=y=g=0$ for $k=0,1$. The derivative of $\widehat{\mathsf Q}$ in $y$ at this point is $-1/9,1/27$, respectively. This justifies solving for $y$.

\paragraph{Why no linear term has been discarded.}
The three lines with $\chi=0$ in Lemma~\ref{lem:unitnull} have $B=0$ and the stated values of $V$. They satisfy $Y=Z^\circ=0$ identically. For $Y$ use the four-variable polynomial in the proof of that lemma. For $Z^\circ$ use its degree-zero coefficient in $\chi$ from \eqref{eq:fourthunit}. The velocities \eqref{eq:unitface} preserve each line, so the solved observations vanish on them as well.

To check the linear terms on I and II, first invert the formal parameter $g$. On the graph $B=\Phi$ the full field derivative of $Y$ equals $Y_B\mathsf Q$, by differentiating $Y(g,p,\Phi,V,\chi)=0$. Along the graph the field derivative and the derivative with $B$ eliminated differ by $\mathsf Q\partial_B$ before restriction. Hence on $\mathsf Q=0$ we have $\partial^2Y=Y_B\mathcal L\mathsf Q$. Here $Y_B$ is a unit near the origin. On this same locus the two projections in Appendix~\ref{app:unitforce} equal $\Delta\partial^2Y$ and $\Delta Z^\circ$. Their vanishing to second order is a polynomial identity over the field of rational functions in the line parameter. It holds with $g$ inverted, including when that parameter is $p$ on II. Therefore $\widehat{\mathsf W},\widehat{\mathsf T}$ after solving for $y$ have no linear terms in $x,u$. On I with $u=0$ they even have order at least three in $x$, since both projections at $A=0$ start in $B^3$ and $B$ vanishes at $x=0$. The resulting identities hold in the original formal ring by injectivity into the localization. This argument only tests vanishing coefficients. It imposes no lower bound on a measured $g$.

\paragraph{The finite computations.}
After solving for $y$, the quadratic parts at $g=0$ are the two rows in the proof of Proposition~\ref{prop:uorigin}. For the exceptional direction on I the pure $x^3$ coefficients are obtained by running this calculation one degree further in $x$ at $u=g=0$. Here are instructions for reproducing all these numbers including the two residual constants.

For $R=\mathsf Q,\mathsf W,\mathsf T$ start with
\[
 \sum_{i=0}^2 g^i R_{m+i}(g=1,p=x-k,\chi=u,V=y).
\]
Work modulo $g^3$ and $(x,u,y)^4$. In the first row solve for $y$ by substituting repeatedly from zero and subtracting the residual divided by the constant derivative just given, until the residual vanishes in the quotient. Use this value of $y$ in the other two rows. At $g=0$ take degrees two and three in $x,u$. For the constant of $G/g^2$, retain just degree two in $x,u$, keeping $g$ through degree two. In these homogeneous forms substitute $(x,u)=(r,1)$. Solve the first for $r$ near $4k-2$ modulo $g^3$ and substitute into the second. The results are
\[
\begin{array}{c|c|c}
 k&r\pmod{g^2}&\mathsf T\text{ after the substitutions, modulo }g^3\\\hline
 0&-2-3g&-6cwg^2/41\\
 1& 2+5g&58cwg^2/9 .
\end{array}
\]
Only the constant term with respect to $u$ is computed by this last procedure. Divisibility by $g^2$ for the full series was proved on the overlap in the main text.

\bibliographystyle{amsplain}
\bibliography{references}

\providecommand{\bysame}{\leavevmode\hbox to3em{\hrulefill}\thinspace}
\providecommand{\MR}{\relax\ifhmode\unskip\space\fi MR }
\providecommand{\MRhref}[2]{%
  \href{http://www.ams.org/mathscinet-getitem?mr=#1}{#2}
}
\providecommand{\href}[2]{#2}
\begin{thebibliography}{10}

\bibitem{Boozer83}
A.~H. Boozer, \emph{Transport and isomorphic equilibria}, Phys. Fluids \textbf{26} (1983), 496--499, \href{https://doi.org/10.1063/1.864166}{doi:10.1063/1.864166}.

\bibitem{BDM}
J.~W. Burby, N.~Duignan, and J.~D. Meiss, \emph{Integrability, normal forms, and magnetic axis coordinates}, J. Math. Phys. \textbf{62} (2021), 122901, \href{https://doi.org/10.1063/5.0049361}{doi:10.1063/5.0049361}.

\bibitem{BKM}
J.~W. Burby, N.~Kallinikos, and R.~S. MacKay, \emph{Some mathematics for quasi-symmetry}, J. Math. Phys. \textbf{61} (2020), 093503, \href{https://doi.org/10.1063/1.5142487}{doi:10.1063/1.5142487}. Numbering follows
  \href{https://arxiv.org/abs/1912.06468}{arXiv:1912.06468}.

\bibitem{BKMApprox}
\bysame, \emph{Approximate symmetries of guiding-centre motion}, J. Phys. A: Math. Theor. \textbf{54} (2021), 125202, \href{https://doi.org/10.1088/1751-8121/abe58a}{doi:10.1088/1751-8121/abe58a}.

\bibitem{BKMPP}
J.~W. Burby, N.~Kallinikos, R.~S. MacKay, D.~Perrella, and D.~Pfefferl{\'e}, \emph{Characterization of admissible quasisymmetries}, J. Plasma Phys. \textbf{91} (2025), E33,
  \href{https://doi.org/10.1017/s0022377824001478}{doi:10.1017/s0022377824001478}.

\bibitem{Cary}
J.~R. Cary and S.~G. Shasharina, \emph{Omnigenity and quasihelicity in helical plasma confinement systems}, Phys. Plasmas \textbf{4} (1997), 3323--3333, \href{https://doi.org/10.1063/1.872473}{doi:10.1063/1.872473}.

\bibitem{CK}
F.~Colombini and H.~Koch, \emph{Strong unique continuation for products of elliptic operators of second order}, Trans. Amer. Math. Soc. \textbf{362} (2010), 345--355,
  \href{https://doi.org/10.1090/S0002-9947-09-04799-0}{doi:10.1090/S0002-9947-09-04799-0}.

\bibitem{CDGGrad}
P.~Constantin, T.~D. Drivas, and D.~Ginsberg, \emph{Flexibility and rigidity in steady fluid motion}, Comm. Math. Phys. \textbf{385} (2021), 521--563, \href{https://doi.org/10.1007/s00220-021-04048-4}{doi:10.1007/s00220-021-04048-4}.

\bibitem{CDG}
\bysame, \emph{On quasisymmetric plasma equilibria sustained by small force}, J. Plasma Phys. \textbf{87} (2021), 905870111, \href{https://doi.org/10.1017/s0022377820001610}{doi:10.1017/s0022377820001610}.

\bibitem{dLS}
K.~de~Lacy and N.~Sato, \emph{An analytic toroidal {MHD} equilibrium with trivial {Euclidean} symmetry group}, \href{https://arxiv.org/abs/2611.16688}{arXiv:2611.16688}, 2026.

\bibitem{Lean}
L.~de~Moura and S.~Ullrich, \emph{The {Lean 4} theorem prover and programming language}, Automated Deduction -- CADE 28, Springer, 2021, \href{https://doi.org/10.1007/978-3-030-79876-5\_37}{doi:10.1007/978-3-030-79876-5\_37}, pp.~625--635.

\bibitem{GB}
D.~A. Garren and A.~H. Boozer, \emph{Existence of quasihelically symmetric stellarators}, Phys. Fluids B \textbf{3} (1991), 2822--2834, \href{https://doi.org/10.1063/1.859916}{doi:10.1063/1.859916}.

\bibitem{GBA}
\bysame, \emph{Magnetic field strength of toroidal plasma equilibria}, Phys. Fluids B \textbf{3} (1991), 2805--2821, \href{https://doi.org/10.1063/1.859915}{doi:10.1063/1.859915}.

\bibitem{GLT}
J.~G{\'o}mez-Serrano, L.~Liehr, and M.~A. Taylor, \emph{Counterexamples to {Grad}'s conjecture}, \href{https://arxiv.org/abs/2609.24739}{arXiv:2609.24739}, 2026.

\bibitem{Grad}
H.~Grad, \emph{Toroidal containment of a plasma}, Phys. Fluids \textbf{10} (1967), 137--154, \href{https://doi.org/10.1063/1.1761965}{doi:10.1063/1.1761965}.

\bibitem{Landreman26}
M.~Landreman, \emph{Analytic toroidal {3D} {MHD} equilibria and steady {Euler} flows with invariant surfaces}, \href{https://arxiv.org/abs/2609.26742}{arXiv:2609.26742}, 2026.

\bibitem{LC}
M.~Landreman and P.~J. Catto, \emph{Omnigenity as generalized quasisymmetry}, Phys. Plasmas \textbf{19} (2012), 056103, \href{https://doi.org/10.1063/1.3693187}{doi:10.1063/1.3693187}.

\bibitem{LP}
M.~Landreman and E.~Paul, \emph{Magnetic fields with precise quasisymmetry for plasma confinement}, Phys. Rev. Lett. \textbf{128} (2022), 035001, \href{https://doi.org/10.1103/PhysRevLett.128.035001}{doi:10.1103/PhysRevLett.128.035001}.

\bibitem{LSI}
M.~Landreman and W.~Sengupta, \emph{Direct construction of optimized stellarator shapes. {Part 1}. {T}heory in cylindrical coordinates}, J. Plasma Phys. \textbf{84} (2018), 905840616,
  \href{https://doi.org/10.1017/s0022377818001289}{doi:10.1017/s0022377818001289}.

\bibitem{LS}
\bysame, \emph{Constructing stellarators with quasisymmetry to high order}, J. Plasma Phys. \textbf{85} (2019), 815850601, \href{https://doi.org/10.1017/S0022377819000783}{doi:10.1017/S0022377819000783}.
  \href{https://arxiv.org/abs/1908.10253}{arXiv:1908.10253}.

\bibitem{LSPII}
M.~Landreman, W.~Sengupta, and G.~G. Plunk, \emph{Direct construction of optimized stellarator shapes. {Part 2}. {N}umerical quasisymmetric solutions}, J. Plasma Phys. \textbf{85} (2019), 905850103,
  \href{https://doi.org/10.1017/s0022377818001344}{doi:10.1017/s0022377818001344}.

\bibitem{Littlejohn}
R.~G. Littlejohn, \emph{Variational principles of guiding centre motion}, J. Plasma Phys. \textbf{29} (1983), 111--125, \href{https://doi.org/10.1017/s002237780000060x}{doi:10.1017/s002237780000060x}.

\bibitem{SymPy}
A.~Meurer et~al., \emph{{SymPy}: symbolic computing in {Python}}, PeerJ Comput. Sci. \textbf{3} (2017), e103, \href{https://doi.org/10.7717/peerj-cs.103}{doi:10.7717/peerj-cs.103}.

\bibitem{NZ}
J.~N{\"u}hrenberg and R.~Zille, \emph{Quasi-helically symmetric toroidal stellarators}, Phys. Lett. A \textbf{129} (1988), 113--117, \href{https://doi.org/10.1016/0375-9601(88)90080-1}{doi:10.1016/0375-9601(88)90080-1}.

\bibitem{Pinney}
E.~Pinney, \emph{The nonlinear differential equation {$y''+p(x)y+cy^{-3}=0$}}, Proc. Amer. Math. Soc. \textbf{1} (1950), 681, \href{https://doi.org/10.1090/s0002-9939-1950-0037979-4}{doi:10.1090/s0002-9939-1950-0037979-4}.

\bibitem{PH}
G.~G. Plunk and P.~Helander, \emph{Quasi-axisymmetric magnetic fields: weakly non-axisymmetric case in a vacuum}, J. Plasma Phys. \textbf{84} (2018), 905840205,
  \href{https://doi.org/10.1017/s0022377818000259}{doi:10.1017/s0022377818000259}.

\bibitem{PLH}
G.~G. Plunk, M.~Landreman, and P.~Helander, \emph{Direct construction of optimized stellarator shapes. {Part 3}. {O}mnigenity near the magnetic axis}, J. Plasma Phys. \textbf{85} (2019), 905850602,
  \href{https://doi.org/10.1017/s002237781900062x}{doi:10.1017/s002237781900062x}.

\bibitem{RB}
E.~Rodr{\'i}guez and A.~Bhattacharjee, \emph{Solving the problem of overdetermination of quasisymmetric equilibrium solutions by near-axis expansions. {I}. {G}eneralized force balance}, Phys. Plasmas \textbf{28} (2021), 012508,
  \href{https://doi.org/10.1063/5.0027574}{doi:10.1063/5.0027574}.

\bibitem{RHB}
E.~Rodr{\'i}guez, P.~Helander, and A.~Bhattacharjee, \emph{Necessary and sufficient conditions for quasisymmetry}, Phys. Plasmas \textbf{27} (2020), 062501, \href{https://doi.org/10.1063/5.0008551}{doi:10.1063/5.0008551}.
  \href{https://arxiv.org/abs/2004.11431}{arXiv:2004.11431}.

\bibitem{RPB}
E.~Rodr{\'i}guez, E.~J. Paul, and A.~Bhattacharjee, \emph{Measures of quasisymmetry for stellarators}, J. Plasma Phys. \textbf{88} (2022), 905880109, \href{https://doi.org/10.1017/s0022377821001331}{doi:10.1017/s0022377821001331}.

\bibitem{RSB}
E.~Rodr{\'i}guez, W.~Sengupta, and A.~Bhattacharjee, \emph{Weakly quasisymmetric near-axis solutions to all orders}, Phys. Plasmas \textbf{29} (2022), 012507, \href{https://doi.org/10.1063/5.0076583}{doi:10.1063/5.0076583}.

\bibitem{Mathlib}
{The mathlib Community}, \emph{The {Lean} mathematical library}, Proceedings of the 9th ACM SIGPLAN International Conference on Certified Programs and Proofs, ACM, 2020,
  \href{https://doi.org/10.1145/3372885.3373824}{doi:10.1145/3372885.3373824}, pp.~367--381.

\end{thebibliography}
\end{document}